\documentclass[%
 reprint,
 superscriptaddress,
 amsmath,amssymb,
 aps,
 pra,
 floatfix,
]{revtex4-2}

\usepackage{physics}
\usepackage{subcaption}
\usepackage{ragged2e}
\usepackage{graphicx}
\usepackage{dcolumn}
\usepackage{bm}
\usepackage{stmaryrd}
\usepackage{xcolor}
\usepackage{hyperref}
\usepackage{nicematrix}
\usepackage{booktabs}
\definecolor{darkred}  {rgb}{0.5,0,0}
\definecolor{darkblue} {rgb}{0,0,0.5}
\definecolor{darkgreen}{rgb}{0,0.5,0}
\hypersetup{
  colorlinks = true,
  urlcolor  = blue,         
  linkcolor = darkblue,     
  citecolor = darkgreen,    
  filecolor = darkred       
}
\setkeys{Gin}{width=0.9\linewidth, keepaspectratio}

\usepackage[capitalise]{cleveref}
\AddToHook{cmd/appendix/before}{%
  \crefalias{section}{appendix}%
  \crefalias{subsection}{appendix}%
}

\newcommand{\tx}[1]{\mathrm{#1}}
\newcommand{\lrp}[1]{\left(#1\right)}
\newcommand{\lrb}[1]{\left[#1\right]}
\newcommand{\lrcb}[1]{\left\{ #1 \right\} }

\newcommand{\Prob}[1]{\tx{Pr}\left[ #1 \right]}

\usepackage[dvipsnames]{xcolor}

\begin{document}

\preprint{APS/123-QED}

\title{Practical Quantum Error Correction Decoding with Neutral-Atom Loss}

\author{Ryan Liu\equalcontrib}
\email{ryanliu@caltech.edu}
\affiliation{California Institute of Technology, Pasadena, CA 91125, USA}

\author{Zachary Mann\equalcontrib}
\email{zmann@caltech.edu}
\affiliation{California Institute of Technology, Pasadena, CA 91125, USA}

\author{Lucas Tecot\equalcontrib}
\email{lucasmtecot@ucla.edu}
\affiliation{University of California Los Angeles, Los Angeles, CA 90095, USA}

\author{Muzhou Ma}
\affiliation{California Institute of Technology, Pasadena, CA 91125, USA}

\author{Cho-Jui Hsieh}
\affiliation{University of California Los Angeles, Los Angeles, CA 90095, USA}

\author{Hsin-Yuan Huang}
\affiliation{Oratomic, Inc., Pasadena, CA 91105, USA}
\affiliation{California Institute of Technology, Pasadena, CA 91125, USA}

\author{Aditya Bhardwaj}
\email{a7b@caltech.edu}
\affiliation{California Institute of Technology, Pasadena, CA 91125, USA}

\makeatletter
\DeclareRobustCommand{\equalcontrib}{%
  \frontmatter@footnote{Equal contribution, ordered alphabetically.}
}
\def\l@subsubsection#1#2{} 
\newcommand{\appendixtableofcontents}{%
  \section*{Appendix Contents}%
  \begingroup
    \let\toc@post\relax 
    \@starttoc{atoc}%
  \endgroup
  \let\atoc@addcontentsline\addcontentsline
  \renewcommand{\addcontentsline}[3]{%
    \atoc@addcontentsline{##1}{##2}{##3}%
    \ifnum\pdfstrcmp{##1}{toc}=\z@
      \addtocontents{atoc}{\protect\contentsline{##2}{##3}{\thepage}{\@currentHref}}%
    \fi
  }%
}
\def\appendix@toc{%
  \let\atoc@contentsline\contentsline
  \def\contentsline##1##2##3##4{%
    \atoc@contentsline{section}{\numberline{}Appendix}{##3}{##4}%
    \let\contentsline\@gobblefour
  }%
}
\makeatother

\date{\today}

\begin{abstract}
Decoding on neutral-atom quantum processors faces two challenges. Atom loss is a major error channel and induces correlations that are hard to model efficiently. Real-time sliding-window decoding requires a worst-case latency per window bounded by the $O(1\,\tx{ms})$ syndrome extraction cycle time. We address both with the \textbf{B}elief propagation \textbf{L}ayered between \textbf{T}ransformer (BLT) decoder. To model atom loss, we derive a loss-aware factor graph for belief propagation that treats the possible locations of each heralded loss as mutually exclusive. We also design a recurrence-free training framework that lets neural sliding-window decoders and belief propagation hand off in either direction at any window, so a neural decoder bounds the latency. BLT combines algorithmic and neural decoders into a practical design for real-time loss-aware sliding-window decoding. On $\llbracket144,12,12\rrbracket$ gross-code memories, BLT sustains a logical error rate per round below $10^{-9}$ over $10^6$ rounds at $p=0.1\%$ under circuit-level noise with atom loss.
\end{abstract}

\maketitle

\tableofcontents
\section{Introduction}\label{sec:intro}

\begin{figure*}
    \centering
    \includegraphics{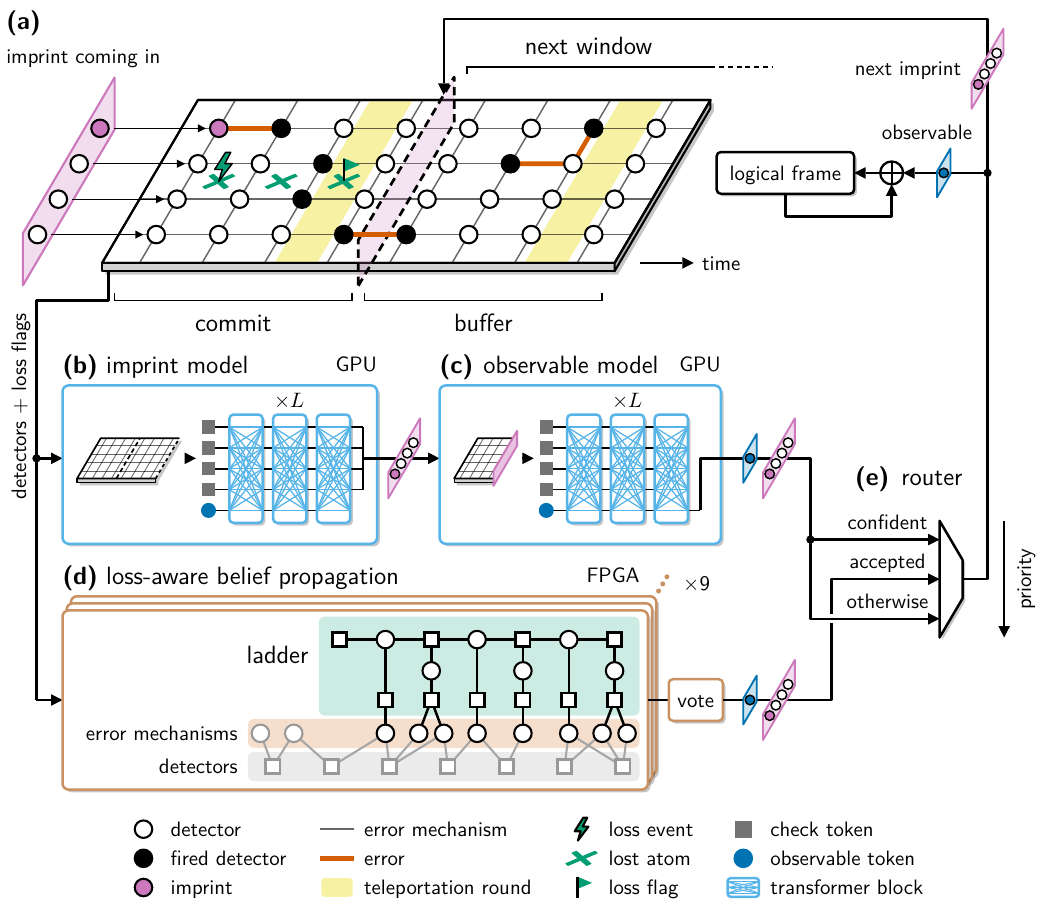}
    \caption{The BLT sliding-window decoder on a memory with atom loss. (a) The memory circuit, drawn as a distance-$5$ repetition code with time going rightward. The window consists of a commit region and a buffer region. The decoder decodes the two regions jointly, discards the correction in the buffer region, and hands the residual of the decoding problem, the \emph{imprint}, to the next window. (b) The imprint model predicts the imprint from the detectors and the loss flags in the window. (c) The observable model closes the commit region's boundary with the imprint prediction and decodes the observable that is consistent with the imprint. (d) The loss-aware BP builds a factor graph with a ``ladder'' structure, which captures the correlation of the errors that atom loss induces. A Relay-BP-style ensemble decodes this graph and predicts the observable and the imprint jointly. (e) The router takes the neural decoder's prediction when that decoder is confident and otherwise consults the loss-aware BP. When BP accepts no prediction in time, the router falls back to the neural decoder.}
    \label{fig:overview}
\end{figure*}

Quantum algorithms are believed to offer speedups in tasks ranging from computation to sensing and learning~\citep{shor_polynomial-time_1997,feynman_simulating_1982,lloyd_universal_1996,huang_quantum_2022,allen_quantum_2025}. These algorithms involve long computations, and running them on noisy hardware requires quantum error correction (QEC)~\citep{shor_scheme_1995,steane_error_1996}. QEC protects the computation against noise by encoding the information redundantly in many physical qubits~\citep{preskill_quantum_2018}. Quantum low-density parity-check (qLDPC) codes are promising candidates for this purpose~\citep{gottesman_fault-tolerant_2014}, and recent constructions give finite-size instances with high encoding rates~\citep{xu2024constant,bhardwaj_high-rate_2026,kasai_breaking_2026,zhao_towards_2026}. These qLDPC codes require nonlocal connectivity in a two-dimensional layout~\citep{bravyi_tradeoffs_2010}, which reconfigurable neutral-atom arrays can supply by moving the atoms during the computation~\citep{bluvstein_quantum_2022,bluvstein_logical_2024}. Recently it has been shown that the syndrome extraction circuits of qLDPC codes compile into efficient atom movements~\citep{xu2024constant,zhao_towards_2026}. These developments have motivated the design of QEC primitives tailored to qLDPC codes on neutral-atom arrays. In this work, we focus on the decoding problem for these codes and devices.

Decoding is the classical inference step of QEC. A fault-tolerant quantum circuit cannot observe its errors directly. It repeatedly extracts syndromes, which carry information about the errors that have occurred. A classical algorithm, the decoder, infers how the errors affect the logical state from the syndromes~\citep{dennis2002topological,terhal_quantum_2015}. The logical error rate therefore depends on both the code and the accuracy of the decoder. Algorithmic decoders perform this inference on an explicit model of the errors. For the surface code, they are commonly based on matching~\citep{dennis2002topological,higgott_sparse_2025} or union-find~\citep{delfosse_almost-linear_2021}. For qLDPC codes, they are commonly based on belief propagation (BP) with post-processing~\citep{panteleev_degenerate_2021,roffe_decoding_2020} or ensembling~\citep{muller_improved_2025}. Other algorithmic decoders solve for the most likely error~\citep{cain_correlated_2024}. Meanwhile, neural decoders have recently shown success as a flexible alternative, since a network can be trained on sampled data even when no explicit formulation of the inference is available, and recent implementations reach high throughput and accuracy~\citep{bausch2024learning,senior2025scalable,blue_machine_2026,gu_scalable_2026,jin2026scaling}.

We identify two key challenges in designing a practical decoder for a neutral-atom quantum processor. The first is atom loss, which makes up roughly half the error budget in recent experimental demonstrations and gate schemes~\citep{bluvstein2026fault,evered_high-fidelity_2026}. A lost atom is absent from the computation until it is reloaded, and every gate on it in the meantime is canceled~\citep{baranes_leveraging_2026,perrin_quantum_2025}. With the loss-resolved readout of recent experiments~\citep{bluvstein2026fault,evered_high-fidelity_2026}, a loss is heralded only when the atom is next measured, so the decoder knows which atom was lost but not when~\citep{baranes_leveraging_2026}. The second is real-time decoding. An operation conditioned on a logical measurement can proceed only after the decoder has determined the logical frame~\citep{knill_quantum_2005,skoric_parallel_2023}. One example is the correction of a non-Clifford gate implemented with a magic state. The decoder must therefore return its results during the computation, and the delay between the measurement and the conditioned operation is called the \emph{reaction time}~\citep{gidney_flexible_2019}. A decoder that processes syndromes slower than the extraction cycle accumulates a backlog, and the wait for each conditioned operation then grows exponentially with the number of these operations~\citep{terhal_quantum_2015}. Useful algorithms contain a large number of such operations and are projected to run for days or longer on neutral-atom processors with an assumed syndrome extraction cycle of $1\,\tx{ms}$~\citep{cain_shors_2026}. The two challenges call for a decoder that accurately decodes circuits with atom loss under a fixed millisecond-scale latency budget for each sliding window.

Existing decoders for circuits with atom loss follow two main approaches. The first builds a decoding problem for each shot from the heralded losses and passes it to a conventional decoder. If the location of every loss were known, the losses could be modeled by adding the detector error model (DEM) of each loss location to the DEM of the Pauli errors. We call the result the linear approximation DEM (\Cref{sec:loss-dem}). A herald does not give the precise location. \citet{perrin_quantum_2025} and \citet{baranes_leveraging_2026} therefore place a prior over the possible locations of each heralded loss and add the DEMs of all these locations, weighted by the prior, with degenerate errors combined, which gives the \emph{prior-averaged DEM}. This DEM has been decoded with matching~\citep{perrin_quantum_2025,perrin_correlated_2026}, with a most-likely-error (MLE) decoder~\citep{baranes_leveraging_2026,bluvstein2026fault}, and, on the gross code, with Relay-BP~\citep{murri_maximally-matched_2026}. An atom can be lost only once between two resets, so its possible loss locations are mutually exclusive. The prior-averaged DEM instead treats them as independent error mechanisms. For the surface code, the exclusivity has been enforced with an integer program in the Pauli envelope method~\citep{liu_low-overhead_2026} and with a branch-and-bound search over matching solutions~\citep{pavlovich_erasure_2026}. Both are combinatorial searches without a fixed runtime, and a loss model that enforces the exclusivity and that BP can decode efficiently has been missing. The second approach trains a neural network that receives the loss information as an input~\citep{bonilla_ataides_neural_2026,bluvstein2026fault,staples_neural_2026}. Such a decoder needs no explicit loss model at inference, but its training requires a sampler for circuits with atom loss.

Because each conditioned operation has a fixed reaction time, a quantum processor would require sliding-window decoding with a fixed latency. Sliding-window decoding has been developed in classical coding theory~\citep{forney_viterbi_1973,iyengar_windowed_2012}, and \citet{dennis2002topological} introduced it to QEC as the overlapping recovery method for the surface code. A sliding-window decoder decodes overlapping sections of the circuit, the windows, as their syndromes arrive. Each window commits its result only for its earlier rounds and uses its later rounds as a buffer against the open time boundary. Sliding-window decoding has since been implemented for both algorithmic and neural decoders. Algorithmic window decoders mostly partition the DEM into windows and update the syndrome of each window with the correction committed by the previous one~\citep{skoric_parallel_2023,tan_scalable_2023,huang_improved_2023,gong_toward_2024}. Neural window decoders mostly use a recurrent network whose state is carried along the whole stream~\citep{bausch2024learning,senior2025scalable,bonilla_ataides_neural_2026,jin2026scaling}. To meet the reaction time, these decoders have been implemented on field-programmable gate arrays (FPGAs) and other hardware accelerators. On superconducting processors, which have a syndrome extraction cycle time of about $1\,\text{\textmu s}$, FPGA implementations of algorithmic decoders have reached real-time rates for the surface code~\citep{caune_demonstrating_2026} and the gross code~\citep{maurer_real-time_2025}. Neural decoders have reached these rates on machine-learning accelerators and FPGAs~\citep{senior2025scalable,jin2026scaling}. For neutral-atom processors, \citet{bhardwaj_high-rate_2026} estimate that their decoder for qLDPC codes is compatible with an average latency below $1\,\tx{ms}$, in a noise model without atom loss.

\begin{figure*}
    \centering
    \includegraphics{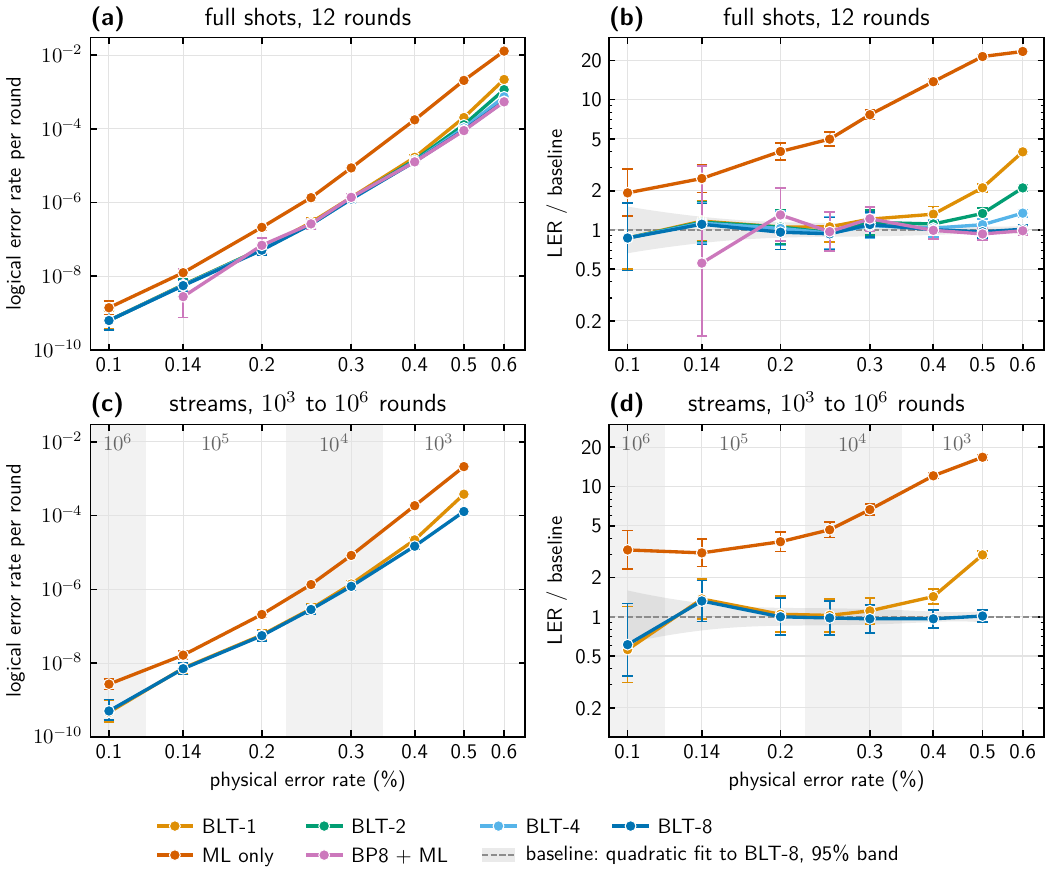}
    \caption{Logical error rate per round (LER/round, \eqref{eq:ler-per-round}) of the gross-code memory with atom loss against the physical error rate $p$, averaged over the $X$ and $Z$ memories, for (a, b) full shots of $12$ rounds and (c, d) streams of $10^3$ to $10^6$ rounds. A full shot is decoded in one decoder call, and a stream in a sequence of sliding-window decoder calls. The shaded bands in (c, d) mark the number of rounds per stream at each $p$. (a, c) The LER/round of each decoder. (b, d) The same rates divided by a baseline, which emphasizes the differences between the curves. The baseline, shown as the dashed line with its 95\% band, is a quadratic fit in log-log space of the LER/round of BLT-$8$ against $p$. BLT-$n$ cuts the BP stage at an estimated FPGA latency of $n\,\tx{ms}$. The ML-only decoder is the neural decoder alone and always accepts its prediction. BP$8$+ML is BLT-$8$ without the ML pre-filter. Panels (c, d) show BLT-$1$, BLT-$8$, and ML only. Error bars are 95\% Wilson intervals.}
    \label{fig:ler-results}
\end{figure*}

The two challenges fall differently on the two families of decoders. Atom loss is hard for an algorithmic decoder, which needs an explicit model of the loss, and natural for a neural decoder, which reads the loss flags as an input. Real-time decoding needs both sliding windows and a fixed worst-case latency for each window. Sliding windows are natural for an algorithmic decoder, whose committed errors determine what the next window inherits, and hard for an end-to-end neural decoder, which predicts logical flips without explicitly inferring errors. Meeting a latency budget is natural for a neural decoder, whose computation per window is fixed, and hard for BP, whose number of iterations is not bounded. In this work, we address both challenges and combine the two decoders into one sliding-window decoder (\Cref{fig:overview}). Each window reads the detectors and the loss flags of its commit and buffer regions. It returns the logical flips of the commit region, which update the logical frame, and the boundary imprint, the effect of the committed errors on the next window (\Cref{fig:overview}(a)).

For the algorithmic decoder, we model the unknown location of each heralded loss explicitly in the factor graph. The BP factor graph gains a tree-structured subgraph for each lost atom, the \emph{ladder}, which enforces the exclusivity of the loss locations (\Cref{fig:overview}(d), \Cref{sec:loss-bp}). Because the ladder is a tree, BP performs exact inference on it. Nine independent runs of Relay-BP~\citep{muller_improved_2025}, which we call passes, run in parallel on this graph, and a plurality vote decides which prediction is accepted. For the neural decoder, implemented as transformers, an imprint model predicts the imprint from the window, and an observable model predicts the logical flips conditioned on this imprint, so that the two outputs are consistent (\Cref{fig:overview}(b, c), \Cref{sec:conditioned-obs-pred}). The imprint is the only state passed between windows, so the neural decoder needs no recurrence in training or in inference.

With the imprint as a shared interface, the two decoders can hand off at any window. We combine them in a staged decoder that routes each window through increasingly expensive decoders, similar to \citet{delfosse_hierarchical_2020, bhardwaj_high-rate_2026,zhao_towards_2026}. A router takes the neural decoder's prediction when that decoder is confident. Otherwise it takes the prediction of BP if the BP vote accepts one within the latency budget, and falls back to the neural decoder if not (\Cref{fig:overview}(e)). The neural decoder supplies the fixed worst-case latency that BP lacks, BP supplies the accuracy on the windows on which the neural decoder is uncertain, and the first neural stage keeps most windows away from BP, which gives the throughput needed to evaluate the decoder at low logical error rates. We call the resulting decoder the \textbf{B}elief propagation \textbf{L}ayered between \textbf{T}ransformer (BLT) decoder. Beyond this decoder, the shared interface offers a general way to switch between algorithmic and neural window decoders.

BLT decodes each window within a latency budget of $1\,\tx{ms}$, the syndrome extraction cycle assumed for neutral-atom processors~\citep{cain_shors_2026}. We measure the latency of the neural decoder on a GPU and estimate that of the BP stage for an FPGA. BLT reaches a lower logical error rate than the neural decoder alone and stays close on long streams to the value it reaches when a short memory experiment is decoded in one call (\Cref{fig:ler-results}, \Cref{sec:results}). We demonstrate these results on memory circuits as a proof of concept that the BLT decoder can operate in the real-time regime. Whether it is compatible with the reaction time of a full computation depends on the logical gadgets. \Cref{sec:transferability-of-methods} discusses how our methods transfer to such circuits.

In summary, our main contributions are:
\begin{enumerate}
    \item A loss-aware factor graph that captures the correlations of error mechanisms that atom loss induces.
    \item A \emph{recurrence-free} training framework for loss-aware neural sliding-window decoders.
    \item An algorithmic-neural hybrid decoder stack that allows \emph{arbitrary switching} between its two decoders.
    \item A proof-of-principle demonstration of sliding-window decoding on gross-code memories, with a logical error rate per round below $10^{-9}$ at $p=0.1\%$ under circuit-level noise with atom loss.
\end{enumerate}

\section{Preliminaries}
\label{sec:prelim}
This section reviews quantum error correction (\Cref{sec:qec}), the memory circuit (\Cref{sec:memory-circuit}), the noise model (\Cref{sec:noise-model}), and the decoding problem (\Cref{sec:decoding-problem}). \Cref{sec:setup} gives the technical details and definitions.
\subsection{Quantum Error Correction}
\label{sec:qec}
A quantum error correction (QEC) code stores $k$ logical qubits in $n>k$ physical qubits~\citep{knill1997theory}. The code space is a subspace of the $n$-qubit Hilbert space, chosen so that errors can be identified and corrected by measurements that do not disturb the encoded state. A Pauli operator is a tensor product over the $n$ qubits of the identity and the single-qubit Pauli matrices $X$ (a bit flip), $Y$, and $Z$ (a phase error). Two Pauli operators either commute or anticommute, and the $4^n$ Pauli operators form a basis for all operators on the $n$ qubits. A stabilizer code~\citep{gottesman_stabilizer_1997} defines the code space as the joint $+1$ eigenspace of a set of commuting Pauli operators, called the stabilizer generators. The generators generate a group under multiplication, called the stabilizer group. Up to a phase, every Pauli operator is then of one of three kinds: a product of stabilizer generators, which acts trivially on the code space; a logical operator, which commutes with every stabilizer but changes the encoded state; or a detectable error, which anticommutes with some stabilizer generators and flips their measurement outcomes. The set of flipped outcomes is the syndrome. A general error is a linear combination of Pauli operators, and measuring the stabilizer generators projects it onto the Pauli errors consistent with the observed syndrome. A code that corrects a set of Pauli errors therefore corrects any linear combination of them~\citep{knill1997theory}, and we model errors as Pauli operators from here on. From the syndrome, a decoder infers a correction with which it is compatible. Decoding succeeds when error and correction differ by a stabilizer and fails when they differ by a logical operator. The distance $d$ is the minimum number of qubits on which a logical operator acts. As in classical error correction, a distance-$d$ code can correct all errors of weight up to $\lfloor (d-1)/2\rfloor$. A code with these parameters is written $\llbracket n,k,d\rrbracket$.

In the Calderbank--Shor--Steane (CSS) construction of stabilizer codes~\citep{calderbank1996good,steane1996multiple}, every stabilizer generator is chosen to be either a product of $X$ operators over a set of qubits (an $X$ check) or a product of $Z$ operators over a set of qubits (a $Z$ check). The size of the set is the check's weight. With the supports written as the rows of $H_X\in\mathbb{F}_2^{m_X\times n}$ and $H_Z\in\mathbb{F}_2^{m_Z\times n}$, the two families of checks commute if and only if $H_XH_Z^{\top}=0$ over $\mathbb{F}_2$, the CSS condition. Quantum low-density parity-check (qLDPC) codes have sparse check matrices, whose row and column weights stay bounded as $n$ grows~\citep{mackay2004sparse,gottesman_fault-tolerant_2014,breuckmann2021quantum}. In this work, we focus on the gross $\llbracket144,12,12\rrbracket$ code, a bivariate bicycle (BB) code proposed by \citet{bravyi2024high}. BB codes belong to the broader family of \emph{lifted-product} (LP) codes~\citep{panteleev2021quantum}, whose check matrices are block matrices built from the left- and right-regular representations of elements of the group algebra $\mathbb{F}_2[G]$ of a lifting group $G$. Left- and right-regular representations commute, which guarantees that the check matrices satisfy the CSS condition. We refer the reader to \citet{panteleev_degenerate_2021, panteleev2021quantum, panteleev2022asymptotically} for further discussion of LP codes.

\subsection{Memory Circuit}
\label{sec:memory-circuit}
In a quantum processor, a memory must accept an arbitrary logical state, store it, and return it on request. The I/O operation can be achieved by \emph{code surgery}~\citep{horsman2012surface,cohen2022low}, which is not in the scope of our study. We focus on \emph{storing}, that is, on maintaining the state fault-tolerantly. To do so, a memory circuit measures the checks repeatedly, which is called syndrome extraction. Benchmarking a decoder requires a known reference for the logical outcome, which an arbitrary state does not provide. Therefore, the memory circuits of this work prepare a state of our choice. We build the $Z$-basis memory circuits as follows. Every data qubit is prepared in $|0\rangle$, and the first measurement of the $X$ checks projects this state onto the code space. This procedure prepares the logical $|0\rangle$ state, with deterministic $Z$ syndromes and randomly initialized $X$ syndromes. The circuit then runs a chosen number of syndrome extraction rounds, each measuring the $X$ checks and then the $Z$ checks. At the end, every data qubit is measured in the $Z$ basis. These outcomes give the logical $Z$ parity and the final values of the $Z$ checks. The $X$-basis memory circuit is constructed analogously and prepares the logical $|+\rangle$ state. We call the two circuits the $Z$ memory and the $X$ memory.

\begin{figure}
    \centering
    \includegraphics{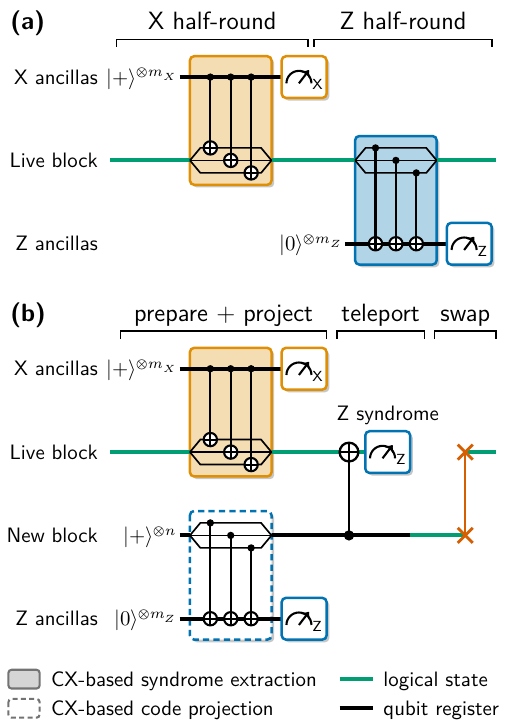}
    \caption{(a) A standard syndrome extraction round. (b) A one-bit teleportation round. Thick lines are qubit registers, collections of qubits with the same function in the circuit. We use the $\tx{CX}$ gate and the fan-out of individual data qubits to show how the $\tx{CX}$ schedule measures a stabilizer with the ancilla.}
    \label{fig:se-rounds}
\end{figure}

Multi-qubit Pauli operators usually cannot be measured directly, so the standard method extracts the syndrome with ancilla qubits. An ancilla is prepared in $|+\rangle$ for an $X$ check or in $|0\rangle$ for a $Z$ check, coupled to the data qubits of the check by controlled-NOT ($\tx{CX}$) gates, and measured in the $X$ or $Z$ basis. Without noise, this measures the check operator exactly. \Cref{fig:se-rounds}(a) shows one round of this \emph{standard syndrome extraction}.

The syndrome can also be extracted by teleporting the logical state onto a new code block, as in Knill syndrome extraction~\citep{knill2005scalable}. We use one-bit teleportation~\citep{zhou2000methodology}, shown in \Cref{fig:se-rounds}(b). A teleportation round first measures the $X$ checks of the live block, the block that holds the logical state, with ancillas, as in the standard method. A new code block is prepared in the logical $|+\rangle$ state by preparing every qubit in $|+\rangle$ and measuring all the $Z$ checks with ancillas. This projects the new block onto the code space up to a Pauli frame. Transversal $\tx{CX}$ gates from the new block to the live block entangle the two, and the live block is measured in the $Z$ basis. This measurement teleports the logical state onto the new block and gives both the logical $Z$ frame and the $Z$ syndrome of the live block, so this round extracts the $Z$ syndrome without ancillas. We assume that only $Z$-basis reset and measurement are available, so every $X$-basis reset or measurement is implemented with a Hadamard gate.

\subsection{Noise Model}
\label{sec:noise-model}
We benchmark the decoders on simulated data from a circuit-level noise model with two kinds of faults, Pauli errors and atom loss. We model Pauli errors with depolarizing channels. A depolarizing channel of strength $\epsilon$ on $m$ qubits applies, with probability $\epsilon$, one of the $4^m-1$ nontrivial Pauli operators on those qubits, chosen uniformly at random. Atom loss probabilistically removes an atom from the circuit. A lost atom stays lost until its next reset loads a new atom, and every gate on it until then is canceled, including two-qubit gates. We assume the loss-resolved readout demonstrated by \citet{bluvstein2026fault}, which reports $|0\rangle$, $|1\rangle$, or a lost atom. A loss is therefore not seen when it happens but only when the atom is next measured. We say that this measurement \emph{heralds} the loss. In a memory circuit with only standard syndrome extraction, the data atoms are never reset or measured before the final transversal readout, so a lost data atom would stay lost and unheralded for the whole circuit. Following the teleportation-based loss heralding of \citet{baranes_leveraging_2026,bluvstein2026fault}, the memory circuits of this work replace every $T$-th standard round with a teleportation round, with $T = 4$. The teleportation measures out every atom of the live block and moves the state onto freshly loaded atoms, so a lost data atom is heralded and replaced within $T$ rounds.

We use a uniform noise model with a single physical error rate $p$. A time step is one layer of parallel gate application. Every reset and gate has an error budget of $p$, split equally between Pauli errors and atom loss:
\begin{itemize}
    \item \emph{Reset}: the qubit is prepared in the orthogonal state with probability $p/2$, and the atom is lost with probability $p/2$.
    \item \emph{Single-qubit gate}: a single-qubit depolarizing channel of strength $p/2$, and loss of the atom with probability $p/2$.
    \item \emph{Two-qubit gate}: a two-qubit depolarizing channel of strength $p/2$ on the pair. Each atom is lost alone with probability $p/4$, and the two atoms are lost together with probability $p/4$, so each atom is lost with probability $p/2$. A two-qubit gate with one atom already lost is canceled, but its depolarizing channel still acts on the surviving atom.
    \item \emph{Idling}: in every time step, each qubit that is not acted on receives a single-qubit depolarizing channel of strength $p/20$ and is lost with probability $p/20$. In one standard round of our memory circuit, a data qubit idles in $10$ of the $16$ time steps. The idling budget of $p/10$ per time step therefore sums to $p$ per round to first order.
    \item \emph{Measurement}: the classical outcome is flipped with probability $p/2$. No loss channel applies here, and the loss flag is error-free.
\end{itemize}

\subsection{The Decoding Problem}
\label{sec:decoding-problem}
The decoder reads \emph{detectors}, parities of measurement outcomes that are deterministic in the noiseless circuit~\citep{gidney_stim_2021,higgott_sparse_2025}. The outcomes of one syndrome extraction round reveal the \emph{space-like} errors on the data qubits, but the measurement errors of \Cref{sec:noise-model}, the \emph{time-like} errors, make a single outcome unreliable. Repeating the syndrome extraction protects against them, since without noise the outcomes of a check are identical in every round and form a codeword of a temporal repetition code. This codeword can be unknown; for example, in the $Z$-basis memory, the first measurement of the $X$ checks gives random outcomes. A single outcome is then not a detector, but any parity check of the repetition code is. We choose the adjacent-round check matrix, in which a detector is the parity of two consecutive outcomes of the same check. The decoding problem is described by the detector error model (DEM) of the circuit, which lists its independent error mechanisms, each with its probability and the detectors that it flips (\Cref{sec:dem}). With adjacent-round detectors, each fault flips only a few detectors close to it in space and time, which keeps the DEM sparse.

Atom loss reaches the decoder through the \emph{loss flags} $\mathbf{f}$, one bit per measurement of the circuit, set when the loss-resolved readout reports a lost atom. The loss lies between the atom's last reset and the heralding measurement (\Cref{sec:noise-model}), a span of at most one round for an ancilla and of up to $T+1$ rounds for a data atom. A lost atom returns no measurement bit, and we record every lost measurement as $0$ when forming the detectors and the observables (\Cref{app:erase-determined}). The detector values $\mathbf{d}$ and the loss flags $\mathbf{f}$ are the only inputs to the decoder.

From this input, the decoder predicts the \emph{logical flips}, the changes to the logical operators' parities caused by noise. For the $Z$-basis memory, we fix a basis of logical $Z$ operators $\prod_j Z_j^{(L_Z)_{ij}}$, whose supports are the rows of $L_Z\in\mathbb{F}_2^{k\times n}$. The readout $\mathbf{m}\in\mathbb{F}_2^n$ gives their values, the logical observables $\mathbf{o}=L_Z\mathbf{m}$. Without teleportation rounds, $\mathbf{m}$ is the final readout. With them, each teleportation readout is taken in the $Z$ basis and sets the logical $Z$ frame of the new code block, so $\mathbf{m}$ is the sum of the final readout and every teleportation readout. In the $X$-basis memory, the teleportation readouts do not enter the observables, which are read from the final readout alone. We prepare the data qubits in a $+1$ eigenstate of the memory's logical operators ($|0\rangle^{\otimes n}$ in the $Z$-basis memory, $|+\rangle^{\otimes n}$ in the $X$-basis memory), so $\mathbf{o}=\mathbf{0}$ without noise, and $\mathbf{o}$ is the vector of logical flips. The decoder predicts $\hat{\mathbf{o}}=\mathcal{D}(\mathbf{d},\mathbf{f})$, and a shot is a logical error when $\hat{\mathbf{o}}\neq\mathbf{o}$. We write the input $\mathbf{x}:=(\mathbf{d}, \mathbf{f})$ in the rest of the paper.

\emph{Sliding-window} decoding (\Cref{sec:intro}) breaks the decoding problem into windows. In each window, the decoder reads the detectors and the loss flags of that window and predicts two quantities: the logical flips $\mathbf{o}$ contributed by the window, and the boundary imprint $\mathbf{b}$, the residual of the decoding problem that is passed on to the next window. A sliding-window decoder therefore has the signature $(\hat{\mathbf{o}}, \hat{\mathbf{b}})=\mathcal{D}(\mathbf{d},\mathbf{f})$, where $\mathbf{d}$ already includes the imprint handed over by the previous window. \Cref{sec:sliding-window} gives the precise definitions.

\section{The BLT Decoder}
\label{sec:results}
In this section, we present the main results of our work. \Cref{sec:decoder-overview} gives an overview of the decoders, whose technical details follow in \Cref{sec:loss-bp,sec:mld}. \Cref{sec:exp-setup} describes the experiments that evaluate the decoders, \Cref{sec:results-results} presents and discusses the results, and \Cref{sec:transferability-of-methods} discusses how our methods transfer to other circuits.
\subsection{Overview of Decoders}
\label{sec:decoder-overview}
This subsection gives an overview of the BLT decoder in three parts: the algorithmic-neural decoder stack that combines its two decoders (\Cref{sec:algo-neur-decoder}), the loss-aware BP decoder (\Cref{sec:loss-bp-overview}), and the ML decoder (\Cref{sec:ml-overview}).
\subsubsection{The Algorithmic-neural Decoder Stack}
\label{sec:algo-neur-decoder}

The BLT decoder combines a BP decoder and a machine-learning (ML) decoder into an \emph{algorithmic-neural} decoder stack with three stages. The ML decoder decodes each window first, and its answer is accepted only when its confidence is high. The confidence is derived from the minimum absolute value of the observable logits (\Cref{sec:imprint-robustness}). The remaining windows are passed to BP. A window on which BP accepts no prediction within the latency budget returns to the ML decoder, which then answers regardless of its confidence. When deployed, the ML and BP decoders can run in parallel, and a router chooses between their answers based on the confidence of each decoder (\Cref{fig:overview}(e)). Running them in parallel reduces the total latency from the sum to the maximum of the individual runtimes. BLT also applies to full-shot decoding, in which we accept the observable prediction of one of the stages based on its confidence.

BP is a message-passing algorithm that offers exact inference on a graphical model when the graph is a tree, and it remains an efficient approximation on loopy graphs. In QEC, the DEM (\Cref{sec:dem}) casts decoding as an inference problem on a factor graph, and BP is widely used as the decoding algorithm. As an algorithmic decoder, BP has three advantages. (i) \emph{Applicability}: BP applies to almost all Clifford circuits where a DEM can be constructed. (ii) \emph{Soundness}: with proper tuning, a converged BP run almost always returns an error in the correct logical coset. (iii) \emph{Hardware compatibility}: BP can be implemented efficiently on hardware accelerators such as FPGAs~\citep{maurer_real-time_2025}. However, two difficulties remain in applying BP decoders to real experiments: (i) they have no convergence or runtime guarantee, and (ii) their throughput often limits both tuning and large-scale offline decoding.

The two ML stages before and after the BP decoder address these two difficulties.  The first ML stage relieves the throughput limit. As a pre-filter, the ML decoder passes to BP only the windows on which its confidence is low, and we can tune BP efficiently on these hard windows. BP in turn brings its soundness to the windows on which the ML decoder is uncertain, so the stack fails less often than the ML decoder alone. The last ML stage supplies the runtime guarantee. The ML decoder has a fixed worst-case latency due to its static computation graph (\Cref{tab:ml-latency}), so it serves as a fallback when BP accepts no prediction in time.

\subsubsection{Loss-aware Belief Propagation Decoder}
\label{sec:loss-bp-overview}
For the BP component of the BLT decoder, we run a multi-pass BP decoder on a loss-aware factor graph. The decoder is inspired by Relay-BP~\citep{muller_improved_2025} and the telescoping decoder~\citep{bhardwaj_high-rate_2026}, and is related to the hierarchical decoder of~\citet{zhao_towards_2026}.
The loss-aware factor graph is built by adding new factors and variables on top of the linear approximation DEM (\Cref{sec:loss-dem}) to enforce mutual exclusivity between the different loss configurations compatible with a given readout. We call these factors and variables the \emph{ladder}. They form a tree for each lost atom (\Cref{fig:overview}(d)), so BP performs exact inference on the ladder. With the ladder, the factor graph models the error mechanisms more accurately, and the decoder performs better (\Cref{sec:bp-comparison-main}).

To improve the confidence calibration of BP, we use an ensemble method~\citep{muller_improved_2025,bhardwaj_high-rate_2026}. BP on this factor graph runs as nine parallel passes, each a variant of Relay-BP~\citep{muller_improved_2025}. The passes are compared at fixed iteration counts, the \emph{read points}, which also set the latency budgets. At a read point, a prediction is accepted if it wins a plurality vote among the nine passes, with at least two passes in agreement. At the last read point, the answer of a single pass is accepted if no prediction wins the vote. The parallel passes and the plurality vote allow for a large number of iterations while maintaining sound predictions (\Cref{sec:loss-aware-bp-stack}).

\subsubsection{Machine Learning Decoder}
\label{sec:ml-overview}
The ML decoder parametrizes $\mathcal{D}:\mathbf{x}\mapsto\mathbf{o}$ with a neural network. Following previous work~\citep{bausch2024learning,gu_scalable_2026,bonilla_ataides_neural_2026}, we give the model a simple \emph{classification} head and train it with binary cross-entropy to classify each bit of $\mathbf{o}$ as flipped or not flipped. For sliding-window decoding, the natural extension of this scheme is $\mathcal{D}:\mathbf{x}\mapsto(\mathbf{o}, \mathbf{b})$. We identify a key challenge for such an extension, the \emph{consistency} between the predicted observable and the predicted boundary imprint. It arises because the commit boundary of a sliding window admits multiple observable--imprint pairs compatible with an observed input $\mathbf{x}$~\citep{tan_scalable_2023,skoric_parallel_2023,bombin_modular_2023,zhang2025learning}.

Therefore, we propose a \emph{conditioned observable prediction} scheme, in which we condition the observable prediction on the predicted imprint so that the decoder produces consistent pairs (\Cref{fig:overview}(b, c), \Cref{sec:conditioned-obs-pred}). The resulting model has the same inputs and outputs as the BP decoder, which allows arbitrary switching between the two. Since the imprint is the only state passed between windows, the model requires no recurrence at training time, making training more efficient and providing a stronger guarantee of generalization to arbitrary circuit depth. It further enables modularized training for different circuit components, which we describe in \Cref{sec:ml-generalization}. In addition to the training strategy, we design an efficient transformer architecture for abelian LP codes (\Cref{sec:model}). With this architecture and the inference optimizations of \Cref{sec:inference-optim}, a full decoding call takes less than $1\,\tx{ms}$ on modern GPUs, including the round trip of the data between the CPU and the GPU (\Cref{tab:ml-latency}).

\subsection{Experimental Setup}
\label{sec:exp-setup}
To evaluate BLT, we design two experiments on the gross $\llbracket144,12,12\rrbracket$ code. The first is a \emph{full-shot} memory experiment of $R=d=12$ rounds, in which the decoder reads all detectors and loss flags of the circuit and predicts the observables $\mathbf{o}$. The second is a \emph{stream} memory experiment of $R\in\{10^3, 10^4, 10^5, 10^6\}$ rounds, with longer streams at lower physical error rates. On the streams, the decoders run as sliding-window decoders. Each window consists of $d$ commit and $d$ buffer rounds, and each decoder call sees only the input of its window. The logical flips predicted by the windows are accumulated into the final prediction. The evaluation shots of both experiments are simulated exactly with a stabilizer tableau (\Cref{sec:full-shot}), and we report the average over the $X$ and $Z$ memories unless stated otherwise. \Cref{tab:eval-datasets} lists the datasets.

We benchmark three families of decoders. The first is BLT (\Cref{sec:algo-neur-decoder}). The maximum number of BP iterations controls the runtime of the BP stage, so we label the configurations BLT-$n$, where $n$ is the latency budget of the BP stage in milliseconds, estimated for an FPGA (\Cref{app:fpga-latency}). In all results of this section, BP itself runs in floating point. \Cref{app:fpga-quantization} tests fixed-point messages. The second is the ML-only decoder, which always accepts the ML prediction instead of passing low-confidence windows to BP. The third is BP$n$+ML, which drops the ML pre-filter and runs the $n\,\tx{ms}$ BP decoder. BP$n$+ML is computationally more expensive to batch-evaluate than BLT, so we benchmark it only on the full-shot experiment and with fewer shots.

Our primary metric is the logical error rate (LER) per round, the \emph{LER/round}. A \emph{block error} is a shot in which any predicted observable bit disagrees with the sampled one. The LER/round is
\begin{equation}
    \label{eq:ler-per-round}
    \tx{LER/round} := 1 - (1 - P_{\tx{block}})^{1/R},
\end{equation}
where $P_{\tx{block}}$ is the block error rate and $R$ is the number of rounds.

In sliding-window decoding, a stream consists of a \emph{prologue} window with the state preparation, \emph{body} windows with the repeating rounds of syndrome extraction, and an \emph{epilogue} window with the final transversal readout (\Cref{sec:sliding-window}). The prologue and the epilogue windows, the \emph{boundary windows}, pose different decoding problems from the body windows. Separate ML decoders could be trained and tuned for them. A stream has $10^3$ to $10^6$ rounds, so these two windows contribute negligibly to the LER, while dedicated decoders would add a substantial training cost. We therefore decode both with BP and an integer-programming fallback (BP+IP) in every configuration. BP+IP runs the BP stage up to its $8\,\tx{ms}$ read point and, when BP accepts no prediction, runs an integer program for a most likely error of the window under the decoder's priors. We solve it with Gurobi~\citep{gurobi} under a time limit of $10\,\tx{s}$. This budget is small, and most solves return a syndrome-consistent correction that is not proven optimal. As a proof of principle, we train ML decoders for the boundary windows of the $Z$ memory alone, without tuning, and call them \emph{boundary models}. BLT-$8$ with these models matches BP+IP on the boundary windows at $p=0.2\%$ within our statistical resolution (\Cref{sec:ml-generalization,fig:boundary-ler}).

\subsection{Results and Discussion}
\label{sec:results-results}
\begin{figure*}
    \centering
    \includegraphics{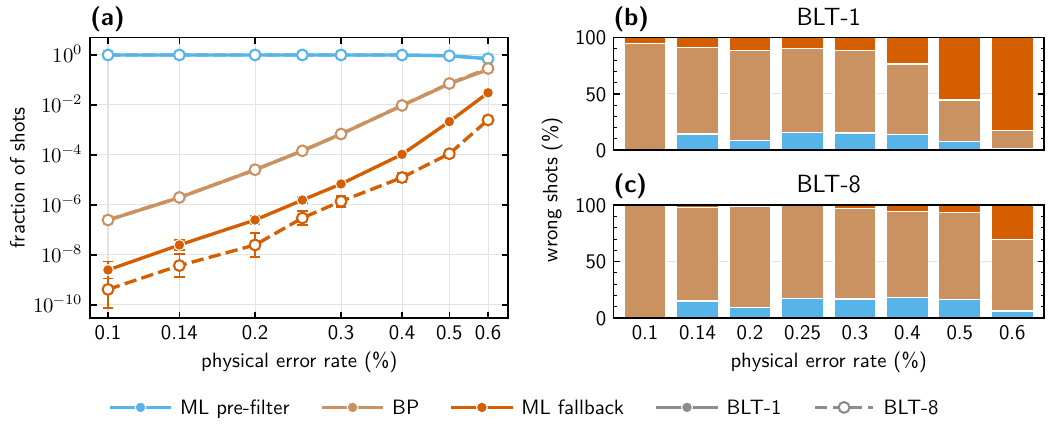}
    \caption{The breakdown by stage of BLT-$1$ and BLT-$8$ on the full shots of \Cref{fig:ler-results}(a). The stages are the ML pre-filter, BP, and the ML fallback, which answers the shots that BP does not accept within its latency budget. Numbers are averaged over the $X$ and $Z$ memories. (a) The fraction of the shots that each stage answers, for BLT-$1$ (solid lines, filled markers) and BLT-$8$ (dashed lines, open markers). The two configurations share the ML pre-filter, so their pre-filter lines, and nearly their BP lines, overlap and appear as solid lines with open markers. Error bars are 95\% Wilson intervals. (b, c) The wrong shots of (b) BLT-$1$ and (c) BLT-$8$ at each $p$, split by the stage that the router takes.}
    \label{fig:fallback-fraction}
\end{figure*}
\Cref{fig:ler-results} shows the LER/round of each decoder in both experiments, \Cref{fig:fallback-fraction} the stage of BLT that the router takes and \Cref{tab:throughput-full-shot} the decoding throughput. We make the following remarks.
\begin{itemize}
    \item BLT reaches the LERs that large-scale computation requires at a reasonable $p$. At $p = 0.1\%$, the LER/round of every BLT configuration is below $10^{-9}$ in both experiments. This rate allows on the order of $1/(\tx{LER/round}) \sim 10^{9}$ rounds on the twelve logical qubits of a code block. Over the three lowest rates, $p = 0.1\%$ to $0.2\%$, the LER/round scales as $p^{6.3\pm0.5}$ on the full shots and as $p^{6.5\pm0.5}$ on the streams, close to the distance-floor scaling $p^{\lfloor (d+1)/2 \rfloor} = p^{6}$ of the Pauli errors alone at $d = 12$, which shows empirical evidence that atom loss does not lower the effective distance of the code.
    \item Sliding-window decoding costs little accuracy, although the ML decoder is trained only on single windows with teacher forcing and never rolled out over a stream (\Cref{sec:teacher-forcing-training}). On streams of $10^3$ to $10^6$ rounds, the LER/round of each decoder in \Cref{fig:ler-results}(c) stays within a factor of two of its full-shot value in \Cref{fig:ler-results}(a), and we observe no accumulation of errors across windows.
    \item The BP stage improves accuracy. In both experiments, BLT has a lower LER/round than the ML-only decoder at every $p$. The gain is about $2$ to $5$ times at the lowest $p$ and grows to about $5$ to $20$ times at the highest, where the ML decoder has low confidence on more shots and hands them to BP. We hypothesize that the ML decoder would require more model capacity and more training to reach the same accuracy at high $p$. Since the latency budget bounds the capacity, the hybrid stack would then be the practical way to improve the accuracy.
    \item A BP budget of $1\,\tx{ms}$ suffices for $p \leq 0.3\%$. In this range, the four BLT-$n$ configurations agree within their error bars on the full shots (\Cref{fig:ler-results}(a, b)), and so do BLT-$1$ and BLT-$8$ on the streams (\Cref{fig:ler-results}(c, d)). For $p \geq 0.4\%$, the LER/round decreases monotonically from BLT-$1$ to BLT-$8$. With a short budget, BP stops before it accepts the high-weight shots (\Cref{app:shot-weight}). These shots fall back to the ML decoder, which already had low confidence on them at the pre-filter and fails on many of them (\Cref{fig:fallback-fraction}).
    \item The ML pre-filter makes the stack fast at little cost in accuracy at low $p$. BLT-$8$ and BP$8$+ML differ only on the shots that the pre-filter accepts. The pre-filter contributes little to the wrong shots (\Cref{fig:fallback-fraction}(b, c)), and \Cref{app:shot-weight} compares the two decoders by shot weight. At the same time, only a small fraction of the shots pass from the pre-filter to BP (\Cref{fig:fallback-fraction}(a)), so BLT keeps most of the throughput of the ML decoder. BLT-$8$ has more than $50$ times the throughput of BP$8$+ML for $p \leq 0.25\%$ (\Cref{tab:throughput-full-shot}). At $p = 0.1\%$, BLT-$8$ decodes about $11{,}700$ full shots per second on one H100, that is, $7.1\,\text{\textmu s}$ per syndrome extraction cycle.
    \item BLT-$1$ decodes each body window within the latency budget of $1\,\tx{ms}$. The ML decoder and the BP stage run in parallel (\Cref{sec:algo-neur-decoder}). The ML decoder runs a static compute graph, and its 99th-percentile latency is below $1\,\tx{ms}$ on modern datacenter GPUs (\Cref{tab:ml-latency}). The BP stage reaches its $1\,\tx{ms}$ read point in an estimated $0.99\,\tx{ms}$ for an FPGA (\Cref{app:fpga-latency}).
    \item The integer-programming fallback on the boundary windows has a negligible effect on the reported error rates. We use it only to obtain a syndrome-consistent correction when BP accepts none, so that the stream can still be decoded end to end. The fraction of the streams that reach the integer program is small and drops steeply at lower $p$, reaching zero at $p\leq 0.2\%$. All but one of them end in a logical error, with the exception being one stream of BLT-$1$ at $p=0.25\%$. Removing the integer program would raise the LER/round by at most about $1\%$ for that data point, which is well within the error bar.
\end{itemize}

\subsection{Transferability of Methods}\label{sec:transferability-of-methods}

This study applies BLT only to sliding-window memory experiments, but many of our methods generalize beyond these experiments and beyond BLT. We discuss two of them below, the loss-aware factor graph and the training framework of the ML decoder.

\subsubsection{Factor Graph Generalization}
\label{sec:factor-graph-generalization}
First, we consider the loss-aware factor graph. For memory circuits, the loss-aware factor graph does not contain degenerate errors (\Cref{sec:grouping-sets}) within the ladder of a lost wire (\Cref{sec:fg-construction}) and its priors are exact (\Cref{app:loss-induced-mech}). A non-degenerate factor graph therefore has the same loss-induced error mechanisms as the prior-averaged DEM and, in addition, enforces their correlation structure. The loss-aware factor graph can be degenerate for generic circuits. For many important logical primitives, such as surgery, the error model nonetheless has a non-degenerate factor graph (\Cref{app:logical-factor-graphs}). We therefore expect the loss-aware factor graph to give an advantage in these cases. Other primitives, such as cultivation, show a few degeneracies, which co-design of the circuit and the factor graph may remove. The BLT decoder can therefore in principle be applied to logical circuits. Further, we have found that a variant of Relay-BP~\citep{muller_improved_2025} and telescoping~\citep{bhardwaj_high-rate_2026} performs best on the gross-code memory. However, the loss-aware factor graph is compatible with a wide variety of BP variants from the literature (\Cref{sec:mechanisms-scheduling,app:bp-variants}), so each circuit can use the variant that performs best on it.

Our factors for mutual exclusivity (\Cref{sec:fg-factors}) may also be useful on factor graphs whose error mechanisms are decoded differently. For example, the Pauli envelope method of \citet{liu_low-overhead_2026} decodes the lossless factor graph jointly with the \emph{Pauli envelope}, a set of error mechanisms that represents loss-induced errors. The envelope mechanisms obey mutual-exclusion constraints similar to those of the loss-induced errors in this study. Using our methods, one can construct the factor graph of error mechanisms from the lossless circuit and mutually exclusive envelope mechanisms, and then decode it with belief propagation. This construction would extend their method to qLDPC codes beyond the surface code without mixed-integer linear programming, and we leave it to future work.

\subsubsection{Conditioned Training Generalization}
\label{sec:ml-generalization}
Second, we consider the recurrence-free training framework outlined in \Cref{sec:ml-overview}. The framework is model- and circuit-agnostic. It applies to any circuit whose DEM can be divided into units and decoded window by window (\Cref{sec:sliding-window}), and it can train any model architecture that regresses the observable and imprint bits from the inputs. To show the circuit generalization, we train decoders for the prologue and the epilogue windows of the lossy $Z$ memory with the same configurations and hyperparameters as in \Cref{app:ml-training} with no further tuning. The prologue decoder keeps the two-stage form of \Cref{sec:conditioned-obs-pred} and takes no incoming imprint. The epilogue window ends with the final transversal readout, so its decoder predicts no imprint. For this window we use the full-shot decoder of \Cref{sec:full-shot}, trained on epilogue windows with the sampled incoming imprint applied (\Cref{sec:teacher-forcing-training}). For a general logical circuit, the DEM can be composed from the DEMs of its gadgets~\citep{kliuchnikov_composing_2026}. One can then train a decoder for each kind of window, or a single decoder that takes the kind of window as an input, as \citet{bonilla_ataides_neural_2026} do with the gate type on random circuits.

\begin{figure}
    \centering
    \includegraphics{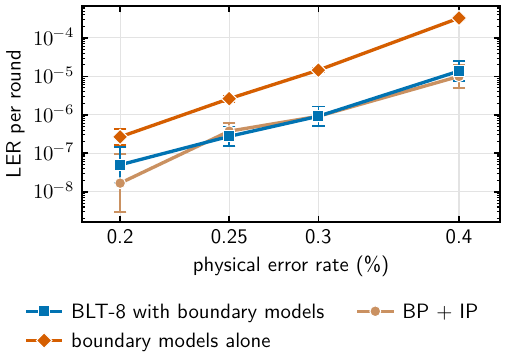}
    \caption{LER/round of 40-round streams of the lossy $Z$ memory against the physical error rate $p$, for three decoders of the prologue and epilogue windows: BP with the integer-programming fallback (BP+IP), BLT-$8$ with the trained boundary models, and the boundary models alone. BLT-$8$ decodes the body window in all three. Error bars are 95\% Wilson intervals. Summed over the four rates, 35 of $2.82\times10^{6}$ streams fail with BP+IP and 36 with BLT-$8$ with boundary models. Nine streams fail only with BLT-$8$ with boundary models, and 8 only with BP+IP.}
    \label{fig:boundary-ler}
\end{figure}

We test these decoders against BP+IP, which decodes the boundary windows in our main experiments (\Cref{sec:exp-setup}). BLT-$8$ decodes the body windows throughout. For the boundary windows, we compare three decoders: BP+IP, the boundary models alone, and BLT-$8$ with the boundary model as its pre-filter and fallback. We decode streams of 40 rounds, which consist of one prologue, one body, and one epilogue window and are therefore the most sensitive to the boundary decoder. We also decode the $Z$-memory streams of $10^5$ rounds at $p=0.2\%$ of \Cref{fig:ler-results}(c). The three decoders decode the same streams. On the 40-round streams, the boundary models alone fail about an order of magnitude more often than BP+IP, which is consistent with the ML-only degradation observed in \Cref{sec:results-results}. With BLT-$8$ on the boundary windows, the gap closes, and the two decoders offer similar LERs (\Cref{fig:boundary-ler}). On the streams of $10^5$ rounds, all three decoders fail the same streams. These results inform the choice of decoder for such windows in both online and offline decoding. Online decoding must bound the worst-case latency. There, one can train an ML fallback for every kind of window when the training budget permits, at the cost of at most a small loss in LER. Offline, the windows that make up a small part of a circuit can be decoded with BP+IP instead, which saves the cost of training a decoder for them.

\section{Problem Setup}
\label{sec:setup}
This section completes the problem setup deferred in \Cref{sec:prelim}. It reviews the detector error model (DEM) (\Cref{sec:dem}) and its extension to circuits with atom loss (\Cref{sec:loss-dem}), and it formulates sliding-window decoding for such circuits (\Cref{sec:sliding-window}).
\subsection{Detector Error Model}
\label{sec:dem}
Decoding of stabilizer codes under Pauli noise is commonly formulated in terms of the \emph{detector error model} (DEM)~\citep{gidney_stim_2021,higgott_sparse_2025}. In this subsection, we consider circuits composed of Clifford gates, Pauli-basis resets, Pauli measurements, and stochastic Pauli noise. Like the detectors, the logical observables $\mathbf{o}$ of \Cref{sec:decoding-problem} are parities of measurement outcomes that are deterministic in the noiseless circuit, but they correspond to logical operators of the code instead of stabilizers. Clifford gates map Pauli operators to Pauli operators under conjugation, so a Pauli error propagates through the circuit as a Pauli operator $P$. Since $P$ either commutes or anticommutes with a Pauli measurement $M$, the faulty state remains an eigenstate of $M$, and the outcome is either unchanged or flipped. The same holds for detectors and observables, even when their constituent measurements are not individually deterministic~\citep{gidney_stim_2021, mcewen2023relaxing}. A Pauli error therefore either flips each detector and each observable or leaves it unchanged. We decompose the depolarizing channels and the other stochastic Pauli channels into independent \emph{error mechanisms} $\mathbf{e}$ and collect the detectors and the observables that each mechanism flips in two matrices, the \emph{check matrix} $H$ and the \emph{observable matrix} $L$:
\begin{equation*}
    \label{eq:dem}
    \mathbf{d}=H\mathbf{e},\quad \mathbf{o}=L\mathbf{e},\quad e_i\sim\tx{Bern}(p_i),
\end{equation*}
with arithmetic over $\mathbb{F}_2$. Decoding is therefore an inference problem. Given the detectors $\mathbf{d}$, an optimal decoder infers the most likely logical coset
\begin{equation*}
    \hat{\mathbf{o}}=\operatorname*{argmax}_{\mathbf{o}}\sum_{L\mathbf{e}=\mathbf{o},\,H\mathbf{e}=\mathbf{d}}\lrp{\prod_ip_i^{e_i}(1-p_i)^{1-e_i}}.
\end{equation*}

\subsection{Linear Approximation DEM}
\label{sec:loss-dem}
\Cref{sec:dem} treats stochastic Pauli errors. Atom loss differs from a Pauli error because a lost atom cancels the subsequent gates that act on it. A loss therefore acts like a Clifford error and can make a deterministic detector \emph{non-deterministic}. The evaluation data of this work are simulated exactly (\Cref{sec:full-shot}). For the BP decoder of \Cref{sec:loss-bp} and for the training data of the ML decoder (\Cref{sec:full-shot,sec:teacher-forcing-training}), we follow \citet{perrin_quantum_2025} and \citet{baranes_leveraging_2026} and use a \emph{linear approximation DEM}. The approximation assumes that the effects of losses on the detectors and the observables compose \emph{linearly}, so that the DEMs of multiple lost atoms add over $\mathbb{F}_2$. We label a loss location by a pair $(w,\,l)$. The \emph{wire} $w$ is the part of the circuit between a reset of an atom and the next measurement of that atom, and $l\in\{1,\dots,l_{\max}\}$ indexes the loss locations on $w$ in circuit order, where $l_{\max}$ depends on the wire. In a stabilizer tableau simulation, the outcome of a non-deterministic measurement is a random bit $m\sim\tx{Bern}(\frac12)$, and the tableau is updated with the phase $(-1)^m$ on the pivot row~\citep{aaronson2004improved}. Subsequent measurement outcomes depend on $m$ and are therefore correlated. Carrying the correlation over to detectors, we define the \emph{gauge mechanisms} $\mathbf{g}^{(w,\,l)}$ of the loss location $(w,\,l)$ and collect the detectors that each of them flips in $H^{(w,\,l)}_{\tx{gauge}}$. A loss can also flip a detector deterministically, and we collect these flips in the \emph{baseline shift} $\mathbf{s}^{(w,\,l)}$ of the location. The loss-aware DEMs of \citet{perrin_quantum_2025} and \citet{baranes_leveraging_2026} do not include baseline shifts, and \citet{staples_neural_2026} consider circuits in which they vanish. Baseline shifts are nonetheless important for this approximation to be robust to a wide variety of circuits. They vanish for the memory circuits of this work and arise, for example, under dynamical decoupling (\Cref{app:baseline}). With atoms lost at a set of locations $\mathcal{A}$, the linear approximation reads
\begin{equation}
    \label{eq:loss-dem}
    \mathbf{d} = H^{(p)} \mathbf{e}^{(p)}\,\oplus\,\lrp{\bigoplus_{(w,\,l)\in\mathcal{A}}\lrp{H_{\tx{gauge}}^{(w,\,l)}\,\mathbf{g}^{(w,\,l)} \oplus \mathbf{s}^{(w,\,l)}}},
\end{equation}
where $\mathcal{A}$ is a set-valued random variable that describes the loss locations, $H^{(p)}$ and $\mathbf{e}^{(p)}$ are the check matrix and the Pauli error mechanisms of \Cref{sec:dem}, and the entries of every $\mathbf{g}^{(w,\,l)}$ are i.i.d.\ $\tx{Bern}(\frac12)$. The observables $\mathbf{o}$ are defined similarly, with the observable matrix $L$ of the lossless circuit and the gauge mechanisms and baseline shifts of the loss locations. An atom can be lost only once between a reset and the next measurement, so the loss locations on a wire are \emph{mutually exclusive}, and $\mathcal{A}$ contains at most one location of each wire. The wires that appear in $\mathcal{A}$ form the set of lost wires $\mathcal{F}$, and the loss flags $\mathbf{f}$ of \Cref{sec:decoding-problem} are the indicator vector of $\mathcal{F}$. A herald gives only the wire of a loss, so the decoder observes $\mathcal{F}$ but not $\mathcal{A}$. The \emph{prior-averaged DEM} of \citet{perrin_quantum_2025} and \citet{baranes_leveraging_2026} adds the mechanisms of every location on a lost wire as independent error mechanisms, each weighted by the prior of its location. The gauge check matrix $H^{(w,\,l)}_{\tx{gauge}}$ and the baseline shift $\mathbf{s}^{(w,\,l)}$ of each location come from a DEM that Stim~\citep{gidney_stim_2021} compiles for that location (\Cref{app:stim-subtleties}), as in \citet{baranes_leveraging_2026,perrin_quantum_2025} except for the treatment of a lost readout (\Cref{app:erase-determined}). The Pauli check matrix and error mechanisms, $H^{(p)}$ and $\mathbf{e}^{(p)}$, are computed with Stim after stripping the circuit of its loss channels.

\subsection{Sliding-window Decoding}
\label{sec:sliding-window}
\emph{Sliding-window decoding}~\citep{dennis2002topological,skoric_parallel_2023,tan_scalable_2023} partitions the decoding problem into small parts that are decoded in sequence. Beyond the real-time requirement of \Cref{sec:intro}, the partition has two practical benefits. A fault-tolerant quantum circuit is composed of gadgets, each implementing a logical operation. The DEM of the circuit can therefore be composed from modular segments instead of being compiled anew for every circuit~\citep{kliuchnikov_composing_2026}. Every part also stays small enough for algorithmic and neural decoders, which suffer from poor convergence, memory limits, and retraining costs on a large DEM.

A detector compares measurement outcomes that are close in time. We therefore divide the circuit in time into consecutive \emph{units}, such as one or several syndrome extraction rounds of a memory circuit. Every detector is assigned the index of its unit, and the detectors with unit index $i$ form the block $\mathbf{d}_{[i]}$ of the vector $\mathbf{d}$. A bracketed subscript, $[i]$ or $[i, j]$, distinguishes unit index from element index. Each error mechanism is \emph{owned} by the earliest unit among the detectors that it flips. With the detectors and the error mechanisms sorted by unit, the check matrix $H$ is block lower-triangular, and the DEM reads
\begin{align}
    \label{eq:sliding-window-dem}
    \mathbf{d}_{[i]}&=\bigoplus_{j=0}^{\min(i,s)}H_{[i,j]}\,\mathbf{e}_{[i-j]},\\
    \mathbf{o} &= \bigoplus_{i}L_{[i]}\,\mathbf{e}_{[i]},\label{eq:sliding-window-dem-obs}
\end{align}
where the second sum runs over all units. The block $H_{[i,j]}$ is the $j$-th subdiagonal block of unit $i$. It maps the error mechanisms of unit $i-j$ to the detectors of unit $i$, so $H_{[i,0]}$ is the diagonal block. Each detector has a finite detecting region~\citep{mcewen2023relaxing}, so the number $s$ of nonzero subdiagonals is finite. A unit is thus one block of the DEM, with its detectors $\mathbf{d}_{[i]}$, its error mechanisms $\mathbf{e}_{[i]}$, and the blocks $H_{[i,j]}$ and $L_{[i]}$.

We now partition the decoding problem. Consider a DEM of three units with $s=1$,
\begin{equation*}
    \begin{bmatrix}
        \mathbf{d}_{[0]}\\
        \mathbf{d}_{[1]}\\
        \mathbf{d}_{[2]}\\
    \end{bmatrix} = \begin{bmatrix}
        H_{[0, 0]} & &\\
        H_{[1, 1]} & H_{[1, 0]} &\\
         & H_{[2, 1]} & H_{[2, 0]}\\
    \end{bmatrix}\begin{bmatrix}
        \mathbf{e}_{[0]}\\
        \mathbf{e}_{[1]}\\
        \mathbf{e}_{[2]}\\
    \end{bmatrix},
\end{equation*}
on which we decode $\mathbf{e}_{[0]}$, $\mathbf{e}_{[1]}$, and $\mathbf{e}_{[2]}$ sequentially. Suppose that $\mathbf{e}_{[0]}$ has been decoded and \emph{committed}, that is, its value stays fixed while we decode $\mathbf{e}_{[1]}$ and $\mathbf{e}_{[2]}$. Moving its contribution to the left-hand side gives
\begin{equation*}
    \label{eq:imprint-applied-dem}
    \begin{bmatrix}
        \mathbf{d}_{[1]}\\
        \mathbf{d}_{[2]}\\
    \end{bmatrix} \oplus \begin{bmatrix}
        H_{[1, 1]}\mathbf{e}_{[0]}\\
        \mathbf{0}\\
    \end{bmatrix} = \begin{bmatrix}
        H_{[1, 0]} &\\
        H_{[2, 1]} & H_{[2, 0]}\\
    \end{bmatrix}\begin{bmatrix}
        \mathbf{e}_{[1]}\\
        \mathbf{e}_{[2]}\\
    \end{bmatrix}.
\end{equation*}
We call the vector $H_{[1, 1]}\mathbf{e}_{[0]}$ the \emph{boundary imprint}, or \emph{imprint} for short. It is the effect of the committed error mechanisms on the next decoding problem, the next \emph{window}. Similar quantities are defined in earlier work~\citep{skoric_parallel_2023,huang_improved_2023,bombin_modular_2023,gong_toward_2024}. Here, we define the imprint formally on a DEM \eqref{eq:imprint-def} and make it an explicit output of the sliding-window protocol \eqref{eq:sliding-window-protocol}.
\begin{figure}
    \centering
    \includegraphics{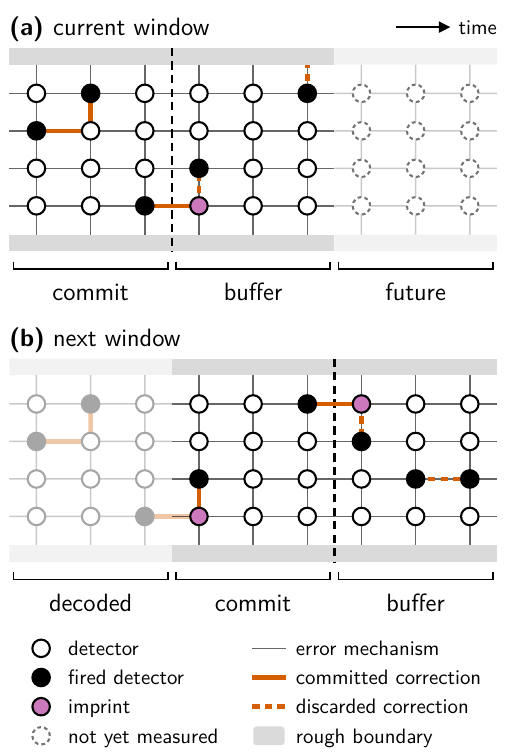}
    \caption{Sliding-window decoding of a distance-$5$ repetition code, with three commit and three buffer rounds. (a) The current window commits the correction in its commit rounds and discards the one in its buffer rounds. A committed correction that crosses the commit boundary leaves an imprint. (b) The next window treats the imprint as a fired detector and decodes the former buffer rounds again. With the newly measured rounds, it replaces one discarded correction with a more likely one. In the terms of \citet{skoric_parallel_2023}, a fired detector is a defect, an imprint is an artificial defect, and the open boundary is the rough top time boundary.}
    \label{fig:window-imprint}
\end{figure}
Formally, let $c$ be the last committed unit. For a unit $i>c$, we define the imprint $\mathbf{b}_{[i,c]}$ as
\begin{equation}
    \label{eq:imprint-def}
    \mathbf{b}_{[i,c]}=\bigoplus_{j=i-c}^{\min(i,s)}H_{[i,j]}\,\mathbf{e}_{[i-j]}.
\end{equation}
It collects the effect of the committed error mechanisms on $\mathbf{d}_{[i]}$ and vanishes for $i>c+s$. The next window decodes $\mathbf{d}_{[i]}\oplus\mathbf{b}_{[i,c]}$ in place of $\mathbf{d}_{[i]}$.

A window also needs a \emph{buffer}. The error mechanisms of the last units of a window also flip detectors of later units, which the window does not contain. The window therefore ends in an \emph{open boundary}, near which the decoder sees only part of the syndrome and its correction is unreliable. In \Cref{fig:window-imprint}(a), the current window corrects the fired detector in its last round with an error mechanism at the code boundary. The next window also sees a fired detector in the following round and finds a more likely correction that joins the two (\Cref{fig:window-imprint}(b)). A correction becomes reliable once enough later rounds have been observed~\citep{dennis2002topological}. A window therefore commits only its earlier units and uses its later units as a buffer, which the next window decodes again. The detectors beyond the open boundary can change the correction in the commit region only through a connected set of error mechanisms that spans the buffer~\citep{skoric_parallel_2023}. We use a buffer of $d$ rounds, where $d$ is the code distance, since it upper-bounds the circuit-level distance of the decoding problem. Such a set is then at least as large as a logical error and about as unlikely, so the open boundary does not dominate the logical error rate. The decoder thus decodes the current window, commits part of the result, hands the imprint to the next window, and slides the decoding region forward. \Cref{fig:window-imprint} shows the procedure. Earlier work applied sliding-window decoding under Pauli noise only, for matching~\citep{skoric_parallel_2023} and for BP-based decoders of qLDPC codes~\citep{huang_improved_2023,gong_toward_2024}.

Under loss, the ownership rule extends to the gauge mechanisms $\mathbf{g}^{(w,\,l)}$ and the baseline shifts $\mathbf{s}^{(w,\,l)}$ of \eqref{eq:loss-dem}, which contribute to the imprint $\mathbf{b}$ like the Pauli error mechanisms, and each unit also carries its \emph{loss structure}, the probability distribution over its loss locations. We do not enforce the consistency of the loss locations $\mathcal{A}$ across windows. Once a loss location $(w,\,l)$ is committed, mutual exclusivity forbids every later location on $w$, so this is an approximation for a wire that crosses the commit boundary.

Altogether, we define the \emph{sliding-window decoder} protocol to be a function:
\begin{equation}
    \label{eq:sliding-window-protocol}
    \mathcal{D}: (\mathbf{x}_{\tx{commit}}, \mathbf{x}_{\tx{buffer}})\mapsto(\mathbf{o}_{[c]}, \mathbf{b}_{[:, c]}),
\end{equation}
where $\mathbf{x}_{\tx{commit}}$ and $\mathbf{x}_{\tx{buffer}}$ are the imprint-applied detectors and loss flags in the commit region and the buffer region. The output $\mathbf{o}_{[c]}$ is the observable contribution of the commit region, the part of the sum \eqref{eq:sliding-window-dem-obs} over the commit units, and $\mathbf{b}_{[:, c]}=(\mathbf{b}_{[c+1,c]},\dots,\mathbf{b}_{[c+s,c]})$ collects the nonzero imprints left by the error mechanisms up to the end of the commit region.

A window is decoded on its \emph{window DEM}, which is composed of its commit and buffer units and of the last committed units that leave its incoming imprint. Windows with identical window DEMs are of the same \emph{kind}, and each kind of window needs only one decoder, that is, one compiled factor graph for BP and one trained model for the ML decoder. In our memory circuits, a unit consists of the $T$ rounds that end in a teleportation round. The syndrome extraction repeats, so the DEM is invariant under translation in time between two units $r_p\le r_e$, that is, $H_{[i,j]}=H_{[i',j]}$ for all $i, i'\in[r_p, r_e]$ and all $j$, with the same loss structure. The boundary effect of the state preparation persists before $r_p$, and the final transversal readout takes effect after $r_e$. This leaves three kinds of windows. The \emph{prologue} window contains the state preparation, the \emph{epilogue} window contains the final transversal readout, and the \emph{body} windows in between consist of the repeating units alone.

\section{Loss-aware Belief Propagation}
\label{sec:loss-bp}

In this section, we generalize the BP decoding algorithm to account for the correlations in the loss error model. First, \Cref{sec:loss-aware-factor-graph} presents the factor graph that describes the probability distribution of the errors. We partition the loss-induced errors of the linear approximation DEM and assign them to new variables and factors that enforce the mutual exclusion between loss locations. We also show how to construct this factor graph algorithmically for arbitrary Clifford circuits. Second, \Cref{sec:bp-algorithm} derives the equations for the messages of the sum-product algorithm on this factor graph, which completes our loss-aware generalization of BP. We then discuss how the new factor graph and its messages fit into the broader BP literature and how the factor graph improves decoding performance in the presence of atom loss. We further present the details of the atom loss decoder in \Cref{sec:results}. Finally, \Cref{sec:prior-robust} discusses the exactness of the distribution that the loss-aware factor graph represents, for both the loss-induced mechanisms and the Pauli errors.

\subsection{Loss-aware Factor Graph}
\label{sec:loss-aware-factor-graph}

Belief propagation decoders operate by passing messages along the edges of a factor graph. Factor graphs are bipartite graphs of \emph{variable} nodes and \emph{factor} nodes that represent how a probability distribution factorizes. The variable nodes are the random variables of the system, and each factor node encodes the joint probability of the variables it connects to. The edges therefore encode the correlations between variables.

\begin{figure*}
    \centering
    \includegraphics{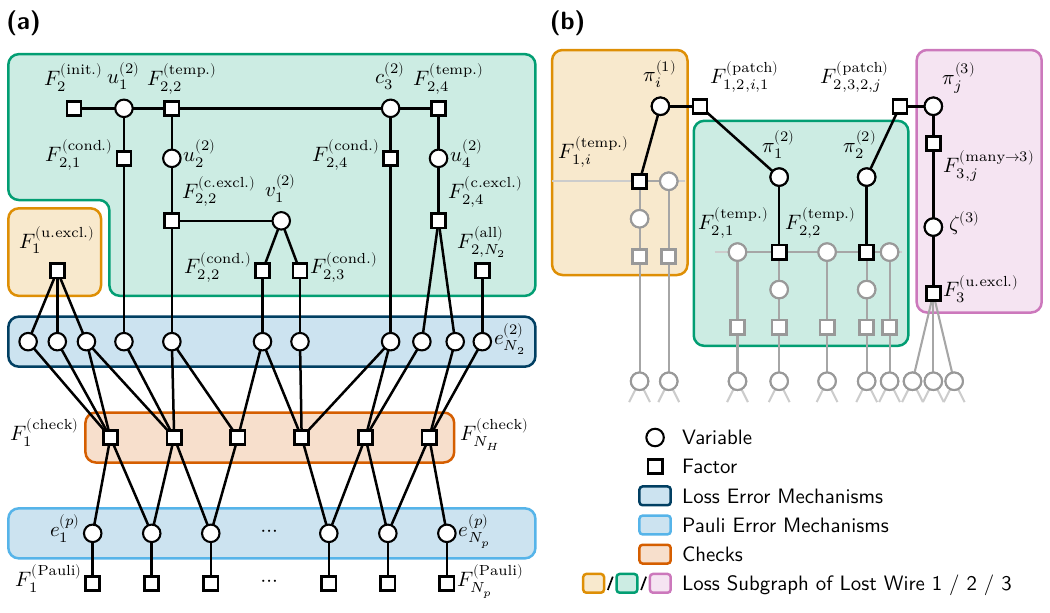}
    \caption{(a) Loss-aware factor graph for two lost wires. Loss subgraphs for two qubit life cycles, 1 and 2, are appended onto the standard decoding graph of error mechanisms and check factors. The added subgraph enforces mutual exclusion between loss locations. For qubit 1, we add a single exclusion factor that enforces correlations between the error mechanisms, resulting from simplifying a full ladder. Qubit 2 gets a full ladder graph. Mechanisms can occur at specific locations if they connect to $u^{(2)}$ variables, or can be common to multiple locations if they connect to $c^{(2)}$ nodes. Fusion rules introduce additional structure in the form of $v$ nodes and exclusion factors to simplify the graph. (b) Correlation patches connecting three lost wires. The added $\pi,\zeta$ variables track specific loss locations, and $F^{(\tx{patch})}$ factors allow one to correlate these specific locations for different qubit life cycles. These patch factors can be applied to both the full ladders and the simplified exclusion factors, as with the $1$--$2$ and $2$--$3$ connections, respectively.}
    \label{fig:loss-aware-factor-graph}
\end{figure*}

For quantum error-correcting codes under standard circuit-level noise, the factor graphs are Tanner graphs representing the detector error models. The variable nodes are taken to be the error mechanisms, and the factor nodes, which we call check factors, are the detectors, the rows of the check matrix $H$ (\Cref{sec:dem}). The error mechanisms have independent probability distributions~\citep{higgott_sparse_2025}, so the check factors are the only factors that connect variables. Atom loss correlates the error mechanisms, so this independence no longer holds (\Cref{sec:loss-dem}). The prior-averaged DEM ignores the correlations and treats loss as independent~\citep{baranes_leveraging_2026}. We instead extend the factor graph to include them. \Cref{fig:loss-aware-factor-graph} shows the extended factor graph, including the extra variables and factors we use to enforce the mutual exclusion between loss locations and to build in correlations between correlated losses on different qubits.

\subsubsection{Grouping the Mutually Exclusive Sets of Errors}
\label{sec:grouping-sets}

Atom loss introduces correlations between different physical error mechanisms in the form of mutual exclusion. To deal with these correlations, we group the \emph{loss error mechanisms}, that is, the gauge mechanisms and baseline shifts of the loss locations on lost wires (\Cref{sec:loss-dem}), into sets. A \emph{wire} is the life-cycle of a qubit from its state preparation to its measurement. We index the \emph{rungs} of wire $w$ by $l$. For now, a rung is a possible loss location on the wire, and \Cref{sec:fg-construction} defines it formally with an algorithm to fuse the locations.

In principle, we could enforce correlations by grouping loss error mechanisms by which rung (location) they belong to, and by introducing a factor to enforce the mutual exclusion between errors belonging to different locations on a wire. This method fits our framework but decodes poorly, because the errors are highly \emph{degenerate}. Degenerate errors occur at different locations but flip the same detectors and logical observables. Degenerate errors can greatly hinder the performance of BP since they introduce cycles in the graph~\citep{raveendran_trapping_2021,poulin_iterative_2008}. The cycles do not change the distribution that the factor graph represents. They do, however, create failure modes such as trapping sets, which stop message passing from computing the marginals. We therefore introduce extra variables and factors, the ladder, in order to represent the probability distribution on a graph without degeneracy, and with larger cycles. We further abstract from locations to rungs using simplification rules, with the same goal in mind. The graph is harder to describe, but loopy BP decodes it better. The simplification averages probabilities of different mechanisms, which can be an approximation for general circuits. For a broad class of circuits, including our memory circuits, the averaging is exact (\Cref{app:loss-induced-mech}).
To construct the ladder, we split the loss error mechanisms into the following three sets.

\begin{enumerate}
    \item The first set is the \emph{unique set}, $\mathcal{U}_l^{(w)}$. An error mechanism is contained in this set if it can physically occur at atom loss location $l$, and if it is not contained in a containment set.

    \item The second set is the \emph{containment set}, $\mathcal{C}_l^{(w)}$. An error mechanism is contained in this set if it can physically occur for atom loss at all rungs $j\leq l$.
    Note that we could similarly define \emph{anti-containment sets}, which contain the errors that can only physically occur for atom loss at $j\geq l$. An error can have a different probability at each rung. In that case, we merge its copies into a single error in the set, whose probability is the prior-weighted average over the merged copies (\Cref{app:loss-induced-mech}).

    \item The third and final set is the \emph{every-rung set}, $\mathcal{E}^{(w)}$. It is a special case of the containment set. An error mechanism is contained in this set if it can physically occur at every atom loss location along the wire. The average approximation applies here too.
\end{enumerate}

We group the errors into these sets based on which detectors and observables they flip. A physical mechanism belongs to one of the $\mathcal{C}_l^{(w)}$, to $\mathcal{E}^{(w)}$, or to one or more of the $\mathcal{U}_l^{(w)}$. If an error belongs to multiple unique sets, it will appear multiple times in the factor graph, and therefore be degenerate. For memory experiments, no errors will be degenerate and so this grouping is a partition. We enforce that only errors from a single unique set can occur. If the atom was lost at location $l$, then errors from $\mathcal{C}_j^{(w)}$ with $j\geq l$ can also occur and errors from $\mathcal{C}_j^{(w)}$ with $j< l$ are incompatible.

\subsubsection{Variables of the Factor Graph}
\label{sec:fg-variables}

We extend the standard factor graph with new nodes. With the exception of special correlation nodes, the nodes of the factor graph will all be binary variables over $\mathbb{F}_2$. This representation of the factor graph is not unique, since different choices of nodes can give the same distribution. We call a binary node \emph{active} if its value is 1 and inactive if it is 0. The factor graph will contain the following node types.
\begin{enumerate}
    \item \textbf{Pauli error mechanism.} The factor graph contains a Pauli error node $e_i^{(p)}$ for each Pauli error mechanism in the DEM.
    \item \textbf{Loss error mechanism.} There are also error nodes $e_i^{(w)}$, which come from the $H^{(w, \,l)}$ for any $(w, \,l)$ pair such that $w\in\mathcal{F}$. In the notation of \eqref{eq:loss-dem}, $H^{(w,\,l)}:=[H_{\tx{gauge}}^{(w,\,l)}\ \ \mathbf{s}^{(w,\,l)}]$, so these nodes are the loss error mechanisms of the wire. For simplicity, we treat baseline shifts as loss error mechanisms with probability of $1$ conditioned on loss.
\end{enumerate}
These variables account for all possible error mechanisms from the linear approximation DEM~\citep{baranes_leveraging_2026,perrin_quantum_2025}. They are also the nodes that participate in the checks, as per \eqref{eq:loss-dem}.
To model correlations, we extend the factor graph with the following variable nodes. These nodes form the ladder portion of the graph, named for its structure of rungs and visual resemblance to a ladder.
\begin{enumerate}
    \setcounter{enumi}{2}
    \item \textbf{Unique set variables.} Denoted by $u_l^{(w)}$, with $w\in\mathcal{F}$ and $l$ a counting index over locations. These variables indicate whether a given mutually exclusive set of errors $\mathcal{U}_l^{(w)}$ has occurred. In other words, $u_l^{(w)}$ active indicates at which \emph{rung} of the ladder the loss occurred, and therefore which errors may fire.
    \item \textbf{Containment set variables.} We label these variables $c_l^{(w)}$. If the variable $c_l^{(w)}$ is active, then atom loss occurred before location $l$. If this is the case, it then follows that $c_j^{(w)}$ must be active for $j>l$. These variables indicate the containment sets from which error mechanisms can occur.

    \item \textbf{Subset variables.} To simplify the ladders, we will sometimes employ \emph{subset} variables, which we will denote by $v_i^{(w)}$. These nodes arise from simplifications to the ladder. In particular, they arise when two similar rungs are fused and the subset variable marks which of the original locations held the loss. This is important for enforcing mutual exclusion. For example, if we choose our rungs $u_l^{(w)}$ to represent syndrome extraction rounds in a memory experiment, then the subset nodes may represent precise loss locations that can occur during the round, which then connect to their corresponding error mechanisms from the loss-aware DEM.

    \item\textbf{Three-state loss variables.} Three-state loss variables correlate the loss locations of two different wires. Unlike the other variables, they are not binary. Their states $-1$, $0$, and $1$ mean that the atom was lost before, at, or after the location of the node. The ternary structure reduces the number of cycles in the factor graph compared to encoding the same information in binary variables.
    These variables are only present in the graph when the circuit contains correlated loss channels between two atoms. We will label these three-state loss variables $\pi_{l}^{(w)}$.

    \item\textbf{Many-state loss variables.} Many-state loss variables are generalizations of the three-state variables. They are also used to mediate correlated loss between different wires, as will be seen when discussing the factors of the graph. A many-state variable has one state for each location on its wire, which we denote by $\lrcb{1,\dots,l_{\max}}$. We label the many-state variable of wire $w$ by $\zeta^{(w)}$. Similar to the subset variables, it arises when rungs are fused due to simplifications to the ladder, but we still need to mark the precise location. Here, we mark the location to discern whether the loss occurred as part of a two-qubit gate, where it may be correlated, or not.

\end{enumerate}

\subsubsection{Factors of the Graph}
\label{sec:fg-factors}

To enforce the correlations between the variables and assign them their joint probabilities, we define the following factors.

\begin{enumerate}
    \item \textbf{Check factors.} These factors connect to both Pauli and loss error mechanisms. They enforce that the errors satisfy the syndromes. They are defined the same as for standard decoding~\citep{richardson_modern_2008}, and are given by \eqref{eq:check-factor}. We label them $F_k^{(\tx{check})}$, with $k$ indexing the checks.

    \item\textbf{Pauli probability factors.} These factors assign the probabilities to the Pauli error mechanisms. The distributions of these error nodes are independent. They are given by \eqref{eq:pauli-factor-prior}. We label them $F_j^{(\tx{Pauli})}$, with $j$ indexing the error.

    \item\textbf{Every-rung error probability factors.} These factors assign the probabilities to the loss error mechanisms that can occur at any rung, i.e., $e_j^{(w)}$ such that $e_j^{(w)}\in\mathcal{E}^{(w)}$. These factors are independent, so there is one per every-rung error node. Its probability is the prior-weighted average over the fused errors. They are given by \eqref{eq:every-rung-prob-factor}. We label them $F^{(\tx{all})}_{w,j}$, with $w,j$ indexing the wire and error respectively.

\end{enumerate}

These first three factors are what appear in standard factor graphs for lossless decoding. The every-rung errors behave like independent Pauli errors. To model the mutual-exclusion statistics of the loss error mechanisms, we introduce new factors. The explicit equations for the factors can be found in \Cref{app:ladder-factors}.

\begin{enumerate}
    \setcounter{enumi}{3}
    \item \textbf{Conditional error probability factors.} These factors connect loss error mechanisms $e_j^{(w)}$ to a unique set variable, a subset variable, or a containment set variable. We present the first case, $u_l^{(w)}$, and the other cases are mathematically identical up to substitution of variable labels. We label the factor $F_{w,j}^{(\tx{cond.})}(e_j^{(w)},u_l^{(w)})$. This factor assigns the error mechanism its probability of occurring conditioned on its parent set node being active. It is given by \eqref{eq:cond-error-prob-factor}.

    \item\textbf{Temporal ordering factors.} These factors connect to unique set and containment set variables. There is one for each rung of the ladder connecting $u_l^{(w)},c_l^{(w)},$ and $c_{l+1}^{(w)}$. We label it $F_{w,l}^{(\tx{temp.})}(c_{l+1}^{(w)},c_l^{(w)},u_l^{(w)})$. The factor allows the following possibilities:
    \begin{enumerate}
        \item If the atom is lost before rung $l$, then it is also lost before rung $l+1$ and is not lost at rung $l$. In other words, $\lrp{c_{l+1}^{(w)},c_l^{(w)},u_l^{(w)}}=(1,1,0)$.
        \item If the atom is lost at exactly rung $l$, then it is lost before rung $l+1$ but is not lost before rung $l$, i.e., $\lrp{c_{l+1}^{(w)},c_l^{(w)},u_l^{(w)}}=(1,0,1)$.
        \item If the atom is not lost before rung $l+1$, then it is not lost at rung $l$ or before, but later, i.e., $\lrp{c_{l+1}^{(w)},c_l^{(w)},u_l^{(w)}}=(0,0,0)$.
    \end{enumerate}
    Any other configuration is causally impossible. If the atom is lost at rung $l$, the factor takes the value $\Prob{u_l^{(w)}=1}$, the probability of that event. Otherwise, it equals 1. The factor that accomplishes this in the general case is given by \eqref{eq:temp-order-factor}. These factors are slightly modified at the ends of the ladder, and when connected to three-state variables. The details of these modifications are presented in \Cref{app:temp-ordering-factor}.

\end{enumerate}

The temporal ordering and conditional error probability factors, along with the containment and unique set variables, are all one needs to construct a loss-aware factor graph enforcing the mutual exclusion statistics. The factors ensure that only unique and containment sets from consistent locations are active, and so their error may fire with the correct probabilities. There are, however, simpler ways of enforcing these statistics, especially in the cases without common errors between rungs. One can alternatively use \emph{mutual exclusion factors}, which enforce the statistics directly. We will use these factors in certain cases to simplify the factor graph. In particular, we will use them when combining many one-mechanism conditional error probabilities in sequence into a single factor that handles it all.

\begin{enumerate}
    \setcounter{enumi}{5}
    \item \textbf{Conditional mutual exclusion factors.} Each of these factors connects to one variable used to condition the distribution, and to a set of variables that are mutually exclusive. Without loss of generality, we will consider the case of mutually exclusive error mechanisms conditioned on a unique set variable. If the unique set variable is active, then at most one of the error mechanisms can be active. If the unique set variable is inactive, then no error mechanism can be active. The factor enforces these statistics and gives each outcome, including the outcome with no error, its conditional probability. The factor is given by \eqref{eq:cond-mutual-excl-factor}.
    When replacing the unique set variable or error mechanisms with variables from other classes, we simply substitute the labels in the equation.
    We label the factors $F_{w,l}^{(\tx{c.excl.})}(u_l^{(w)},\lrcb{e_\lambda^{(w)}}_{\lambda\in\Gamma})$.

    \item\textbf{Unconditional mutual exclusion factors.} Unconditional mutual exclusion factors are similar to conditional mutual exclusion factors, except they are not conditioned on any set variable. The factor enforces that at most one error mechanism can fire. The equation for the factor is very similar to that of the conditional mutual exclusion factor, and is given by \eqref{eq:uncond-mutual-excl-factor}. We label them $F^{(\tx{u.excl.})}_w(\lrcb{e_\lambda}^{(w)}_{\lambda\in\Gamma})$ for factors connected to a set $\Gamma$ of error mechanisms. This factor arises when there are no errors on a wire connected to set containment variables. In that case, we can enforce the exclusion between locations directly by connecting subset variables that replace the $u^{(w)}_l$, or error mechanisms directly if locations contain one each, at each rung directly to this factor.

    Unconditional mutual exclusion factors can additionally be connected to many-state loss variables. Active error mechanisms determine the value of the many-state variables. When no mechanism is active, any value of the variable is possible.

\end{enumerate}

The previously described factors allow one to construct the ladder for a single lost wire. Adding one such ladder per lost wire gives the full factor graph, in which the loss locations of different wires are independent. Our noise model, however, correlates the loss of the two atoms at a two-qubit gate. To include these correlations, we introduce \emph{correlation patch factors}. They connect to the three-state loss variables and correct, or patch, the independent distribution.

\begin{enumerate}\setcounter{enumi}{7}
    \item\textbf{Correlation patch factors.} These factors connect to two three-state loss variables from two different ladders, and allow us to add the correlated probability distribution into the model. Let $F^{(\tx{patch})}_{w_1,w_2,l_1,l_2}(\pi_{l_1}^{(w_1)},\pi_{l_2}^{(w_2)})$ be the factor connecting the two three-state variables $\pi_{l_1}^{(w_1)},\pi_{l_2}^{(w_2)}$ at locations $l_1,l_2$, on wires $w_1,w_2$. For these patches to apply the right correction, the probability of loss at each location must not depend on the loss at previous locations, as is the case for our noise model. At a high level, the patch works as follows. The two three-state variables tell the factor whether both atoms were lost at the location, or one was lost earlier and the other at the location. In these two cases the factor raises the probability to account for a correlated loss event. Otherwise, it corrects the probability for the absence of a correlated event (\Cref{app:corr-patch-explanation}).

    \item\textbf{Many-state prior factors.} These factors assign the location loss probability priors to the many-state variables, which indicate the location at which the atom was lost. Each factor connects to a single many-state variable $\zeta^{(w)}$ and is simply given by the probability of loss at each location, written explicitly in \eqref{eq:zeta-prior-factor}.

    \item\textbf{Many-to-three factors.} The correlation patch factors connect to three-state variables, but a wire with an unconditional mutual exclusion factor encodes its loss location in a many-state variable instead. We therefore introduce a deterministic factor $F_{w,l}^{(\tx{many}\rightarrow 3)}(\zeta^{(w)},\pi_l^{(w)})$ to translate between them, given by \eqref{eq:many-to-three-factor}. One many-state variable can be connected to many three-state variables via these factors, where each connection represents a location where a correlated loss can occur.

\end{enumerate}

\subsubsection{Algorithmically Constructing the Factor Graph}
\label{sec:fg-construction}

Under the linear approximation \eqref{eq:loss-dem}, we join the lossless factor graph and one factor graph per lost wire by connecting their error mechanism nodes to the same check factors. A diagram representing the full factor graph is presented in \Cref{fig:loss-aware-factor-graph}(a).

We construct the ladder graph of each wire as follows. Since losing an atom before or after a single-qubit gate yields the same outcome, we consider the equivalence class to obtain a minimal non-degenerate set of locations for a wire $w$. For each location, which we index by $l$ in time-increasing order, we assign a temporal ordering factor $F_{w,l}^{(\tx{temp.})}$ and containment set and unique nodes $u_l^{(w)},c_l^{(w)}$. The error mechanisms defined by $H^{(w, \,l)}$ are then assigned to these nodes. Mechanisms that are also present at every earlier location $k<l$ belong to $\mathcal{C}_l^{(w)}$, so we combine them and connect them to $c_{l+1}^{(w)}$. The other mechanisms belong to $\mathcal{U}_l^{(w)}$ and connect to $u_l^{(w)}$. Errors present for all $l$ get removed from the ladder and attached to every-rung factors, as is the case for $F_{2,N_2}^{(\tx{all})}$ in \Cref{fig:loss-aware-factor-graph}. Unlike \citet{baranes_leveraging_2026}, we compile each per-location DEM $H^{(w, \,l)}$ with the erase-determined method (\Cref{app:erase-determined}).

We then simplify the factor graph by fusing the nodes of neighboring locations into more abstract rungs, applying the following rules iteratively. For an arbitrary circuit, these simplifications are an approximation as we average conditional probabilities when merging nodes. As we iteratively merge locations into rungs, $l$ comes to index the rungs and $l_{\max}$ to count them. For simplicity, we abuse notation and let rungs and locations share the index $l$ and the count $l_{\max}$.
\begin{enumerate}
    \item  First, if a set containment variable $c_l^{(w)}$ node connects to no error mechanisms, we remove it and merge locations $l-1$ and $l$ into a new rung $l'$. Their unique set nodes $u_{l-1}^{(w)}$ and $u_l^{(w)}$ combine into a joint node $u_{l'}^{(w)}$, which connects to a conditional mutual exclusion factor.
    \item If $u_{l}^{(w)}$ or $u_{l-1}^{(w)}$ contained a single error mechanism, then that mechanism connects directly to the exclusion factor. If the unique set of an original location holds more than one mechanism, its node, $u_l^{(w)}$ or $u_{l-1}^{(w)}$, is promoted to a subset variable $v_i^{(w)}$, which connects to the exclusion factor. Its error mechanisms then connect to the subset variable through conditional error probability factors. These factors keep the mechanisms independent, as in the per-location DEM.  Both these cases can be seen at the $F_{2,2}^{(\tx{c.excl.})}$ factor of \Cref{fig:loss-aware-factor-graph}(a).
    \item If the error mechanisms (or error sets and subset nodes) are the same for $u_l^{(w)}$ and $u_{l-1}^{(w)}$, then they are combined with a prior-weighted averaged conditional probability. If one of the fused $u$ variables connects to no error mechanisms, its probability is folded into $\Prob{\emptyset_{w,l'}}$, the probability that none of the mechanisms of the exclusion factor fires given $u_{l'}^{(w)}=1$.
    \item Finally, if after fusion only a single $u^{(w)}$ and exclusion node remains on the ladder, then the $u^{(w)}$ is removed and the conditional exclusion becomes an unconditional exclusion, as is the case with the first wire of \Cref{fig:loss-aware-factor-graph}(a). With this construction, the ladder portion of the graph, that is, the subgraph of loss error mechanisms and the other loss variables and factors, is always a tree.

\end{enumerate}

The above algorithm settles the independent ladders for each wire, but if we choose to model correlated loss channels, we must also include the correlation patches. This can be done by identifying all rungs with correlated loss error mechanisms, and attaching the three-state variables to them. In the case where such rungs have been fused, we unfuse to allow for the correlation patches as required. For wires that have been fused into unconditional mutual exclusion factors, we attach a many-state variable which then connects to a three-state variable for each correlated gate on the wire. For example, in standard syndrome extraction, ancilla loss can be correlated with loss at every two-qubit gate of the check, and all the loss-induced errors are not common. Ancilla loss therefore becomes a mutual exclusion node connected to the errors from different locations along the wire. This mutual exclusion node connects to a many-state node, which connects to one three-state variable for each correlated loss channel. In general, the combined subgraph of all the ladders will no longer be a tree, despite each wire being a tree. Although cycles are introduced, we observed while implementing the algorithm that the patches generally led to increased performance. A depiction of the ladders for three wires connected by correlation patch factors is shown in \Cref{fig:loss-aware-factor-graph}(b).

\subsection{The Belief Propagation Algorithm}
\label{sec:bp-algorithm}

In this section, we present the BP algorithm on the loss-aware factor graph. We begin with a brief description of the sum-product and min-sum algorithms for computing marginal probabilities and decoding quantum codes (\Cref{sec:decoding-with-bp}), and follow up with the equations for the messages that generalize the algorithm to the loss-aware factor graph (\Cref{sec:loss-message-passing-rules}). We then review the techniques that improve BP on graphs with many loops, where the algorithm is no longer exact (\Cref{sec:mechanisms-scheduling}). Next, we compare the loss-aware factor graph with the prior-averaged DEM and show that it performs better (\Cref{sec:bp-comparison-main}). Finally, these concepts are combined in the BP ensemble of the BLT decoder (\Cref{sec:loss-aware-bp-stack}), which we apply in the sliding-window setting (\Cref{sec:bp-windows}).

\subsubsection{Decoding with Belief Propagation}
\label{sec:decoding-with-bp}

The \emph{belief propagation} algorithm aims to solve the decoding problem by passing messages locally along the edges of the factor graph. Messages start at a chosen set of nodes, travel along the edges, and are combined at each variable and factor by fixed update rules.
We will consider two variants, the \emph{sum-product} algorithm and the \emph{min-sum} algorithm.
Note that some sources use the term belief propagation to refer specifically to the sum-product algorithm, while others use it as an encompassing term for both the sum-product and min-sum algorithms, among others. We adopt the latter convention, as is usually the case in the literature for decoding quantum codes.

The sum-product algorithm computes the marginals of a probability distribution by passing messages locally along the edges of its factor graph~\citep{pearl_probabilistic_1988,kschischang_factor_2001}. These marginals can decode low-density parity-check (LDPC) codes~\citep{gallager_low-density_1963,mackay_good_1999,kschischang_factor_2001}. The prediction $\hat{\mathbf{e}}$ maximizes each bit-wise marginal of the error~\citep{richardson_modern_2008},
\begin{equation*}
    \hat{e}_i=\operatorname*{argmax}_{e_i}\Prob{e_i\mid\mathbf{d}},
\end{equation*}
where $\mathbf{d}$ are the observed detectors. The sum-product algorithm converges to the exact marginals when the factor graph is a tree. In practice, the factor graphs are not trees and contain many cycles. ``Loopy'' belief propagation on these graphs has however proven to be a reliable heuristic~\citep{murphy_loopy_1999,mceliece_turbo_1998}. Further, as the decoding rule is a bit-wise maximization, there is no guarantee that the algorithm will produce an error vector $\mathbf{e}$ that is consistent with the syndrome, i.e., an $\mathbf{e}$ such that $H\mathbf{e}=\mathbf{d}$. We will say BP has \emph{converged} when it produces a consistent $\mathbf{e}$. In practice, loopy BP is run until a maximum number of message-passing iterations is reached, with an early-stop if convergence is reached. Note that for the loss-aware factor graph presented in this work, we keep this definition of convergence based solely on the error mechanisms. We do not impose any constraint on the new variables we introduce for a shot to be converged.

The min-sum algorithm~\citep{mceliece_turbo_1998,emran_simplified_2014,fossorier_reduced_1999} is an alternative message-passing algorithm for decoding. It is also occasionally viewed as a simplification of sum-product. This algorithm instead aims to produce approximate solutions to the problem of maximizing the probability of $\mathbf{e}$ such that $H\mathbf{e}=\mathbf{d}$~\citep{kschischang_factor_2001,aji_generalized_2000}. This is the most-likely error (MLE) problem. The algorithm is a popular heuristic for decoding quantum codes~\citep{panteleev_degenerate_2021,roffe_decoding_2020,poulin_iterative_2008}, often combined with a secondary decoder that is guaranteed to converge. Both algorithms solve a proxy problem. They predict a single error, whereas decoding asks for the logical flips, that is, the most likely coset of errors with the same effect on the logical observables.

\subsubsection{Message Passing on the Loss-aware Factor Graph}\label{sec:loss-message-passing-rules}

In this subsection, we derive the sum-product messages on the loss-aware factor graph.
The main take-away from this section is that the messages follow simple equations. This allows for simple computation and numerical implementation of the message passing algorithm, and so decoding on the loss-aware factor graph is tractable and practical. We present some of the most important messages of the algorithm below.

Each variable node $v_i$ is binary and holds a \emph{belief} for each of its two values, $\mu_{v_i}(0)$ and $\mu_{v_i}(1)$, which the algorithm turns into probabilities. For binary variables, it is easier to work with the probability ratios, $\rho_{v_i}=\mu_{v_i}(0)/\mu_{v_i}(1)$, and logits, $\ell_{v_i}=\log\rho_{v_i}$.
For variable nodes, outgoing messages are always given by a product of messages, or a sum of the logarithms of messages.
To derive the messages from the factors, we follow the prescriptions of \citet{kschischang_factor_2001,richardson_modern_2008} for general factor graphs.
The messages from the check factors to the error mechanism nodes are given by the standard tanh or min-sum rules~\citep{richardson_modern_2008,roffe_decoding_2020,poulin_iterative_2008}. For the Pauli prior and many-state loss priors, the messages to the variables are simply the probabilities, i.e., the values of the priors. For the remaining factors contained in the ladder portion of the factor graph, the messages are derived in \Cref{app:message-derivation}. They are given by the following equations.

\begin{enumerate}
    \item \textbf{Temporal ordering factors.} The message from a temporal factor $F_{w,l}^{(\tx{temp.})}(c_{l+1}^{(w)},c_l^{(w)},u_l^{(w)})$ to the containment node $c_l^{(w)}$ is given by
    \begin{align*}
    &\ell_{{F_{w,l}^{(\tx{temp.})}\rightarrow c_{l}^{(w)}}} \\
    &\quad=\log\lrb{\exp\lrp{\ell_{c_{l+1}^{(w)}}+\ell_{u_l^{(w)}}}+ P_u}  - \ell_{u_l^{(w)}},
    \end{align*}
    the message to the containment node $c_{l+1}^{(w)}$ is given by
    \begin{align*}
    &\ell_{F_{w,l}^{(\tx{temp.})}\rightarrow c_{l+1}^{(w)}} \\
    &\quad=\log\exp\lrp{\ell_{c_l^{(w)}}+\ell_{u_l^{(w)}}} \\
    &\qquad{}- \log\lrb{\exp\lrp{\ell_{c_l^{(w)}}+\log P_u}+\exp\ell_{u_l^{(w)}}},
    \end{align*}
    and the message to the unique set node $u_{l}^{(w)}$ is given by
    \begin{align*}
        &\ell_{F_{w,l}^{(\tx{temp.})}\rightarrow u_{l}^{(w)}} \\
        &\quad=\log\lrb{\exp\lrp{\ell_{c_l^{(w)}}+\ell_{c_{l+1}^{(w)}}}+1} \\
        &\qquad{}-\log P_u-\ell_{c_l^{(w)}}.
    \end{align*}
    When the factor connects to a three-state variable, the messages gain extra terms and become \eqref{eq:msg-temp-to-ci-three-state}, \eqref{eq:msg-temp-to-cip1-three-state}, and \eqref{eq:msg-temp-to-ui-three-state} in \Cref{app:message-derivation}, respectively.
    We have used the shorthand $P_u:=\Prob{u_l^{(w)}=1}$ to simplify notation.
    For the special case of the boundary temporal ordering factor, the messages are given by \eqref{eq:app-msg-final-temp-to-u}, \eqref{eq:app-msg-final-temp-to-u-three-state}, \eqref{eq:app-msg-final-temp-to-c}, and \eqref{eq:app-msg-final-temp-to-c-three-state} in \Cref{app:message-derivation}.
    \item \textbf{Conditional error probability factors.} Without loss of generality, we consider a factor $F_{w,j}^{(\tx{cond.})}\lrp{e_j^{(w)},u_l^{(w)}}$. We'll use the shorthand $P_{|1}:=\Prob{e_j^{(w)}=1\mid u_l^{(w)}=1}$ and $P_{|0}:=\Prob{e_j^{(w)}=1\mid u_l^{(w)}=0}$ to simplify the notation. The message to the error variable $e_j^{(w)}$ is given by
    \begin{align*}
        &\ell_{F_{w,j}^{(\tx{cond.})}\lrp{e_j^{(w)},u_l^{(w)}}\rightarrow e_j^{(w)}} \\
        &\quad=\log\left[ (1-P_{|1}) + \exp\lrp{\log(1-P_{|0}) + \ell_{u_l^{(w)}} } \right] \\
        &\qquad{}-\log\left[ P_{|1} + \exp\lrp{\log P_{|0}+\ell_{u_l^{(w)}}} \right],
    \end{align*}
    and the message to the unique set variable $u_l^{(w)}$ is given by
    \begin{align*}
        &\ell_{F_{w,j}^{(\tx{cond.})}\lrp{e_j^{(w)},u_l^{(w)}}\rightarrow u_l^{(w)}} \\
        &\quad=\log\left[ P_{|0} + \exp\lrp{\log(1-P_{|0}) + \ell_{e_j^{(w)}} } \right] \\
        &\qquad{}-\log\left[ P_{|1}  + \exp\lrp{\log(1-P_{|1})+\ell_{e_j^{(w)}}} \right].
    \end{align*}

    \item \textbf{Mutual exclusion factors.} Without loss of generality, we consider the case of conditional mutual exclusion factors. The unconditional case is recovered by fixing the conditioning variable to 1. We'll also consider a factor $F_{w,l}^{(\tx{c.excl.})}\lrp{u_l^{(w)},\lrcb{e_{\lambda}^{(w)}}_{\lambda\in\Gamma}}$ connected to a set $\Gamma$ of error mechanisms. To simplify the notation, we'll use the shorthand $P_{\lambda|1}:=\Prob{e_\lambda^{(w)}=1\mid u_l^{(w)}=1}$. The message to an error node $e_m^{(w)}$ is given by
    \begin{align*}
        &\ell_{F_{w,l}^{(\tx{c.excl.})}\lrp{u_l^{(w)},\lrcb{e_{\lambda}^{(w)}}_{\lambda\in\Gamma}}\rightarrow e_m^{(w)}} \\
        &\quad=\log\biggl[ \exp\ell_{u_l^{(w)}} + \Prob{\emptyset_{w,l}} \\
        &\qquad\qquad{}+ \sum_{\lambda\in\Gamma\setminus m} \exp\lrp{\log P_{\lambda|1}-\ell_{e_\lambda^{(w)}}}   \biggr] \\
        &\qquad{}- \log P_{m|1},
    \end{align*}
    and the message to the conditioning variable is given by
    \begin{align*}
        &\ell_{F_{w,l}^{(\tx{c.excl.})}\lrp{u_l^{(w)},\lrcb{e_{\lambda}^{(w)}}_{\lambda\in\Gamma}}\rightarrow u_l^{(w)}} \\
        &\quad= -\log\biggl[\Prob{\emptyset_{w,l}} \\
        &\quad{}+ \sum_{\lambda\in\Gamma}\exp\lrp{\log\Prob{e_\lambda^{(w)}=1\mid u_l^{(w)}=1}-\ell_{e_\lambda^{(w)}}}\biggr].
    \end{align*}
    For unconditional exclusion factors that also connect to many-state variables, the messages gain extra terms, as for the temporal ordering factors. The messages with these extra factors are given by \eqref{eq:msg-uexcl-to-many-state} and \eqref{eq:msg-uexcl-to-error-manystate} in \Cref{app:message-derivation}.

    \item\textbf{Correlation patch factors.} The three-state variables are not binary, so the messages from the correlation patch factors act on the belief vectors $(\mu(-1),\mu(0),\mu(1))$ directly. We can also work with various ratios between the components of the vector, reducing the number of variables by one. Our implementation does this, but here we write the equations in terms of the beliefs for simplicity.
    The message passing on these vectors also follows simple rules. For a correlation patch factor connected to two three-state variables, the messages to one variable are given by a linear combination of the beliefs of the other, as given by \eqref{eq:msg-corr-patch-factor} in \Cref{app:message-derivation}.

    \item\textbf{Many-to-three factors.} Once again, we must work with the vectors of beliefs since these factors connect ternary three-state variables to many-state variables. For the many-to-three factors, the messages to one variable are simply sums of the beliefs of the other. The explicit equations for the messages are given by \eqref{eq:msg-many-three-to-pi} and \eqref{eq:msg-many-three-to-zeta} in \Cref{app:message-derivation}. Note that these factors must be defined explicitly to construct a proper bipartite factor graph. In the code, however, they are used implicitly and the sums of messages are tracked directly.
\end{enumerate}

\subsubsection{Mechanisms, Perturbations, and Scheduling}
\label{sec:mechanisms-scheduling}

As previously discussed, loops and cycles in the factor graph hinder the performance of the BP algorithm. The ladder adds the loss correlations without adding loops, but the Pauli subgraphs of quantum codes, such as the gross code of this work, contain loops of their own. These cycles are introduced by the structure of the code, as well as by the presence of correlated $Y$ errors in the noise model~\citep{maan_decoding_2026}. They do not arise from degenerate error mechanisms in the Pauli subgraph, which are fused when compiling detector error models~\citep{higgott_sparse_2025}. Further, unlike classical LDPC codes, qLDPC codes often contain different error patterns leading to the same syndrome. Loops and degeneracy make quantum codes much harder to decode than classical codes, for which BP alone performs well. For classical codes, the BP algorithm on its own is sufficient to obtain good performance. To deal with the loops and degeneracies in quantum codes, BP is often modified with various perturbations, additional mechanisms, and post-processing steps.

Many techniques improve BP, and they fall loosely into two classes. The first changes the message passing, through perturbed messages or through layers and schedules. The second changes the factor graph itself. Our BP ensemble (\Cref{sec:loss-aware-bp-stack}) uses three mechanisms of the first class, which we describe below: a layered schedule, a perturbation of the messages, and an ensemble of BP runs. \Cref{app:bp-variants} goes through related methods of both classes that it does not use. Those of the first class are broadly compatible with the loss-aware factor graph. Those of the second class are generally not, as modifying the graph may destroy the ladder structure.

First, an important aspect of the BP algorithm is the schedule in which messages are passed and received along the graph. There are three main variants for scheduling the message-passing updates: flooding (parallel)~\citep{kfir_parallel_2003}, serial (sequential)~\citep{sharon_efficient_2007}, and layered, which is a hybrid schedule that runs smaller parallel updates in sequence~\citep{hocevar_reduced_2004,du_crest_layered_2023}. All three schedules are compatible with the loss-aware factor graph and its message-passing equations, and are explored in \Cref{sec:bp-comparison-main}.
In this work, we use a mix of layered BP and serial BP.
In a layered schedule, check and variable nodes are partitioned into layers. Within each layer, messages are passed along the corresponding subgraph by a flooding schedule. In this work, we primarily use a \textit{colored layering}. We use 24 sub-layers of equal size, formed by a greedy coloring of the checks. The coloring takes the checks in decreasing order of how many other checks they share error mechanisms with, and places each check in the sub-layer that holds the fewest checks it shares a mechanism with. Checks updated together therefore share few mechanisms. The order in which layers are visited can be random or deterministic.

A popular mechanism in the first class is to perturb the messages. One example is to dampen the messages and pull them back to their original priors. This is the case for disordered memory BP (DMem-BP)~\citep{muller_improved_2025}, which we integrate in the BP ensemble of BLT. Other perturbations include normalized and offset min-sum, and masking~\citep{huang_single-scan_2006,chen_reduced-complexity_2005,panteleev_degenerate_2021,ye_priortilt_2026}. There exists a wide range of perturbations. We give further examples in \Cref{app:bp-variants}.

Finally, a common technique in the first class is combining many different BP runs. Many instances of the decoding problem are attempted, and their solutions combined to output a final prediction. Examples of this include Relay-BP~\citep{muller_improved_2025}, and the telescoping and hierarchical decoders of \citet{bhardwaj_high-rate_2026,zhao_towards_2026}. Each instance in the ensemble differs from the others through some mechanism, and the ensemble combines their results. If that mechanism is compatible with the loss-aware factor graph, so is the ensemble. This is the case for Relay-BP and the telescoping decoder, which inspired the BP ensemble of BLT. Other methods, such as parallel BP~\citep{wang_fully_2026} and Beam search~\citep{ye_beam_2025}, are discussed in \Cref{app:bp-variants}.

We offer further details on Relay-BP~\citep{muller_improved_2025}, as it is the particular strategy on which our decoder is built. For Pauli error mechanisms, the probability factor of each error mechanism $e_j$ sends it the prior logit $\Lambda_j(0) = \log[\Prob{e_j=0}/\Prob{e_j=1}]$ at every iteration. This message acts as a bias, and the belief logit $\ell_{e_j}$ is the sum of the bias and the messages from the checks. Memory BP replaces the bias at iteration $t$ by
\begin{equation*}
\Lambda_j(t) = (1-\gamma_j)\,\Lambda_j(0) + \gamma_j\,\ell_{e_j}\lrp{t-1},
\label{eq:memory-bp}
\end{equation*}
where $\ell_{e_j}\lrp{t-1}$ is the belief logit of $e_j$ after iteration $t-1$ and $\gamma_j$ is its memory strength.
With $\gamma_j = 0$ the bias is the prior at every iteration, which is standard BP. A positive $\gamma_j$ pulls the bias toward the mechanism's own belief from the previous iteration, and a negative $\gamma_j$ pushes it away. For a loss error mechanism, the message from the loss layer takes the place of $\Lambda_j(0)$, and the loss layer recomputes it at every iteration.
Further, Relay-BP employs \emph{early latching}: it checks at every iteration whether BP has converged, and the first converged iterate of a leg becomes that leg's solution and the starting point of the next leg. Each leg starts at a fixed iteration, even if the previous leg converged early, from the beliefs with which the previous leg ended. The algorithm restarts message passing with the check-to-variable messages set to zero.
The algorithm runs until a pre-determined number of legs converge.

Mechanisms from the second class, such as GARI~\citep{maan_decoding_2026} and automorphism transformations~\citep{koutsioumpas_automorphism_2025} are discussed in \Cref{app:bp-variants}. We do not integrate these methods in our decoder. They are not out-of-the-box compatible with the ladder factor graph, but can still be applied on the Pauli error mechanism subgraph.

\subsubsection{Impact of the Ladder on BP Performance}\label{sec:bp-comparison-main}

To justify extending the factor graph with the ladder, we first consider its impact on the plain loopy BP algorithm. Twelve rounds of the gross code are decoded for two variants of the circuit: standard syndrome extraction with one-bit teleportation every four rounds, and standard syndrome extraction throughout. We consider three different noise rates: 0.25\%, 0.4\%, and 0.5\%.
We decode each configuration with (1) the loss-unaware DEM, (2) the prior-averaged DEM~\citep{baranes_leveraging_2026}, and (3) the loss-aware factor graph. The latter two are built on the linear approximation DEM (\Cref{sec:loss-dem}) and differ only in how they treat the unknown loss location. One million shots of each configuration were decoded, 500k in each basis. High physical error rates were chosen to allow for statistical separation on few shots. For the prior-averaged DEM, we model the loss as purely independent.
For each configuration, we vary the number of BP iterations, and study how the convergence and logical error rate change. We count iterations as a round of layered BP~\citep{du_crest_layered_2023,hocevar_reduced_2004}, with 24 colored sub-layers (\Cref{sec:loss-aware-bp-stack}) visited in a fixed order, over the full factor graph.
For the loss-aware factor graph, each iteration also includes a pass of message-passing over the ladder subgraph. Different layerings are also investigated in \Cref{app:bp-comparison-bb}.

\begin{figure}
    \centering
    \includegraphics{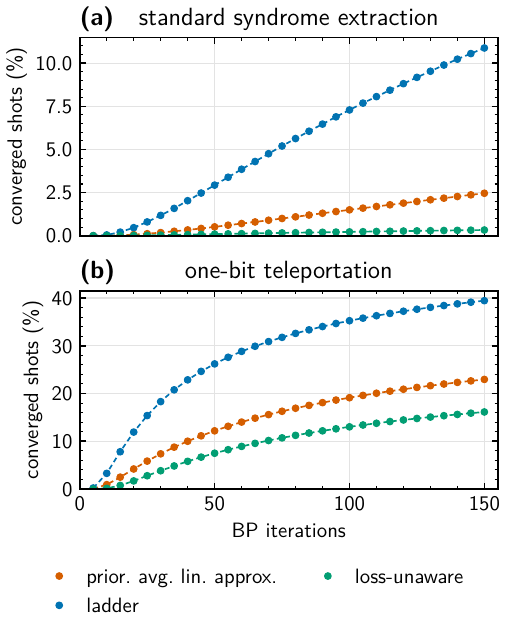}
\caption{Numerical study of plain BP decoding with the loss-unaware DEM, the prior-averaged DEM, and the loss-aware factor graph. Data are from a 12-round memory circuit of the gross code at $p=0.4\%$. (a) Convergence rate with standard syndrome extraction as a function of BP iterations. (b) Convergence rate for syndrome extraction with a teleportation round every 4 rounds.}
    \label{fig:bp-comparison-converged-dep0.002}
\end{figure}

\Cref{fig:bp-comparison-converged-dep0.002} presents the comparison for the 0.4\% noise rate circuit with standard syndrome extraction throughout. First, there is a substantial increase in convergence from the loss-unaware DEM to the prior-averaged DEM to the loss-aware factor graph. This is strong evidence that including more and more accurate descriptions of the probability distributions for loss helps BP find a solution. Second, the convergence rate in the teleportation circuit also increases, but by a smaller factor. This is expected, because atom loss matters less in teleportation circuits~\citep{perrin_quantum_2025,baranes_leveraging_2026}. The intuition is the following. In the standard circuit, an atom lost early cancels its gates for up to 12 remaining rounds, which causes many Clifford errors. For a teleportation circuit, the gates will only be canceled until the next teleportation round, which is at most 4 rounds away. Hence, the same loss introduces far fewer errors in the teleportation circuit. \Cref{app:bp-comparison-bb} shows that the ladder's higher convergence does not cost logical error rate, and that the results hold at the other two noise rates and for other layerings, including flooding and serial schedules.

\begin{figure}
    \centering
    \includegraphics{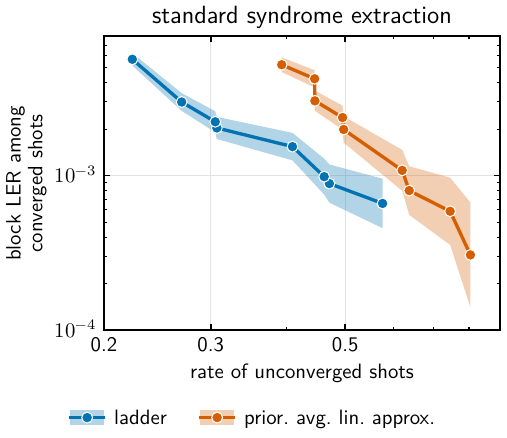}
    \caption{LER as a function of convergence rate for tuned relay variants on 12 rounds of standard syndrome extraction of the gross code at $p=0.4\%$. Each point was the highest converging relay configuration with error bars under a given LER threshold. For a given LER, the tuned ladder generally leads to better convergence.}
    \label{fig:bp-comparison-relay-standard}
\end{figure}

We next consider the effect of the loss-aware factor graph on a variant of Relay-BP~\citep{muller_improved_2025}. We sweep various parameter configurations on the one-bit teleportation and standard memory circuits at the 0.4\% noise point. Each configuration sees 100k shots, 50k in the $X$ basis and 50k in the $Z$ basis. At each of several LER thresholds, we pick, separately for the loss-aware factor graph and for the prior-averaged DEM, the configuration with the highest convergence whose LER is below the threshold. Note that for the comparison we consider the block LER, rather than the LER per round. In both cases, we use the production schedule of 24 colored sub-layers.
The configurations are all combinations of the parameter values of \Cref{tab:relay-comparison-parameters} (\Cref{app:bp-comparison-bb}). These parameter configurations were chosen after initial cruder sweeps helped narrow down the parameter space. The sweep is not exhaustive, but the trend holds over every configuration probed. \Cref{fig:bp-comparison-relay-standard} shows the convergence and logical error rate of the best configuration of each factor graph at each LER threshold for the standard syndrome extraction circuit. The results for the teleportation syndrome extraction circuit are presented in \Cref{fig:bp-comparison-relay-teleportation} in \Cref{app:bp-comparison-bb}. The exact numbers are also presented in \Cref{tab:relay-comparison-standard,tab:relay-comparison-onebit}.
We present the best results at each LER threshold since it is always possible to trade off convergence for logical error rate when tuning the BP variant. This phenomenon was also encountered while tuning the BP ensemble of \Cref{sec:loss-aware-bp-stack}. As in the plain BP experiments, the loss-aware factor graph improves convergence at similar logical error rates. Overall, these experiments justify the use of the loss-aware factor graph over the prior-averaged DEM.

\subsubsection{The Loss-aware BP Ensemble}\label{sec:loss-aware-bp-stack}
In this section, we describe the BP ensemble behind the results of \Cref{sec:results-results}. It builds on Relay-BP~\citep{muller_improved_2025} and on the ensemble methods of the telescoping decoder~\citep{bhardwaj_high-rate_2026}, with three main changes. First, we design a schedule for the loss-aware factor graph that uses the tree structure of each ladder for better convergence, and colored sub-layers of checks whose logic can be shared on an FPGA. Second, we merge Pauli and loss error mechanisms that flip the same detectors and observables, which removes a degeneracy that hinders convergence. Third, we design an acceptance rule that votes over parallel passes at fixed read points, which improves the confidence calibration and fits the decoder to a fixed latency budget.

The factor graph is separated into two layers. The ladders and the loss error mechanisms compose the \emph{loss layer}, and the check factors and all error mechanisms compose the \emph{Pauli layer}. One \emph{iteration} of BP sweeps the loss layer first and then updates the Pauli layer. Within the loss layer, we pass messages in a serial schedule from the leaves of each ladder to its root and back, using the sum-product algorithm with the message-passing rules of \Cref{sec:loss-message-passing-rules}. We choose a serial schedule since a sweep in both directions makes BP exact on a single ladder. Our decoder includes the correlation patch factors, so although the subgraph for each wire is a tree, the full loss subgraph may contain cycles. The ladder from each wire still acquires exact marginals from a single sweep. Once per iteration, however, a patch factor exchanges messages between its two ladders, passing information between the two which will allow the ladder to include correlation information in its next pass.

We separate the Pauli layer into \emph{sub-layers}, formed by the colored layering of \Cref{sec:mechanisms-scheduling}, and run a layered BP schedule~\citep{panteleev_degenerate_2021,hocevar_reduced_2004,du_crest_layered_2023} on them. We use a layered schedule for two reasons. First, layered and serial schedules typically converge in fewer iterations than flooding~\citep{hocevar_reduced_2004,sharon_efficient_2007}. Second, a layered schedule lets the check logic of one sub-layer serve every sub-layer in turn, so the logic of one pass of our BP ensemble is of the size of one FPGA (\Cref{app:fpga-area}). A flooding schedule would need logic for every edge of the window at once. Messages between the check factors and the error mechanisms are computed using standard min-sum, as in \citet{muller_improved_2025,roffe_decoding_2020}. As an extra perturbation, the sub-layers are visited in a random order that changes from one iteration to the next.

About 80\% of the loss error mechanisms of our memories flip the same detectors and observables as a Pauli mechanism. Once the loss flags of a shot make such a loss error mechanism possible, the two identical mechanisms introduce a degeneracy into the factor graph, which hinders the decoder's convergence (\Cref{sec:grouping-sets}). For that shot, we remove the Pauli mechanism from the factor graph and fold its probability into the loss error mechanism. A loss error mechanism outside the ladders takes as its prior the probability that exactly one of the two mechanisms fires. For a loss error mechanism on a ladder, the conditional factor lets it fire with the Pauli probability when its set variable is inactive, and with the probability that exactly one of the two mechanisms fires when the set variable is active.

We run Relay-BP (\Cref{sec:mechanisms-scheduling}) on all error mechanisms, with the message from the loss layer in place of the prior logit $\Lambda_j(0)$ of each loss error mechanism. The initial 80 iterations form the first leg of the relay and use the same memory strength $\gamma_j = 0.1$ for every mechanism. We then continue with the later legs of the relay, each of 20 iterations, whether or not the first leg converged, and stop once an answer is accepted (see below). For each later leg, we draw a new memory strength for every mechanism uniformly from $[-0.15, 0.65]$. We call one run of the relay a \emph{pass}.

The acceptance rule combines two ensemble methods to boost our decoder's performance. The first method is \emph{quorum acceptance}~\citep{bhardwaj_high-rate_2026}. A pass stops at its third converged leg. It has an answer only if the three converged legs agree on their predicted logical flips, and it then returns the lowest-weight of the three corrections. We depart from \citet{bhardwaj_high-rate_2026} by not applying the quorum to the first leg. During the first leg, a pass that has converged takes that solution as its answer. Afterwards, a pass needs the quorum, and a converged first leg counts as one of the three legs.

The second method is a \emph{parallel-pass vote}. We run nine passes of our loss-aware Relay-BP in parallel. The passes differ only in their random choices. Each pass uses its own seed for tie-breaking in the greedy coloring, so it has its own sub-layers. Each pass also draws its own order of visiting the sub-layers and its own memory strengths for the later legs. We compare the passes at a sequence of read points, which are fixed iteration counts, one per latency budget. The budgets double from 1/16\,ms to 8\,ms, and the time of each read point lies at or below its budget (\Cref{app:fpga-latency}). At each read point, we take the passes that have an answer and group them by their predicted logical flips. We accept the largest group if it has at least two passes and more passes than every other group, and return the correction of a representative pass. Otherwise, we continue to the next read point. The only exception is the last read point that the decoder uses, the one of its latency budget, which is $n$\,ms for BLT-$n$ and BP$n$+ML. If no group wins the vote there, we accept the answer of a single pass, and when no pass has an answer, we hand the decoding problem to the ML decoder (\Cref{sec:mld}).

\subsubsection{Sliding-window Decoding with BP}\label{sec:bp-windows}
The loss-aware factor graph is the one part of our decoder that does not fit the windows of \Cref{sec:sliding-window} directly, as consecutive code blocks are live at the same time during a teleportation round (\Cref{sec:memory-circuit}). Every window boundary therefore cuts through some wires, and through the ladders built on them. This raises two issues. First, a ladder can straddle the boundary between a window's commit region and its buffer. The window then commits some of the ladder's error mechanisms, and the next window decodes the others. Second, at the end of a window, some atoms are still live, and the window does not have the readout that heralds whether they were lost.

However, cutting the units at the teleportation readouts keeps both issues small, since each wire then lies within one unit except near its ends. Given this, we use two approximations. First, at a commit boundary, the earlier window commits the mechanisms owned by its commit units, and the later window decodes the rest of the ladder with the committed mechanisms removed from its factor graph rather than fixed to their committed values. The removed mechanisms then give no evidence. Their probability is folded into the $\Prob{\emptyset_{w,l}}$ of their mutual exclusion factor, and the rung probabilities $\Prob{u_l^{(w)}=1}$ stay unchanged. The same treatment serves a window that follows one committed by the ML decoder, which hands over the imprint but no error mechanisms. Second, at the end of a window, we treat the atoms of the new code block as not lost and include no ladder for them, as for any atom whose loss is not heralded. Their mechanisms in the window lie in its buffer, so the window never commits them, and the next window decodes them with their readout.

\subsection{Accuracy of the Linear Approximation}
\label{sec:prior-robust}
The exact model of a shot is the DEM of the circuit with all of the shot's losses applied, so it depends on where every atom was lost. A decoder cannot afford to decode every combination of loss locations in a shot. Our decoder instead uses the linear approximation of \eqref{eq:loss-dem}, which leaves out how losses interact with each other and with Pauli errors. The two models can therefore differ in their mechanisms (\Cref{sec:prior-robust-gauge}) and in the Pauli priors near a lost atom (\Cref{sec:prior-robust-pauli}). We show that neither difference measurably affects our decoder.

\subsubsection{The Mechanisms}
\label{sec:prior-robust-gauge}
Each gauge mechanism has probability $1/2$. Any combination of a shot's gauge mechanisms therefore flips a pattern of detectors and observables at no cost to the probabilistic model. We call these patterns the \emph{gauge vectors} of the shot. The linear approximation is exact for decoding if every set of Pauli errors explains the same syndromes in both models, with the same logical cosets and the same probability. Aside from shifts in Pauli priors (later addressed in \Cref{sec:prior-robust-pauli}), three differences could break this.

\paragraph{Missing gauge vectors.}
The exact model could have a gauge vector that the linear approximation lacks. The decoder could then fail to explain a pattern that real shots produce, or have to use Pauli errors to explain detectors that the exact gauge mechanisms flip for free.

\paragraph{Missing Pauli mechanisms.}
A loss also changes what a Pauli error flips, since a canceled gate no longer copies the Pauli error onto its partner. The linear approximation keeps only the lossless patterns. It still has the Pauli error if the real pattern is a lossless pattern plus a gauge vector to randomize the changed flips, which is the usual case (\Cref{fig:x-memory-support}(b)). Otherwise it needs several of its Pauli errors to produce the real pattern. In \Cref{fig:x-memory-support}(a) it needs two, so it weighs a Pauli error of probability $p$ near $p^2$.

\paragraph{Extra gauge vectors.}
The linear approximation can also have a gauge vector that the exact model lacks. We call it \emph{unreachable} if the exact model's Pauli and gauge mechanisms cannot flip its detectors (\Cref{fig:twice-lost}), and \emph{reachable} otherwise. With the exact Pauli priors, unreachable vectors change no logical coset's probability (\Cref{app:unreachable}), so a decoder that picks the most likely coset is unaffected by them. With a reachable vector, the decoder can explain a nonzero-cost error for free. Therefore, reachable vectors change logical coset probabilities.

See \Cref{app:linear-approx} for more detail. We checked for all three differences in our experiment. No gauge vector is missing on any shot that \Cref{sec:prior-robust-pauli} decodes. Pauli mechanisms are missing only at 144 loss locations, one per data atom in the first round of the $X$ memory. A reachable vector needs at least three losses at once (\Cref{app:reach-losses}), and at most 0.3\% of these shots hold one. At 95\% confidence, adding the missing Pauli mechanisms changes the logical error rate by less than 2\%, and removing the reachable vectors changes the logical error rate by less than 3\% (\Cref{app:linear-decoded}).

\subsubsection{The Pauli Priors}
\label{sec:prior-robust-pauli}
\begin{figure}
  \includegraphics{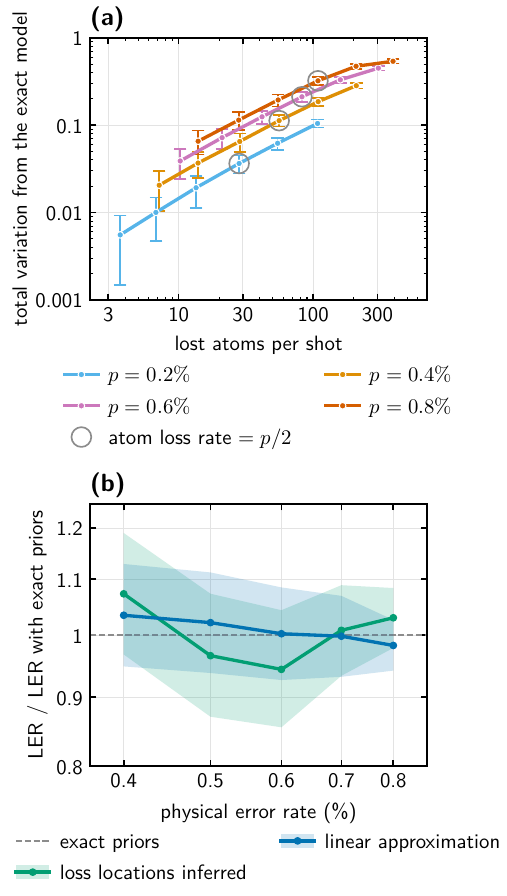}
  \caption{How far the decoder's error mechanism priors are from the true priors, and how this affects the logical error rate, averaged over $X$ and $Z$ memories. (a) Total variation between the decoder's loss model and the exact model of a shot. The data points of each $p$ cover the atom loss rates from $p/16$ to $2p$. (b) Logical error rate of BP$8$+ML over the logical error rate with the exact priors on the same shots. The bands are paired 95\% intervals.}
  \label{fig:prior-mismatch}
\end{figure}

Our decoder keeps the Pauli priors of the lossless circuit for every shot. However, a loss changes them in two ways: (i) Pauli noise on an atom after its loss no longer affects the circuit, and (ii) a canceled gate moves the probability of the Pauli errors that reach it to other mechanisms. With the loss locations known, the total variation between the decoder's priors and the exact ones grows with the number of atoms lost and with $p$ (\Cref{fig:prior-mismatch}(a)).

To check the impact of this effect, we decode the same set of sampled shots with BP$8$+ML under three settings (\Cref{fig:prior-mismatch}(b)). In two settings, the decoders are given where every atom was lost: one with the exact Pauli priors and the other with the lossless Pauli priors, as in the linear approximation DEM. The third setting is our decoder, which infers the loss locations with the ladder and decodes the linear approximation DEM. At 95\% confidence, neither the lossless priors nor the unknown loss locations raise the logical error rate over the exact priors by more than a factor of $1.19$, at any $p$ from 0.4\% to 0.8\%. Pooled over $p$, the linear approximation's priors raise it by less than 3\% (\Cref{app:linear-decoded}). Thus, although the decoder's priors are far from the exact ones in total variation (\Cref{fig:prior-mismatch}(a)), its logical error rate stays close to the one with the exact priors (\Cref{fig:prior-mismatch}(b)).

\section{Machine Learning Decoding}
\label{sec:mld}
In this section, we present the ML decoder of the BLT stack (\Cref{sec:decoder-overview}). We describe, in order, a transformer architecture whose attention follows the group structure of abelian LP codes (\Cref{sec:model}), its training as a full-shot decoder (\Cref{sec:full-shot}), its extension to sliding-window decoding with a recurrence-free training framework (\Cref{sec:window-ml}), and the optimizations that bring its inference within the latency budget of $1\,\tx{ms}$ (\Cref{sec:inference-optim}).

\subsection{Model Architecture and Preprocessing}
\label{sec:model}
In this subsection, we introduce an efficient transformer architecture for decoding abelian LP codes. We describe it for a full shot (\Cref{sec:full-shot}), and the window models of \Cref{sec:conditioned-obs-pred} are built from the same blocks. The rest of the paper does not depend on the architectural details, so a reader who is not interested in them can skip to \Cref{sec:gauge-fixing}.
\subsubsection{Tokens and Features}
\label{sec:feat}
As discussed in \Cref{sec:decoding-problem}, the decoder takes detector values and loss flags as input. Each detector compares the outcomes of a single check, so we assign one token to each $X$ check and one to each $Z$ check. An LP code is built from the regular representations of the lifting group $G$ (\Cref{sec:qec}), so each check corresponds to exactly one element $g\in G$. We distinguish the checks that share an element by their \emph{orbit}, a term borrowed from group actions. For the gross code, $G=\mathbb{Z}_{12}\times\mathbb{Z}_6$ has $72$ elements, and the two orbits are the $X$ checks and the $Z$ checks. The data qubits likewise form two orbits of $72$, one for each block column of $H_X$ and $H_Z$. We also add one \emph{observable token} per logical observable, similar to the classification (\texttt{CLS}) token of a transformer encoder. The output head reads the prediction from these tokens. For the gross code, this gives $72+72+12=156$ tokens, independent of the number of rounds.

Each check token has four feature segments. (i) \emph{Detectors.} Each detector belongs to one check and one round, so the token stores a multi-hot vector of its detectors over all rounds, including the final readout round. Under loss, a detector can also be \emph{dirty}, meaning that it depends on a lost measurement. In each round, we one-hot encode the three nontrivial states of the detector (fired, dirty, or both). (ii) \emph{Ancilla loss.} The ancilla of a check is measured once per round, so its loss flags form a multi-hot vector over rounds. (iii) \emph{Support loss.} Data qubits are not represented by tokens, so we assign the loss of a data qubit to every check whose support contains it. We sort the support of each check lexicographically, first by the orbit of each data qubit and then by its group element relative to the check, so that each support position refers to the same structural neighbor for every check in an orbit. (iv) \emph{Orbit one-hot.} This static one-hot vector distinguishes the $X$ and $Z$ check tokens at the same group element, which the $G$-equivariant positional encoding (\Cref{sec:grouprope}) places at the same position. Each observable token has its own learned embedding and carries no input-dependent features.

\subsubsection{Positional Encoding}
\label{sec:grouprope}
The features in \Cref{sec:feat} do not encode the position of a check. Position enters the model only through the attention scores, via a group rotary positional encoding (GroupRoPE). Scaled dot-product attention~\citep{vaswani2017attention} updates the embedding of token $i$ with a weighted sum of the \emph{value} vectors $\mathbf{v}_j$ of all tokens. The weights $a_{ij}\propto \exp\lrp{\mathbf{q}_i^\top \mathbf{k}_j/\sqrt{d_h}}$ are normalized over $j$, and $\mathbf{q}_i^\top \mathbf{k}_j$ is the \emph{score} between the \emph{query} $\mathbf{q}_i$ and the \emph{key} $\mathbf{k}_j$. The query, key, and value are learned linear maps of the token embedding $\mathbf{h}_i\in\mathbb{R}^{d_{\tx{model}}}$ (the residual stream of \Cref{sec:architecture}) to $\mathbb{R}^{d_h}$, where $d_h$ is the dimension of an attention head. The scores depend only on the contents of the tokens, so the layer is equivariant under every permutation of the tokens. A positional encoding should reduce this permutation symmetry to the symmetry of the decoding problem.

For sequences, this symmetry is the translation group $\mathbb{Z}$. Rotary positional encoding (RoPE)~\citep{su2024roformer} rotates two-dimensional slices of $\mathbf{q}_i$ and $\mathbf{k}_j$ by angles proportional to $i$ and $j$, so that the score depends on the positions only through $i-j$. These rotations are the realified irreducible representations (irreps) of $\mathbb{Z}$~\citep{lim2023positional,miyato2024gta}. For an LP code with an abelian lifting group $G$, the symmetry is $G$ itself. Translating every check and every data qubit by the same $h\in G$ leaves the check matrices $H_X$ and $H_Z$ unchanged. When the syndrome extraction schedule is also built from group translations, translating the detectors and the error mechanisms in the same way leaves the DEM unchanged. The decoding problem on the checks is therefore symmetric under $G$, and GroupRoPE builds this symmetry into the attention scores. The construction of GroupRoPE below follows \citet{miyato2024gta}, with the geometric attribute of each token replaced by its element of the lifting group and without the value rotation~\citep{garcia-castellanos_rove_2026}. A similar construction for finite cyclic groups has been noted by \citet{kogkalidis_algebraic_2024} and tested as an ablation in a decoder for BB codes~\citep{yan_efficient_2026}.

Every irrep of an abelian group is a character $\chi_\lambda(g)=e^{\tx{i}\theta_\lambda(g)}$, and its realification $R_\lambda(g)$ is the $2\times2$ rotation by the angle $\theta_\lambda(g)$. We split each attention head into two-dimensional slots, assign one character $\chi_\lambda$ to each slot $\lambda$, and rotate the query and key of a check token $i$ at $g_i$,
\begin{equation*}
\tilde{\mathbf{q}}_{i,\lambda}=R_\lambda(g_i)\,\mathbf{q}_{i,\lambda},\qquad \tilde{\mathbf{k}}_{i,\lambda}=R_\lambda(g_i)\,\mathbf{k}_{i,\lambda}.
\end{equation*}
Because $R_\lambda$ is an orthogonal representation, $R_\lambda(g_i)^{\top}R_\lambda(g_j)=R_\lambda(g_i^{-1}g_j)$, so slot $\lambda$ contributes
\begin{equation}
\label{eq:grouprope-score}
\tilde{\mathbf{q}}_{i,\lambda}^\top \tilde{\mathbf{k}}_{j,\lambda}=\mathbf{q}_{i,\lambda}^\top R_\lambda(g_i^{-1}g_j)\,\mathbf{k}_{j,\lambda}
\end{equation}
to the score between check tokens $i$ and $j$. The score depends on the positions only through the relative element $g_i^{-1}g_j$, which does not change when both checks are translated by $h$. The features of \Cref{sec:feat} are expressed relative to each check, so the translation moves the features of the check at $g$ to the check at $hg$ unchanged. Translating the input therefore changes neither the features that the check tokens carry nor the scores between them.

The observables do not share this symmetry. A translation generally maps a logical observable to a different logical operator, so the observables have no position in $G$. We therefore do not rotate the observable tokens, which is equivalent to placing them at the identity $e$ of $G$. By \eqref{eq:grouprope-score} with $g_i=e$ or $g_j=e$, the score between an observable token and a check token at $g$ depends on the absolute element $g$, so for these scores, GroupRoPE acts as an absolute positional encoding.

\begin{figure}
    \centering
    \includegraphics{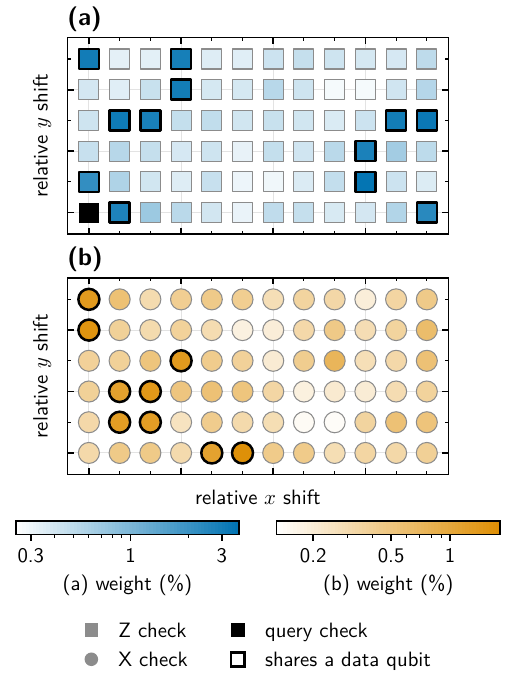}
    \caption{Attention weights of the trained full-shot decoder on the lossy $Z$ memory at $p=0.2\%$, from a $Z$ check (black) to (a) the $Z$ checks and (b) the $X$ checks, as a function of the relative element in $G=\mathbb{Z}_{12}\times\mathbb{Z}_6$, averaged over shots, layers, heads, and the $72$ $Z$ checks as queries. Outlined checks share a data qubit with the query check.}
    \label{fig:attention-torus}
\end{figure}

\Cref{fig:attention-torus} shows the attention weights of a trained full-shot decoder (\Cref{sec:full-shot}) as a function of the relative element, averaged over the query checks, shots, layers, and heads. The weights concentrate on the checks that share a data qubit with the query check, which shows that attention with GroupRoPE is expressive enough to learn the connectivity of the code. The checks that share no data qubit with the query check also receive non-negligible weight. A convolutional layer~\citep{gu_scalable_2026,staples_neural_2026} relates only neighboring checks and needs several passes to reach non-neighboring ones, whereas attention aggregates information from every check in a single layer.

\subsubsection{Model Architecture}
\label{sec:architecture}
The model consists of an embedding layer, a stack of transformer blocks, and an output head. The embedding layer, which is a bias-free linear map followed by RMSNorm~\citep{zhang2019root}, projects the features of each token into the residual stream $\mathbf{h}$. Each transformer block is a pre-norm block~\citep{xiong2020layer} that updates the residual stream by
\begin{align*}
\mathbf{z}&\leftarrow\tx{RMSNorm}(\mathbf{h}),\\
\mathbf{h}&\leftarrow \mathbf{h}+\tx{SD}_{p_{\tx{drop}}}\big(\sigma(W_g \mathbf{z})\odot \tx{MHA}(\mathbf{z})\big),\\
\mathbf{z}'&\leftarrow\tx{RMSNorm}(\mathbf{h}),\\
\mathbf{h}&\leftarrow \mathbf{h}+\tx{SD}_{p_{\tx{drop}}}\big(\tx{FFN}(\mathbf{z}')\big).
\end{align*}
Here $\tx{MHA}$ denotes multi-head attention~\citep{vaswani2017attention}, with GroupRoPE applied to the queries and keys. The sigmoid gate $\sigma(W_g \mathbf{z})$~\citep{qiu2026gated} scales each channel of the attention output before it enters the residual stream. $\tx{FFN}(\mathbf{z}')=W_2\big(\tx{SiLU}(W_1\mathbf{z}')\odot W_3\mathbf{z}'\big)$ is a SwiGLU feed-forward network (FFN)~\citep{shazeer2020glu} with hidden width $2.5\,d_{\tx{model}}$, where $d_{\tx{model}}$ is the width of the residual stream. $\tx{SD}_{p_{\tx{drop}}}$ denotes stochastic depth~\citep{huang2016deep}, which drops the residual branch of each sample with probability $p_{\tx{drop}}$. The probability $p_{\tx{drop}}$ increases linearly from $0$ in the first block to $0.1$ in the last. The output head, an RMSNorm followed by a linear map shared across all observable tokens, produces one logit per observable. \Cref{app:ml-models} lists the model configurations, and \Cref{app:ml-optimization} describes the optimization.

\subsubsection{Gauge Fixing}
\label{sec:gauge-fixing}
Decoding lossy circuits can additionally benefit from \emph{gauge fixing}. A loss flag tells the decoder that an atom was lost somewhere on its wire $w$ but not where. Consider the linear approximation DEM of \Cref{sec:loss-dem}. Suppose that the column spaces of $H_{\tx{gauge}}^{(w,\,l)}$ for all locations $l\in\{1,\dots,l_{\max}\}$ on $w$ share a nontrivial common subspace. When $w$ is lost, the gauge mechanisms then flip every vector $\mathbf{v}$ of this subspace with probability $\frac12$, wherever on $w$ the loss occurred. The detector vectors $\mathbf{d}$ and $\mathbf{d}\oplus\mathbf{v}$ are then equally likely, so the choice between them carries no information. In the absence of baseline shifts, this subspace is precisely the span of the every-rung set $\mathcal{E}^{(w)}$ of the loss-aware factor graph (\Cref{sec:grouping-sets}). The BP decoder removes these mechanisms from the ladder, because they can occur at every loss location and so do not depend on inferring where the atom was lost, and it fixes the gauge implicitly by decoding them as independent mechanisms. For the ML decoder, we instead remove this freedom from the input by fixing one convention. We fix the gauge only for the vectors of this subspace that flip no observable. They form a subspace, and we take a basis of it with the earliest detector of each basis vector as its pivot. When the pivot fires, we add the basis vector to $\mathbf{d}$, which clears the pivot. Gauge fixing removes a source of noise from the training data, and we apply it in training and at inference alike. \Cref{app:ml-data} describes the extension to sliding-window decoding.

\subsection{Full-shot Decoding}
\label{sec:full-shot}
The most direct use of the architecture of \Cref{sec:model} is \emph{full-shot} decoding. The network reads the detectors and loss flags of a whole memory experiment, from the state preparation to the final readout, and predicts all logical observables at once. We train it with the binary cross-entropy between the logit of each observable token and the sampled observable flip, together with an auxiliary loss on the check tokens (\Cref{app:ml-optimization}), and at inference, we threshold each logit at zero.

This loss is minimized by the posterior marginal of each observable given the input, and thresholding the marginals returns the most likely logical coset whenever the posterior probability of that coset exceeds $1/2$. This is the typical case in a full-shot experiment, because the final transversal readout closes the boundary and no time-like error crosses it without leaving a detectable syndrome. Two error patterns that produce the same detectors but different observables differ by a logical error $E_L$ of weight at least the circuit-level distance, which is at most $d$. The second pattern is as likely as the first only if the first contains at least half of the mechanisms of $E_L$. Hence, at a circuit-level distance of $d$, the logical coset is ambiguous only when at least $\lfloor(d+1)/2\rfloor$ of the fired mechanisms lie on a single logical error, and each such configuration is suppressed by a factor of $p^{\lfloor(d+1)/2\rfloor}$, where $p$ is the physical error rate. Independent per-observable classifier heads therefore suffice for full-shot decoding.

Training and evaluating the decoder require a sampler for circuits with atom loss. We therefore implement an efficient custom sampler that draws the loss locations, builds the gate-canceled circuit of each shot, and simulates it exactly with the stabilizer tableau simulation~\citep{aaronson2004improved} of Stim~\citep{gidney_stim_2021}. We use this sampler for the validation and evaluation data, but simulating a separate circuit for every shot is still too slow for training. We instead sample the training data from the linear approximation DEM of \eqref{eq:loss-dem}. Stim's Pauli-frame sampler draws the Pauli mechanisms on the circuit without loss, and the gauge mechanisms and baseline shifts come from a precompiled DEM for each sampled loss location. \Cref{app:training-distributions} describes the physical error rates of the training data. For circuits without baseline shifts, \citet{staples_neural_2026} recently introduced a Pauli-frame sampler that masks the gates on lost atoms and reaches a throughput similar to that of DEM sampling. We defer the implementation of the training samplers to \Cref{app:ml-data}.

\subsection{Sliding-window Decoding with the Machine Learning Decoder}
\label{sec:window-ml}
The sliding-window protocol \eqref{eq:sliding-window-protocol} requires the decoder of each window to provide two outputs, the observable contribution $\mathbf{o}_{[c]}$ and the imprint $\mathbf{b}_{[:,c]}$ of the commit units. An MLE decoder computes both from one error pattern, so they agree by construction. Most neural decoders, including ours, predict their outputs without inferring an explicit error pattern~\citep{bausch2024learning,senior2025scalable,gu_scalable_2026}, and nothing forces the two predictions to agree. This subsection formalizes the resulting consistency problem (\Cref{sec:obs-imprint-consistency}), resolves it by conditioning the observable prediction on the imprint (\Cref{sec:conditioned-obs-pred}), describes the recurrence-free training (\Cref{sec:teacher-forcing-training}), analyzes the errors that remain in the imprint prediction (\Cref{sec:imprint-robustness}), and tests each component with an ablation (\Cref{sec:sliding-window-ablation}).

\subsubsection{Observable--Imprint Consistency}
\label{sec:obs-imprint-consistency}
\begin{figure}
    \centering
    \includegraphics{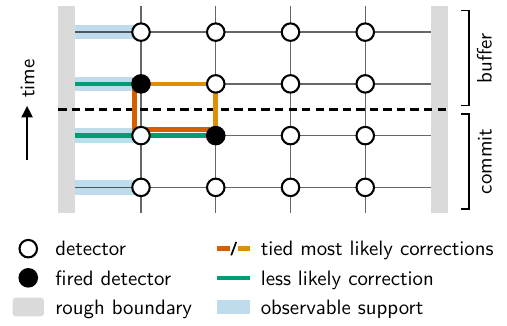}
    \caption{Target noise at the commit boundary, on a distance-5 repetition code under phenomenological noise with two commit and two buffer rounds. Horizontal edges are data errors, and vertical edges are measurement errors. Two detectors fire, one on each side of the commit boundary. Two corrections of weight 2 tie. They cross the boundary at neighboring checks, so they leave different imprints, and neither flips the observable. A correction of weight 3 matches both detectors to the rough boundary instead, which leaves no imprint and flips the committed observable.}
    \label{fig:window-target-noise}
\end{figure}

A window lacks the closed boundary of a full shot (\Cref{sec:full-shot}). Two error patterns that produce the same window detectors can differ by a space-time stabilizer that crosses the commit boundary. Such a stabilizer changes neither the detectors nor the total logical observable. It does change how the pattern is divided at the boundary, and with it the boundary imprint $\mathbf{b}_{[:, c]}$ and the window's observable contribution $\mathbf{o}_{[c]}$. Unlike in a full shot, two patterns with different targets are therefore not separated by the circuit-level distance, and their likelihoods can be equal or differ only by a factor of order $p$. In \Cref{fig:window-target-noise}, three corrections explain the same two fired detectors, two of equal weight and one that is heavier by one mechanism. Each of them corrects the error, yet each yields a different observable--imprint pair.

The posterior $\Prob{\mathbf{b}_{[:,c]},\mathbf{o}_{[c]}\mid\mathbf{x}}$ given the window input $\mathbf{x}$ is therefore multimodal in general, and targets derived from sampled error mechanisms carry \emph{target noise}: the same input occurs with different observable--imprint pairs. Independent per-bit outputs, which suffice in a full shot, converge to the per-bit marginals of this posterior. These marginals are less sharp than in a full shot. Thresholding such marginals can then mix bits from different pairs. In \Cref{fig:window-target-noise}, the two tied corrections leave each of their imprint bits with a marginal just below $1/2$ and the observable with a marginal of order $p$, so thresholding returns no imprint and no observable flip. Of the three corrections, the only one without an imprint flips the observable, so no likely correction produces this pair. Thresholding thus turns an error within the correctable weight into a logical failure.

The decoder, however, does not need to recover the true pair. We call an imprint \emph{valid} if some error pattern in the commit units reproduces the commit detectors and leaves this imprint. We call a pair \emph{consistent} if its imprint is valid and its observable lies in the most likely logical coset of the commit units conditioned on the imprint. A consistent pair that differs from the pair of the true error reaches the next window as additional detector flips, which that window can correct like physical errors (\Cref{sec:imprint-robustness}).

\subsubsection{Conditioned Observable Prediction}
\label{sec:conditioned-obs-pred}
We obtain a consistent pair in two stages by factoring the prediction autoregressively over the two outputs,
\begin{equation*}
    \label{eq:imprint-conditioning}
    \Prob{\mathbf{b}_{[:,c]},\mathbf{o}_{[c]}\mid\mathbf{x}}=
    P_\theta(\mathbf{b}_{[:,c]}\mid\mathbf{x})\,P_\phi(\mathbf{o}_{[c]}\mid\mathbf{x}_{\tx{commit}},\mathbf{b}_{[:,c]}),
\end{equation*}
where $\mathbf{x}_{\tx{commit}}$ is the restriction of $\mathbf{x}$ to the commit units. An imprint model $P_\theta$ first predicts the imprint from the whole window, and thresholding its output gives a hard imprint. An observable model $P_\phi$ then predicts the observable given exactly that imprint, which it reads as extra feature columns of its check tokens. The two models are separate networks built from the blocks of \Cref{sec:architecture}.

Conditioning on the imprint closes the boundary for the observable model. Without loss, the error mechanisms are independent, and those of the commit units affect the detectors of later units only through $\mathbf{b}_{[:, c]}$. Given $\mathbf{b}_{[:, c]}$, the detectors beyond unit $c$ are therefore conditionally independent of $\mathbf{o}_{[c]}$. The observable model thus needs to read only the commit units, and the buffer serves only the imprint model. The thresholded imprint acts as a final layer of detectors, as the final transversal readout does in a full shot. For $c=1$ and $s=1$, the observable model solves
\begin{equation*}
    \begin{bmatrix}
        \mathbf{d}_{[0]}\\
        \mathbf{d}_{[1]}\\
        \mathbf{b}_{[2, 1]}
    \end{bmatrix} =     \begin{bmatrix}
        H_{[0, 0]} & &\\
        H_{[1, 1]} & H_{[1, 0]} &\\
         & H_{[2, 1]} & H_{[2, 0]}\\
    \end{bmatrix}\begin{bmatrix}
        \mathbf{e}_{[0]}\\
        \mathbf{e}_{[1]}\\
        \mathbf{0}
    \end{bmatrix}.
\end{equation*}
Two commit patterns that satisfy this system differ by a pattern that, extended by zeros, triggers no detector anywhere in the memory. If this difference flips an observable, it is a logical error of the memory, with weight at least the circuit-level distance. The conditioned problem therefore has the same distance protection as full-shot decoding, and the pair that the two models return is consistent whenever the predicted imprint is valid. In \Cref{fig:window-target-noise}, thresholding the imprint marginals again yields no imprint, and the most likely observable conditioned on no imprint is the flip of the weight-3 correction. The pair is consistent, although it belongs to a correction that is heavier by one mechanism. \Cref{sec:imprint-robustness} treats the invalid imprints.

Under loss, the mechanisms of the linear approximation DEM are independent only given the loss locations. A lost atom can be heralded in the buffer, and the imprint carries no information about it. The observable model therefore also reads the loss flags and dirty flags of the buffer units within the \emph{imprint span}, the $s$ units that the imprint reaches. It does not read the detectors in the buffer region. The flags identify the lost wire but not the loss location. For a wire that crosses the commit boundary, the conditional independence therefore does not hold. This is the approximation stated in \Cref{sec:sliding-window}.

Other neural window decoders keep their outputs consistent in three ways. Recurrent decoders carry their decisions forward in a latent state~\citep{bausch2024learning,senior2025scalable,jin2026scaling}, which plays the role of the imprint but can be produced and consumed only by the network itself. Local neural pre-decoders predict the error mechanisms themselves, so their committed correction updates the detectors of the next window directly. They in turn require a secondary algorithmic decoder to correct the residual errors~\citep{meinerz_scalable_2022,chamberland_techniques_2023,chamberland_fast_2026}. Finally, when disagreement between adjacent windows at their commit boundary (\Cref{sec:obs-imprint-consistency}) is not the dominant source of logical errors, the windows can be decoded independently. \citet{zhang2025learning} find that this holds for the surface code at $p=0.3\%$ and distances up to $7$. With a buffer of about $d$ rounds, sliding-window matching reaches the logical error rate of global matching whether or not the corrections of adjacent windows are merged (their Fig.~4). Their neural decoder therefore passes nothing between windows. Our decoder does not depend on this condition. Each window passes its imprint to the next window explicitly, and the commit boundary affects the decoder only through this imprint (\Cref{sec:imprint-robustness}).

\subsubsection{Teacher-forcing Training}
\label{sec:teacher-forcing-training}
The window decoder is trained without recurrence. A recurrent decoder is trained by unrolling the recurrence over many rounds, which limits parallelism. Its generalization to streams longer than the training horizon is also established only empirically. In our decoder, the only state passed between windows is the hard imprint, which can be sampled together with the detectors. We therefore train both $P_\theta$ and $P_\phi$ with \emph{teacher forcing}, in which every imprint that the observable model reads during training comes from the sampler instead of the imprint model. Training then requires no recurrence. The imprint is also a binary vector with a physical meaning. Unlike a continuous latent state, it cannot drift as the stream decodes. Finally, any MLE decoder can read and produce the imprint, and so can independently trained neural decoders for different gadgets (\Cref{sec:ml-generalization}). The imprint therefore allows the handoff between BP and the ML decoder that BLT requires (\Cref{sec:algo-neur-decoder}).

Teacher forcing requires sampled imprints, so the training windows cannot be generated in the same way as the full-shot training data. We sample them with a \emph{window DEM sampler}. Stabilizer tableau simulation returns only the detectors and observables, whereas the imprint and the observable contribution are functions of the error mechanisms. For simplicity, we first describe the construction without loss and then extend it to the linear approximation DEM.

As defined in \Cref{sec:sliding-window}, we partition the DEM into the recurring blocks $H_{[i, j]}$. Since $H_{[i, j]}$ is identical for all body units $i$, we denote it by $H_{\tx{b},[j]}$ and write the window DEM of a body window (\Cref{sec:sliding-window}) with these blocks. Similarly, we denote the body observable matrix by $L_\tx{b}$. Consider, for example, a window with one commit unit and one buffer unit, an imprint span of one unit, and unit 1 as the last committed unit. Its window DEM reads
\begin{equation*}
    \begin{bmatrix}
        \mathbf{d}_{[2]}\\
        \mathbf{d}_{[3]}
    \end{bmatrix} = \begin{bmatrix}
        H_{\tx{b},[1]} & H_{\tx{b},[0]} & \\
        & H_{\tx{b},[1]} & H_{\tx{b},[0]}
    \end{bmatrix}\begin{bmatrix}
        \mathbf{e}_{[1]}\\
        \mathbf{e}_{[2]}\\
        \mathbf{e}_{[3]}
    \end{bmatrix},
\end{equation*}
where $\mathbf{e}_{[1]}$ belongs to the last committed unit, $\mathbf{e}_{[2]}$ to the commit unit, and $\mathbf{e}_{[3]}$ to the buffer unit. The imprint on the commit unit is $\mathbf{b}_{[2, 1]}=H_{\tx{b},[1]}\mathbf{e}_{[1]}$. We thus flip the detectors $\mathbf{d}_{[2]}\mapsto\mathbf{d}_{[2]}\oplus \mathbf{b}_{[2, 1]}$ before the model reads them, as described in \Cref{sec:sliding-window}. The training targets are the imprint $\mathbf{b}_{[3, 2]}=H_{\tx{b},[1]}\mathbf{e}_{[2]}$ that the commit unit leaves on the buffer and the observable contribution $L_\tx{b}\mathbf{e}_{[2]}$. The same construction applies to every body window and to any number of commit and buffer units, since all body units share the same recurring blocks. It also extends to the prologue and epilogue windows, for which we train separate decoders in \Cref{sec:ml-generalization}.

Loss-aware sampling follows the same construction. The sampler first samples the loss locations, then samples the gauge mechanisms and baseline shifts of \eqref{eq:loss-dem} from the precompiled DEMs, assigns each of them to a unit, and treats them like Pauli mechanisms when computing the detectors, imprints, and observables. Gauge fixing (\Cref{sec:gauge-fixing}) can add detectors beyond the commit boundary and thereby change the imprint. The imprint model is trained on the gauge-fixed imprint, and the change is undone before the imprint is passed on, so the next window receives the imprint of its recorded detectors (\Cref{app:ml-data}).

The sampled targets carry the target noise of \Cref{sec:obs-imprint-consistency}. To reduce it, we \emph{canonicalize} the targets with a \emph{greedy kernel search}. The search starts from the sampled error pattern and iteratively adds elements of $\ker H$, which leave the detectors unchanged, as long as they make the pattern more likely. The imprint and the observable targets are then computed from the resulting pattern (\Cref{app:kernel-search}).

\subsubsection{Imprint Robustness}
\label{sec:imprint-robustness}
With the observable conditioned on the imprint, the open boundary affects the window decoder only through the imprint model. Let $\mathbf{b}^\star$ be the imprint of the most likely error pattern, which we approximate with the greedy kernel search (\Cref{app:kernel-search}), and $\hat{\mathbf{b}}$ the hard imprint that thresholding returns. Every thresholded imprint falls into one of three cases. It is \emph{correct} if it equals $\mathbf{b}^\star$, invalid (\Cref{sec:obs-imprint-consistency}) if no error pattern can produce it, and a valid \emph{alternative} otherwise. For the trained model at $p=0.2\%$, the thresholded imprint is correct in $94.0\%$ of the body windows, is invalid in $0.22\%$ (it violates a metacheck, defined below), and is a valid alternative in the remaining $6\%$. We repair an invalid imprint to a valid one, which is then either correct or an alternative, and we argue that an alternative is either tolerated or flagged by the observable model.

\paragraph{Correct imprints.}
Thresholding the marginals returns $\mathbf{b}^\star$ whenever every bit of $\mathbf{b}^\star$ has a posterior marginal above $1/2$, which is the case in most windows. A competing pattern that is heavier by one mechanism is suppressed by a factor of order $p$ and leaves the marginals close to $\mathbf{b}^\star$, so only a tie, as in \Cref{fig:window-target-noise}, brings a marginal to $1/2$. Such ties are generic under phenomenological noise, where all mechanisms are equally likely. However, under circuit-level noise, the mechanisms have different probabilities, which breaks most of these ties and leaves a finite likelihood gap. At $p=0.4\%$, the thresholded imprint is still correct in $83.3\%$ of the body windows.

\paragraph{Invalid imprints.}
Some ties survive the greedy kernel search, so thresholding can still mix the bits of two competing imprints, and such a mix can be invalid. A QEC code can forbid some imprint patterns through its \emph{metachecks}~\citep{campbell_theory_2019}. A metacheck is a parity of check outcomes that no data error changes, that is, a vector $\mathbf{y}$ in the left kernel of a check matrix, $\mathbf{y}^\top H_X=0$ or $\mathbf{y}^\top H_Z=0$. The gross code has six independent metachecks of each type. The metachecks carry over to the circuit-level DEM, where they fix parities of the imprint bits in terms of the detectors of the commit units. An imprint that violates a metacheck is therefore invalid.

We repair invalid imprints with ordered statistics decoding (OSD)~\citep{fossorier1995soft}, in a step that we call \emph{imprint OSD}. Whenever the thresholded imprint violates a metacheck, we treat the violated parities as the syndrome of the classical code whose parity checks are the metachecks. OSD decodes this syndrome, with the cost of flipping a bit set by the confidence of the imprint model in that bit. The mixed bits are the bits where the model is least confident, so the cheapest repair typically flips a few of them. We use the combination-sweep variant (OSD-CS)~\citep{roffe_decoding_2020} of order $10$, which has fixed, low latency and always returns an imprint that satisfies every metacheck. Only a small fraction of the body windows requires this repair. The repair returns a valid imprint, but not necessarily $\mathbf{b}^\star$.

\paragraph{Valid alternatives.}
A valid alternative to $\mathbf{b}^\star$, whether it comes from thresholding or from the repair, is typically harmless, for the same reason that a code corrects every error of weight below half its distance. We give an intuitive argument for phenomenological noise, with the observable model of each window acting as an MLE decoder. We then test the argument on the trained decoder under circuit-level noise. Given $\hat{\mathbf{b}}$ instead of $\mathbf{b}^\star$, the observable model must commit to an additional error pattern before the boundary. For this pattern to flip the imprint by $\boldsymbol{\delta}=\hat{\mathbf{b}}\oplus\mathbf{b}^\star$ and no commit detector, its net data error $A$ must have syndrome $\boldsymbol{\delta}$. The next window receives detectors that differ by the same $\boldsymbol{\delta}$ and explains them with an additional error pattern after the boundary, whose net data error $B$ must have syndrome $\boldsymbol{\delta}$ for the same reason. Together, the two patterns flip no detector, so $A\oplus B$ is either a stabilizer or a nontrivial logical operator of the code. As in \Cref{sec:qec}, with $A$ and $B$ in the roles of an error and its correction, the stream is decoded as with $\mathbf{b}^\star$ in the first case. In the second case decoding fails, which requires $|A|+|B|\geq d$ ($d=12$ for the gross code).

Let $A_1$ be the lightest data error with syndrome $\boldsymbol{\delta}$. If $|A_1|<d/2$, every explanation in another logical coset has weight at least $d-|A_1|>|A_1|$. The MLE observable decoders of both windows then decode to the coset of $A_1$, so $A\oplus B$ is a stabilizer, and the alternative acts as $|A_1|$ additional errors in the next window. The physical errors near the boundary reduce this margin. The coset of $A_1$ is lighter than every other coset by a gap $\kappa\geq d-2|A_1|$, and a window decodes to another coset only if about $\kappa/2$ of these errors lie on the heavier explanation. The two windows therefore disagree with a probability of order $p^{\kappa/2}$. A valid alternative is dangerous only when two cosets nearly tie, which requires $|A_1|$ close to $d/2$. Near such a tie, the posterior of the observable model is split between the two cosets, so the decoder can abstain and pass the window to BP (\Cref{sec:decoder-overview}).

To test this argument, we inject a chosen difference $\boldsymbol{\delta}$ into the imprint that one window passes to the next and observe the response of the decoder. We run two experiments that differ only in the choice of $\boldsymbol{\delta}$, both in the lossy $Z$ memory at $p=0.2\%$. Each stream consists of a prologue, two body windows, and an epilogue. Without an injected difference, the decoder makes no error on the sampled streams, so we use the decoder's predicted imprint as the reference. The injection adds $\boldsymbol{\delta}$ to the reference imprint that the first body window passes on and so turns this imprint into a valid alternative. Both the observable model of the first body window and the second body window receive this alternative, and the decoder itself is unchanged. We also record the \emph{confidence} of the first window, the smallest absolute logit of its observable model. In BLT, the ML decoder accepts a window when this confidence reaches a fixed threshold of $5$ and passes it to BP otherwise (\Cref{sec:decoder-overview}), so only a failure in an accepted window is \emph{irrecoverable}.

\begin{figure}
    \centering
    \includegraphics{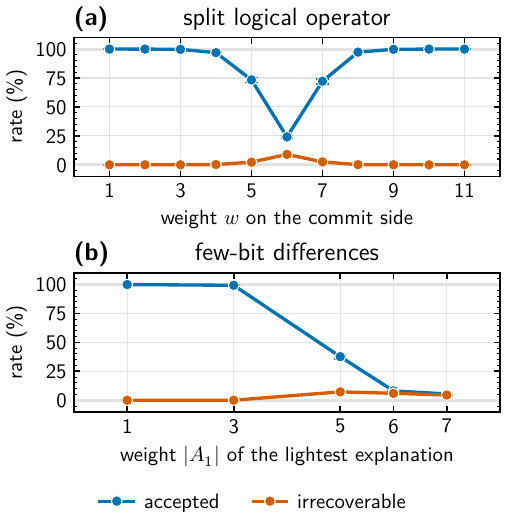}
    \caption{Response of the window decoder to an injected imprint difference $\boldsymbol{\delta}$ in the lossy $Z$ memory at $p=0.2\%$, on $1024$ streams per injected difference. Accepted: the confidence of the first body window is at least $5$. Irrecoverable: the window is accepted, and the stream fails. The two panels show separate experiments that differ in the choice of $\boldsymbol{\delta}$. (a) $\boldsymbol{\delta}$ comes from a logical operator of weight $12$ split across the commit boundary, and the rates are shown against the weight $w$ on the commit side, with $64$ random splits per $w$. (b) $\boldsymbol{\delta}$ runs over all differences of two or three bits in the imprint's $Z$-check bits that satisfy the metachecks, and the rates are shown against the weight $|A_1|$ of the lightest explanation of each difference, found with an integer program. At the balanced split in (a), $24\%$ of the windows are accepted, and $9\%$ of the streams are irrecoverable. In (b), at most $7\%$ of the streams are irrecoverable. Error bars are 95\% bootstrap intervals over the injected differences.}
    \label{fig:imprint-plant}
\end{figure}

In the first experiment, $\boldsymbol{\delta}$ comes from a logical operator $X_L$ of minimum weight $12$ that we split across the commit boundary. Its first $w$ data errors act just before the boundary and the other $12-w$ just after it, and measurement errors across the boundary hide the syndrome of each part. This pattern triggers no detector in either window and changes the imprint by the syndrome of the first part, so the two explanations of $\boldsymbol{\delta}$ have weights $w$ and $12-w$. \Cref{fig:imprint-plant}(a) shows the result. When the split is lopsided, both windows choose the lighter explanation, the stream is decoded correctly, and the window is accepted, as the argument above predicts. Failures appear only close to the tie, where the two windows can choose different explanations. The confidence drops in the same range. At the balanced split, where either choice is equally likely, and no decoder can do better than a guess, the decoder rejects most windows, and only a small fraction of the streams remains irrecoverable.

A balanced split changes many more imprint bits than the few in which competing imprints typically differ. In the second experiment, we therefore inject every difference of two or three bits that satisfies the metachecks, and run an integer program to find the weight $|A_1|$ of its lightest explanation (\Cref{fig:imprint-plant}(b)). The outcome follows $|A_1|$ in the same way. A difference with a light explanation is harmless, since the window is accepted and the stream is decoded correctly. As $|A_1|$ approaches half of the code distance, the two windows start to disagree, the acceptance rate collapses, and the irrecoverable fraction again stays small. In both experiments, the confidence of the observable model drops where the injected difference is dangerous and stays high elsewhere, so the decoder can reject most dangerous alternatives without rejecting harmless ones.

\subsubsection{Ablation Studies}
\label{sec:sliding-window-ablation}
In the lossy $Z$ memory at $p=0.2\%$, we ablate the three components of the window decoder: the conditioned observable prediction, the imprint OSD, and the greedy kernel search. Each variant decodes the same streams, with the ML decoder alone on the body windows and, as in \Cref{sec:exp-setup}, BP+IP on the prologue and epilogue windows. \Cref{tab:window-ablation} lists the results.

\begin{table}
\centering
\caption{Ablations of the window decoder in the lossy $Z$ memory at $p=0.2\%$: failed streams out of $6000$ streams of $R=10^5$ rounds, the LER/round, and its ratio to the full decoder. All variants decode the same streams. The joint model fails every stream, so its rate is measured on $10^4$ streams of $100$ rounds.}
\label{tab:window-ablation}
\begin{tabular}{l c c c}
\toprule
Window decoder & Failed & LER/round & Ratio \\
\midrule
Full & 97 & $1.6\times10^{-7}$ & 1 \\
No kernel search & 111 & $1.9\times10^{-7}$ & 1.1 \\
No imprint OSD & 1151 & $2.1\times10^{-6}$ & 13 \\
Joint model & 6000 & $1.3\times10^{-4}$ & 810 \\
\bottomrule
\end{tabular}
\end{table}

The joint model replaces the two-stage prediction by one network that predicts the imprint and the observable with separate heads. It fails every stream, and on short streams its LER/round is almost three orders of magnitude above that of the full decoder. Without the conditioning, nothing keeps the two outputs consistent, and a single inconsistent window can fail the stream. Removing the imprint OSD raises the LER by an order of magnitude, and almost all streams that fail without the OSD are decoded correctly with it. Invalid imprints are rare, but they dominate the failures when they are passed on.

The greedy kernel search reduces the target noise in training, which makes the imprint prediction sharper. Without the search, the fraction of body windows whose thresholded imprint violates a metacheck rises from $0.22\%$ to $0.26\%$. These additional invalid imprints do not reach the next window, because the imprint OSD repairs them, and the decoder is robust against the valid alternatives that remain (\Cref{sec:imprint-robustness}). Removing the search from training therefore does not change the LER within our statistical resolution. With 95\% confidence, disabling it raises the LER by at most $34\%$.

\subsection{Inference Optimization}
\label{sec:inference-optim}
The latency budget of $1\,\tx{ms}$ per window is the decoder's share of the reaction time~\citep{gidney_flexible_2019}, and we set it to the syndrome extraction cycle assumed for neutral-atom processors~\citep{cain_shors_2026}. To meet it, we apply three optimizations to the ML decoder. First, we run the pre-processing and the post-processing on the GPU, including tokenization, gauge fixing, and the imprint OSD. During training, tokenization and gauge fixing run on the CPU in the background, and teacher forcing removes the need for OSD. Second, we fuse the matrix multiplications of the four attention projections (query, key, value, and gate) into one, and likewise those of $W_1$ and $W_3$ in the SwiGLU feed-forward network. Training is compute-bound, so this fusion gives little speedup there. Inference on a single window, however, is bound by the number of kernel launches, and fewer launches reduce the latency. Third, we capture the forward pass as a CUDA graph and replay it, which removes the host-device coordination that dominates the cost within a $1\,\tx{ms}$ budget.

We measure the latency of the ML decoder alone on a body window from CPU to CPU, including the round trip to the GPU. With all three optimizations, its 99th percentile runtime stays below $1\,\tx{ms}$ on four of the five data-center GPUs that we tested and exceeds it by a few percent on the slowest, the L40S (\Cref{tab:ml-latency}). Further optimizations are possible, and we leave them to future work.

\begin{table}
\centering
\caption{Latency of the ML decoder per body window, in ms, on one GPU with the forward pass replayed as a CUDA graph. The windows of the lossy memory are decoded one window at a time (unbatched), and each entry is the average over the $X$ and the $Z$ memories, with $4860$ windows per basis. The time runs from the detectors and loss flags on the CPU to the observables and the imprint on the CPU.}
\label{tab:ml-latency}
\setlength{\tabcolsep}{4pt}
\begin{tabular}{@{}l c c c c c@{}}
\toprule
 & L40S & RTX PRO 6000 & H100 & H200 & B200 \\
\midrule
Median & 1.03 & 0.82 & 0.83 & 0.82 & 0.79 \\
p90 & 1.04 & 0.83 & 0.84 & 0.83 & 0.80 \\
p99 & 1.06 & 0.84 & 0.85 & 0.86 & 0.86 \\
\bottomrule
\end{tabular}
\end{table}

\section{Conclusion}
\label{sec:conclusion}

In this work, we introduced BLT, a loss-aware sliding-window decoder with a fixed worst-case latency. The factor graph derived in \Cref{sec:loss-aware-factor-graph} enforces the mutual exclusivity of the possible locations of each loss and models the correlation that the prior-averaged DEM omits. We decoded this factor graph with an ensemble of parallel Relay-BP passes, whose vote is designed to improve the confidence calibration of BP. We also estimated the latency of the ensemble for an FPGA (\Cref{app:fpga-compatibility}). For neural sliding-window decoders, we proposed a recurrence-free training framework that allows algorithmic and neural decoders to hand off to each other at any window. An intuitive argument and experiments with injected imprint differences show that a wrong but valid imprint is either tolerated or flagged by the confidence of the observable model (\Cref{sec:imprint-robustness}). The handoff between BP and the ML decoder gives high-throughput evaluation, a fixed worst-case latency, and a lower LER than the ML decoder alone.

We view our contributions as a set of primitives for designing a practical decoder for a neutral-atom quantum processor. Although our study is limited to memory circuits, each of our methods extends in principle to more complex logical circuits. In particular, the construction of the factor graph applies to any circuit, and we have shown that for many gadgets, such as surgery, our procedure yields a non-degenerate factor graph. We leave the decoding of these factor graphs to future work. The recurrence-free training framework is also circuit- and model-agnostic and can in principle be applied to any partition of a DEM to train any neural decoder. As a proof of concept, we showed that the framework also trains the prologue and epilogue decoders, whose DEMs differ in structure from that of the body windows (\Cref{sec:ml-generalization}).

We identify three directions for future work. First, we estimated the FPGA latency of our BP decoder with a heuristic model based on prior work (\Cref{app:fpga-compatibility}). Only synthesizing the decoder on an FPGA can confirm this estimate. Second, a large body of work studies ways to improve the convergence and accuracy of BP, such as the GARI transform~\citep{maan_decoding_2026} and automorphism ensemble decoding~\citep{koutsioumpas_automorphism_2025}. Our construction adds the ladders and leaves the check factors and error mechanisms of the factor graph in place, so these methods could act on that part of the graph while the ladders stay as they are (\Cref{app:bp-variants}). We leave their study to future work. Third, our transformer architecture is specific to abelian LP codes, where the lifting group $G$ acts by code automorphisms (\Cref{sec:grouprope}). How to extend GroupRoPE to non-abelian LP codes and to other qLDPC codes based on group algebras remains an open question.

\emph{Note added.} While preparing this manuscript, we became aware of two concurrent works on neural sliding-window decoders for circuits with atom loss~\citep{chen_learning_2026,liang_streaming_2026}. \citet{chen_learning_2026} decode the surface code at distances up to $19$, and in sliding windows at distances up to $9$. \citet{liang_streaming_2026} decode the surface code at distance $7$ and the $\llbracket72,12,6\rrbracket$ bivariate bicycle code, the latter in sliding windows. Both decoders are convolutional and, like ours, carry no recurrent latent state. Each window predicts only the logical flips of its commit region, and the windows pass nothing to each other except the accumulated logical frame. Adjacent windows must then agree on which of them counts a logical flip near their common boundary. Both works learn this consistency from a global supervision signal, a loss term on the logical observable of the whole record that is added to the loss terms of the individual windows. The global term requires a rollout at training time, in which the network decodes all windows of a record before the loss is evaluated. This rollout is not a recurrence, and the windows need not be evaluated sequentially. The global term, however, provides one target per record instead of one per window, which limits the learning signal of each batch. Because the consistency is learned and holds only between windows that the trained network itself decodes, these decoders also do not support a handoff between neural and algorithmic decoders. In our framework, the consistency is explicit in the imprint. Each window is trained on its own with teacher forcing (\Cref{sec:teacher-forcing-training}), and any decoder that reads and produces the imprint can decode any window (\Cref{sec:algo-neur-decoder}).

\section*{Code and Data Availability}

We release our code as two installable Python packages, QEC-Atom and QEC-BLT, at \url{https://github.com/caltech-practical-qec}. Their documentation specifies where the data underlying the figures and the trained models can be obtained. The ML training code is available from Ryan Liu upon request.

\section*{AI Statement}

The authors used several generations of Anthropic's Claude models to develop software, draw diagrams, and polish the writing of this manuscript. In particular, Opus 5.5, Fable 5, and Fable 5.2 were most often used. The authors take full responsibility for any errors that the software libraries and the paper may contain.

\section*{Acknowledgments}
We thank Dolev Bluvstein, Madelyn Cain, Preksha Naik, John Preskill, Manuel Endres, and Nadine Meister for helpful discussions. We also thank Oratomic, Inc. for providing the computational resources for this work. R.L. is supported by the National Science Foundation Graduate Research Fellowship Program under Grant No. 2139433. Any opinions, findings, and conclusions or recommendations expressed in this material are those of the author(s) and do not necessarily reflect the views of the National Science Foundation. A.B. was supported in part by the Kortschak Scholars Program during the course of this work.

\bibliographystyle{unsrtnat}
\bibliography{main}

\appendix
\appendixtableofcontents
\section{Supplementary Evaluation}
\label{app:evaluation}
This appendix supplements the evaluation of \Cref{sec:exp-setup,sec:results-results}. \Cref{app:eval-datasets} lists the evaluation datasets and the decoding throughput on them. \Cref{app:shot-weight} breaks the block error rate of the decoders down by the weight of a shot.

\subsection{Evaluation Datasets and Decoding Throughput}
\label{app:eval-datasets}
This subsection documents the datasets behind \Cref{fig:ler-results} and the throughput of decoding them.

\Cref{tab:eval-datasets} lists the datasets of the full-shot and the stream experiments, one per physical error rate and memory. For each dataset it gives the number of rounds, the number of shots, the seed of the sampler and the size on disk. A lower LER/round takes more shots to resolve, so the datasets grow as $p$ falls.

\Cref{tab:throughput-full-shot} gives the decoding throughput of BLT-$8$ and BP$8$+ML on the full shots. For $p \leq 0.25\%$ the ML pre-filter answers nearly every shot (\Cref{fig:fallback-fraction}(a)), and BLT-$8$ decodes more than 50 times as many shots per second as BP$8$+ML. At higher $p$ more shots pass to BP, and the throughput of BLT-$8$ falls toward that of BP$8$+ML.

\begin{table}
\centering
\caption{The datasets of \Cref{fig:ler-results}, one per physical error rate $p$ and memory: full shots of $R = 12$ rounds, and streams of $R$ rounds, each of which counts as one shot. The size on disk is the sum over the $Z$ and $X$ memories.}
\label{tab:eval-datasets}
\begin{tabular}{@{}ccccc@{}}
\toprule
$p$ (\%) & $R$ & Shots per memory & Seeds ($Z$, $X$) & Size (GB) \\
\midrule
\multicolumn{5}{@{}l}{Full shots} \\
$0.1$ & $12$ & $1{,}200{,}000{,}000$ & $2901$, $2902$ & $2{,}470$ \\
$0.14$ & $12$ & $400{,}000{,}000$ & $2903$, $2904$ & $823$ \\
$0.2$ & $12$ & $60{,}000{,}000$ & $2905$, $2906$ & $123$ \\
$0.25$ & $12$ & $15{,}000{,}000$ & $2907$, $2908$ & $31$ \\
$0.3$ & $12$ & $5{,}000{,}000$ & $2909$, $2910$ & $10$ \\
$0.4$ & $12$ & $1{,}000{,}000$ & $2911$, $2912$ & $2.1$ \\
$0.5$ & $12$ & $300{,}000$ & $2913$, $2914$ & $0.6$ \\
$0.6$ & $12$ & $100{,}000$ & $2915$, $2916$ & $0.2$ \\
\midrule
\multicolumn{5}{@{}l}{Streams} \\
$0.1$ & $10^{6}$ & $12{,}000$ & $2801$, $2802$ & $1{,}404$ \\
$0.14$ & $10^{5}$ & $40{,}000$ & $2803$, $2804$ & $468$ \\
$0.2$ & $10^{5}$ & $6{,}000$ & $2805$, $2806$ & $70$ \\
$0.25$ & $10^{4}$ & $15{,}000$ & $2807$, $2808$ & $18$ \\
$0.3$ & $10^{4}$ & $5{,}000$ & $2809$, $2810$ & $5.9$ \\
$0.4$ & $10^{3}$ & $10{,}000$ & $2811$, $2812$ & $1.2$ \\
$0.5$ & $10^{3}$ & $3{,}000$ & $2813$, $2814$ & $0.4$ \\
\midrule
Total &  &  &  & $5{,}429$ \\
\bottomrule
\end{tabular}
\end{table}

\begin{table}
\centering
\caption{Decoding throughput on the $12$-round full shots of \Cref{fig:ler-results}(a), in shots per second per GPU (NVIDIA H100). The throughput is the number of shots decoded divided by the time spent in the decoder calls, from the inputs on the host to the results on the host. It excludes loading the decoders and reading the data from disk. BP runs on the GPU. The throughput is averaged over the $X$- and $Z$-basis experiments. To exclude hardware outliers, we count only devices with average decoding time between the first and third quartiles.}
\label{tab:throughput-full-shot}
\begin{tabular}{@{}lcccccccc@{}}
\toprule
$p$ (\%) & $0.1$ & $0.14$ & $0.2$ & $0.25$ & $0.3$ & $0.4$ & $0.5$ & $0.6$ \\
\midrule
BLT-$8$ & $11{,}700$ & $11{,}700$ & $11{,}000$ & $9{,}160$ & $4{,}830$ & $729$ & $73.5$ & $8.42$ \\
BP$8$+ML & $217$ & $193$ & $175$ & $147$ & $116$ & $54.4$ & $19.0$ & $4.82$ \\
ratio & $54\times$ & $61\times$ & $63\times$ & $62\times$ & $42\times$ & $13\times$ & $3.9\times$ & $1.7\times$ \\
\bottomrule
\end{tabular}
\end{table}

\subsection{Decoder Performance by Shot Weight}
\label{app:shot-weight}

\begin{figure*}
  \includegraphics{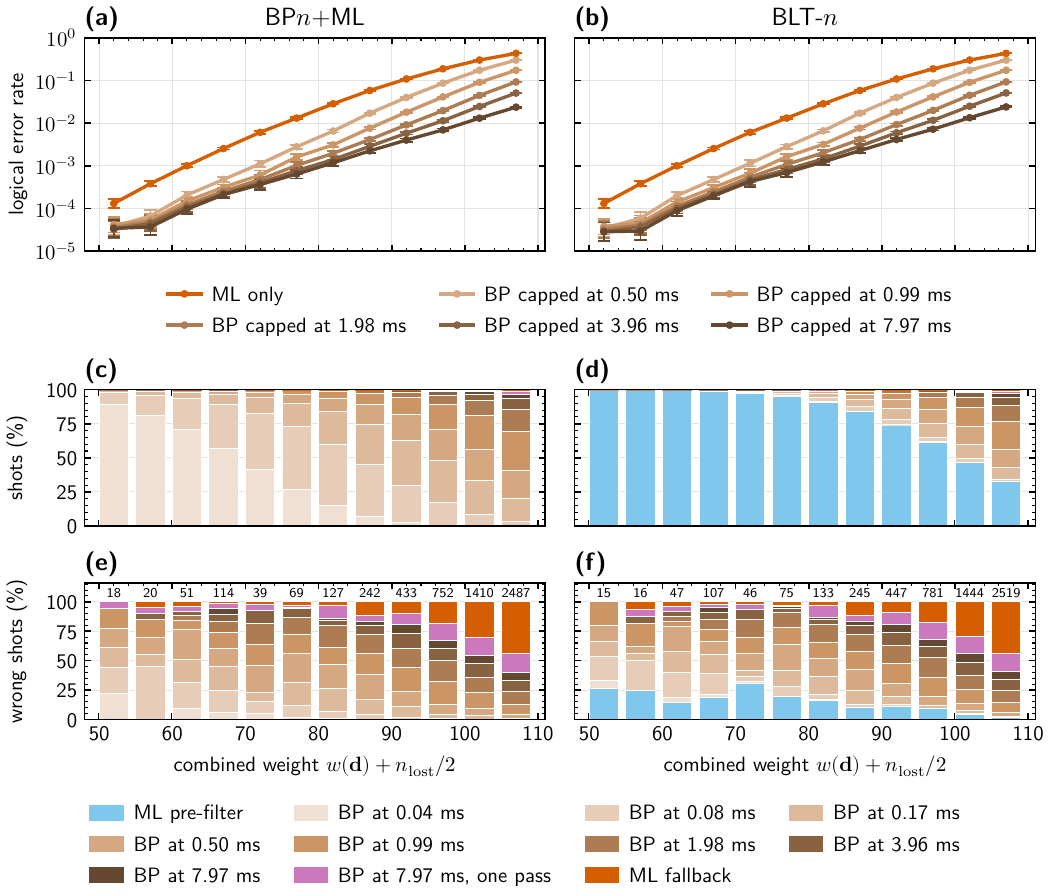}
  \caption{Decoder failures by the combined weight $w(\mathbf{d}) + n_{\tx{lost}}/2$ of a shot, where $w(\mathbf{d})$ is the smallest number of Pauli error mechanisms that explain its detectors given its lost atoms, and $n_{\tx{lost}}$ is the number of atoms it lost. The shots are drawn from the linear approximation DEM of a 12-round memory with one-bit teleportation every four rounds, with the $X$ and $Z$ memories pooled. The left column shows BP$n$+ML, in which BP decodes every shot and the ML decoder answers the shots that BP does not accept. The right column shows BLT-$n$, in which the ML decoder first answers the shots on which it has high confidence, and the remaining shots are decoded as in BP$n$+ML. (a, b) Block error rate of the ML decoder alone and of BP capped at a latency budget of $n$\,ms, with the ML decoder answering the shots that BP has not accepted by then. Error bars are 95\% Wilson intervals. A line has the color of the read point at its budget. (c, d) Share of each bin's shots by the stage that answers them. At its last read point, if no group of passes is accepted, BP accepts the answer of the first pass in a fixed order that has one (``one pass''). Only the line capped at 7.97\,ms includes these accepts. (e, f) The wrong shots by the same split, with BP capped at 7.97\,ms. The number over a bar is the bin's count of wrong shots.}
  \label{fig:shot-weight-loss-combined-overview}
\end{figure*}
A block logical error rate at one physical error rate averages over shots that hold many different numbers of faults, which hides where a decoder fails. To look at our decoders more closely, we also measure their block LER as a function of the \emph{weight} of a shot, the smallest number of Pauli error mechanisms that explain its detectors. In the notation of \eqref{eq:loss-dem}, a shot with detector values $\mathbf{d}$ and active loss locations $\mathcal{A}$ has the weight
\begin{equation*}
    w(\mathbf{d}) = \min\bigl\{ |\mathbf{e}^{(p)}| : \mathbf{d} \oplus H^{(p)}\mathbf{e}^{(p)} \in \mathcal{G}_{\mathcal{A}} \bigr\},
\end{equation*}
where $\mathcal{G}_{\mathcal{A}}$ is the span of the gauge mechanisms of the active loss locations, the columns of $H_{\tx{gauge}}^{(w,\,l)}$ for $(w,\,l) \in \mathcal{A}$. These mechanisms thus cost nothing, and a lost atom does not count toward $w(\mathbf{d})$, since its loss is heralded.

Finding $w(\mathbf{d})$ is itself a decoding problem, and a shot from the tableau simulator gives only its measurement outcomes to start from. We therefore draw the shots from the linear approximation DEM of the circuit instead of the exact simulation. We accept this first approximation because we have observed empirically that the LER on these shots is close to that on the tableau-simulated shots. (The same observation allows us to train the ML decoder on DEM data and not tableau data, \Cref{sec:full-shot}.) We first draw the atom losses at their probabilities in the circuit, which fixes the active loss locations. We then draw the Pauli error mechanisms of the lossless DEM, and flip a fair coin for every gauge mechanism of the active loss locations. A shot drawn this way comes with the mechanisms that produced it. Starting from them, a greedy search lowers their number by toggling sets of three or four mechanisms whose detectors cancel up to the gauge. Its result is an upper bound on $w(\mathbf{d})$, and we use this bound as the weight of the shot, which is the second approximation.

A lost atom still makes a shot harder to decode. Among shots of the same weight $w(\mathbf{d})$, the ML-only decoder fails up to 3.2 times as often on the half that lost more atoms. We therefore bin the shots by their \emph{combined weight} $w(\mathbf{d}) + n_{\tx{lost}}/2$, where $n_{\tx{lost}}$ is the number of atoms the shot lost. The factor $1/2$ is close to what we measure. For each decoder, we model the probability $P_{\tx{fail}}$ that it fails on a shot as
\begin{equation*}
    \log \frac{P_{\tx{fail}}}{1 - P_{\tx{fail}}} = \beta_0 + \beta_w\, w(\mathbf{d}) + \beta_{\tx{lost}}\, n_{\tx{lost}},
\end{equation*}
and fit its coefficients to the shots by maximum likelihood (a logistic regression). The constant $\beta_0$ is separate for each of the physical error rates at which we sample the shots, described below, so that the fit compares only shots sampled at the same rate. In this model, one lost atom changes the odds of failure as much as $\beta_{\tx{lost}}/\beta_w$ Pauli error mechanisms, which is the price of a lost atom. We find a price of $0.51 \pm 0.01$ Pauli error mechanisms for the ML-only decoder, $0.44 \pm 0.02$ for the BP decoder alone, and $0.44 \pm 0.02$ for BP$8$+ML (standard errors). The factor $1/2$ also matches the usual count for erasures, since a code of distance $d$ corrects $t$ errors and $e$ erasures whenever $2t + e < d$. Binned by the combined weight, the shots fail at nearly the same rate whatever their share of lost atoms. For instance, at combined weight 100 the ML-only decoder fails on 29.3\% of the half of the shots that lost fewer atoms, and on 30.8\% of the other half.

To reach heavy shots, we sample at ten physical error rates, from $p = 0.18\%$ to $0.75\%$. Each rate serves one range of five weights between 15 and 64 and is the rate at which the mean weight of a shot is the center of that range. Of the shots sampled at a rate, we keep those whose weight falls in its range, the same number for every weight. Both decoders decode each 12-round shot whole, with the priors of the rate at which it was sampled: the BP decoder with the loss flags, and the full-shot ML decoder. The bins of \Cref{fig:shot-weight-loss-combined-overview} then group the shots by their combined weight. Since the number of lost atoms varies from shot to shot, the shots of one rate spread over several bins, and each bin holds shots of two or three neighboring rates. The mean rate of a bin rises from $0.34\%$ at combined weight 50 to $0.71\%$ at 105. Lost atoms make up close to half of the combined weight.
\Cref{fig:shot-weight-loss-combined-overview} shows the results.

First, the latency budget matters only for heavy shots. At the lightest combined weight the five budgets agree within their error bars, while at the heaviest, BP capped at 0.50\,ms gives 13 times the block error rate of BP capped at 7.97\,ms. Panels (c, d) show why. By 0.50\,ms BP accepts nearly every shot of the lightest combined weight, but fewer than half of the heaviest, and there the ML decoder fails on half of the shots that BP does not accept.

Second, on light shots nearly every failure is a shot that BP accepts with the wrong answer. Up to combined weight 80, at least 95\% of the wrong shots of BP$8$+ML are shots that BP accepted with the wrong answer. Lighter shots dominate at lower physical error rates, so there the block error rate is set by the shots that BP accepts with the wrong answer. At the heaviest combined weight, by contrast, the failures of the ML decoder on the shots that BP does not accept are almost half of the wrong shots.

Third, the ML decoder is far weaker alone, but serves well as a pre-filter. Alone it fails 4 to 27 times as often as BP$8$+ML, and more often than BP$n$+ML at every latency budget. As the pre-filter of BLT-$n$, it answers the shots on which it is confident: nearly all of the light shots, and a third of the heaviest. On the same shots, BLT-$8$ then has 2.4\% more wrong shots than BP$8$+ML at combined weights 70 to 105, which exceeds a conservative paired 95\% interval. At combined weights 50 to 65 the two differ by less than their interval. The additional wrong shots are shots on which the ML decoder is confident, on which it errs more often than BP at heavy weights.

\section{FPGA Compatibility}
\label{app:fpga-compatibility}

We designed our decoder so that it can be mapped onto FPGAs, and we estimate its area and latency by counting look-up tables (LUTs) and clock cycles. None of the design has been synthesized. Our hardware reference is the FPGA implementation of Relay-BP for the gross code in \citet{maurer_real-time_2025}. It is a flooding decoder with its own logic for every check and variable node, placed and routed on an AMD XCVU19P~\citep{amd_ultrascale_2026}, and it completes a BP iteration in two cycles of a 12\,ns decoder clock. We adopt its clock period and its logic per edge. We do not show that a design of our size closes timing at this clock period. The logic per edge is 68.7 LUTs, from 2.1 million LUTs for 30,672 edges with 4-bit messages and a sign. \citet{bhardwaj_high-rate_2026} reconstructed this edge count for the design. In our decoder, messages of 5 bits, sign included, already match the logical error rate of floating point up to $p = 0.25\%$ (\Cref{fig:bp-quantization}), so this logic per edge applies.

\subsection{Quantization}
\label{app:fpga-quantization}

\begin{figure*}
  \centering
  \includegraphics{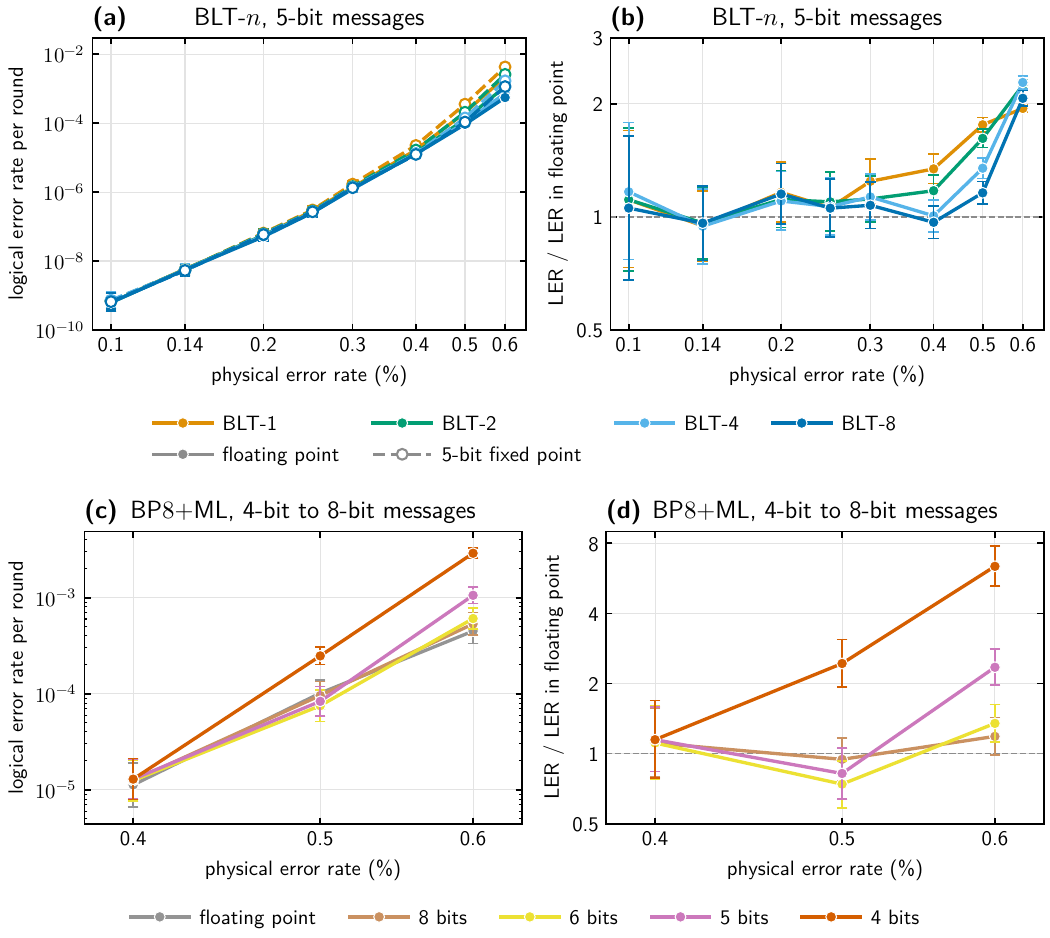}
  \caption{(a) LER/round \eqref{eq:ler-per-round} of BLT-$n$ with its BP decoder in floating point and in 5-bit fixed point, on the full shots of \Cref{fig:ler-results}(a, b), against the physical error rate $p$, averaged over the $X$ and $Z$ memories. (b) Logical error rate in fixed point over that in floating point on the same shots. (c, d) The same for BP$8$+ML at four message widths, on a different set of shots. Error bars are 95\% Wilson intervals in (a, c) and paired 95\% intervals in (b, d). In (b, d), the dashed line marks floating point.}
  \label{fig:bp-quantization}
\end{figure*}

An FPGA decoder computes in fixed point, while every other result in this work comes from decoding in floating point. To check that our decoder does not depend on that precision, we decoded the same shots twice, in floating point and with every value of the BP decoder in fixed point, as a device would compute it. A $b$-bit message, sign included, is a signed multiple of a step $\Delta$ with $2^{b-1}-1$ levels on each side of zero. Our 5-bit messages therefore have the precision of the messages of \citet{maurer_real-time_2025}, which have 4 bits and a sign. We round what a check reads and stores to $b$ bits, the width that sets the logic per edge. A mechanism's posterior sums its prior and up to 15 messages, so it is held in a register 4 bits wider, on the same step. The bias of the memory term and the priors use the same register. The loss sweep (\Cref{sec:loss-aware-bp-stack}), with the messages of \Cref{sec:loss-message-passing-rules}, sums probabilities in the log domain, which a device would do with the $\max^{*}$ operation~\citep{viterbi_intuitive_1998}. It replaces the log-sum-exp of two terms with the larger term plus a correction $\log(1+e^{-x})$, read from a table at their difference $x$. Every value the sweep stores is a 6-bit word of step $0.5$, as is every log probability it starts from. A sum inside one of its updates can be wider before it is rounded to the word. Its table has three entries. On this grid each entry is one step, so each log-sum-exp is the exact sum-product value rounded to the nearest step. Without the table, the sweep would follow the min-sum rule. The memory strengths are multiples of $1/16$. The message steps ($\Delta = 20/127$, $0.5$, $0.75$, and $1$ for 8, 6, 5, and 4 bits), the sweep's step and table, and the grid of the strengths were chosen on separate shots.

On the full shots of \Cref{fig:ler-results}(a, b), 5-bit messages leave the logical error rate of BLT-$n$ without measurable change up to $p = 0.25\%$ for every $n$ (\Cref{fig:bp-quantization}(a, b)). The 5-bit precision assumed in \Cref{app:fpga-area} therefore suffices up to $p = 0.25\%$. Up to $p = 0.5\%$, the logical error rate stays below twice that of floating point for every $n$. Up to that rate, a longer BP runtime reduces the effect of quantization. At $p = 0.5\%$, the logical error rate rises by 76\% for BLT-$1$ and by 16\% for BLT-$8$. At $p = 0.6\%$, it about doubles for every $n$. At that rate, 8-bit messages show no measurable change for BP$8$+ML, while 6-bit messages raise its logical error rate by about a third and 5-bit messages more than double it (\Cref{fig:bp-quantization}(c, d)). For decoding both check types together, as we do, \citet{maurer_real-time_2025} find that matching floating point takes 6-bit messages with a sign, 7 bits in our count. Up to $p = 0.25\%$, our decoder does not need this width, since 5-bit messages already match floating point. Quantizing the decoder is therefore possible. How many bits it needs depends on the physical error rate of the device and on the increase in logical error rate that is acceptable.

\subsection{Device Area}
\label{app:fpga-area}

For our decoder on the gross code, a body window of 24 rounds has a factor graph of 3456 checks, 183,168 variable nodes, and 1,117,136 edges: 36 times the edges of the design of \citet{maurer_real-time_2025}. Logic for every edge would take about 77 million LUTs, nine times the capacity of the largest FPGA we know of. Our layered schedule avoids this. A device holds the state of the whole window graph but the check logic of only one sub-layer. This logic consists of 144 check units. Each unit is as wide as the widest check that any of the 24 sub-layers places at its position, and every input sits behind a 24-to-1 selector that is fixed at design time. Because the greedy coloring gives every sub-layer checks of similar degree, this shared logic stays within 1\% of the largest sub-layer. This holds for the nine colorings that our passes use and for nine colorings at each count from 16 to 48 sub-layers. With our 24 sub-layers, it never exceeds 47,331 edges. The number of sub-layers therefore trades the length of an iteration against the logic a device must hold.

Serial and layered BP decoders often boost performance by visiting the checks in a new random order at every iteration. However, logic that must be wired at design time cannot follow a new partition of the checks. Each of our passes therefore has one partition into sub-layers, fixed when its device is built, and only the order in which the sub-layers are visited changes from one iteration to the next. That order comes from a short stored list: one sequence for each of the first leg's 80 iterations and 20 that every later leg repeats. The change between iterations therefore affects only the control that tells every selector which of its 24 positions to take next. In a test on our decoder, this scheme accepted as many shots as redrawing the whole partition at every iteration, or slightly more, with no significant difference in wrong accepts. It accepted many more shots than a fixed order or sub-layers that each hold the checks of one type in one round.

Giving every ladder of a window its own sweep logic would cost several times as much as the shared check logic. A body window has 4464 ladders, 1008 for the data atoms and 3456 for the ancillas. Only the ladders of lost wires, whose loss is heralded, are active, however: 1.1\% to 6.3\% of the data-atom ladders and 0.3\% to 2.0\% of the ancilla ladders for $p$ from 0.1\% to 0.6\%. We therefore share \emph{sweep engines} within fixed groups of 24 ladders. An engine input takes one of its group's ladders through a selector that is set once per window. A group runs short of engines when more of its ladders are active than it has engines. With nine engines per group for data-atom ladders and seven for ancilla ladders, a window runs short less than a hundredth as often as the decoder fails (\Cref{sec:results-results}), at every $p$ from 0.1\% to 0.6\% by our estimate. Even if every window that runs short were a logical failure, the failure rate would rise by at most 1\%. A correlation patch factor needs to be evaluated only when both of its ladders are active, which is rare, so a small pool of logic serves the active patch factors.

With the sweep engines shared, the logic of one pass is of the size of one device. At the logic per edge of \citet{maurer_real-time_2025}, the shared check logic takes 3.25 million LUTs. At our rough count of LUTs per log-sum of the sweep, which no published design covers, the sweep engines and their selectors take 3.05 to 4.26 million LUTs. The total is 6.3 to 7.5 million LUTs, 74\% to 89\% of the 8.46 million of an AMD Versal Premium VP1902~\citep{amd_versal_2026}, the largest FPGA we know of. This count leaves out the selectors of the sub-layers, the wiring between the sweep engines and the correlation patch factors, the additions of the sweep outside its log-sums, the memory that holds the messages and posteriors of the window graph, and control. Only synthesis can size these, so the count shows that a pass is of the size of one device, not that it fits one. In this design, the nine passes run on nine such devices, which start together when a window arrives and whose answers are compared at each read point.

\subsection{Latency}
\label{app:fpga-latency}

\begin{figure*}
  \includegraphics{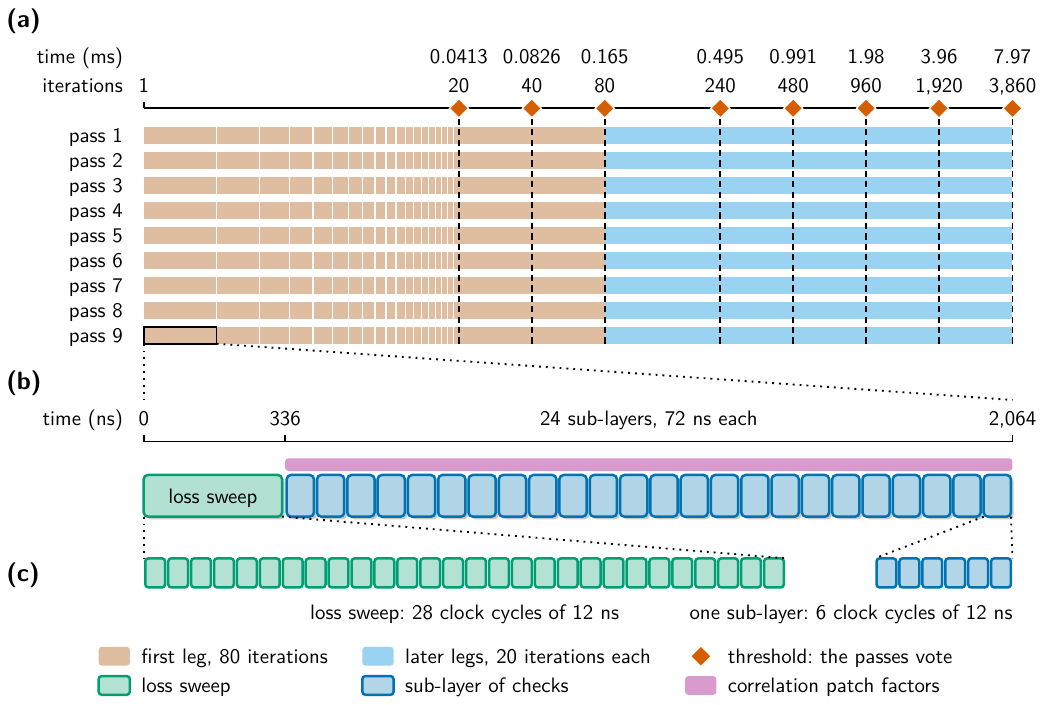}
  \caption{Timing of the BP decoder on an FPGA, as modeled. (a) Nine passes start together when a window arrives, each on a device of its own, and are read together at eight fixed iteration counts, the read points. The time axis is logarithmic and starts at the end of the first iteration. A pass is a first leg of 80 iterations followed by legs of 20. At a read point the passes that have an answer are compared, and the window is accepted where the largest group of agreeing passes has at least two passes and more than every other group. (b) One iteration: a sweep along the ladders, then the 24 sub-layers of checks one after the other, with the correlation patch factors evaluated beside them. (c) The sweep takes one clock cycle per position of the longest ladder (27) and one more. A sub-layer takes an estimated 6 clock cycles. One iteration is $28 + 24 \times 6 = 172$ clock cycles of 12\,ns, 2064\,ns, and the time of a read point is its iteration count times that: the read point at 480 iterations falls at 0.991\,ms. Times exclude input, output, and convergence detection.}
  \label{fig:fpga-timing}
\end{figure*}

As in \citet{maurer_real-time_2025}, the decoding time is the number of iterations times the time of one iteration, excluding input, output, and convergence detection. We also exclude the comparison of the passes for voting at a read point.

For the time of a sub-layer, we start from the two cycles of \citet{maurer_real-time_2025}, one for all checks and one for all variables. We add one extra cycle to account for the larger number of inputs over which our checks take a minimum. Our checks have up to 347 inputs, against at most 35 in theirs. This is because we decode both check types together, so every circuit-level Pauli mechanism is its own variable (up to 284 inputs from these alone), and the loss error mechanisms add up to 63 more. Every input of the shared check logic is read through a 24-to-1 selector and every result is written back through one (\Cref{app:fpga-area}), which lengthens the data path. If the selectors made the logic too large for one device, each sub-layer would also have to be split in two and passed through half the logic twice. We therefore double our initial estimate of 3 cycles to $C_{\tx{sub}} = 6$ clock cycles. This is an estimate, not a placed design.

Before the sub-layers of every iteration, the loss layer is swept along every ladder and back (\Cref{sec:loss-aware-bp-stack}). We assume that the two directions of the sweep along a ladder run side by side and advance one position per clock cycle. A position needs only a few additions and one two-input compare-select with a small correction table, which is no more than what a node of \citet{maurer_real-time_2025} computes in one cycle. A ladder of $N_{\tx{pos}}$ positions then takes $N_{\tx{pos}}-1$ cycles of hops and one cycle each into and out of its mutual exclusion factors, $N_{\tx{pos}}+1$ in all, and all ladders are swept in parallel. The longest ladder of a window has 8 rungs and, with the three-state variables of the correlation patch factors on it, $N_{\tx{pos}} = 27$ positions, so the sweep takes 28 cycles. No published design covers this step, so one cycle per position is our assumption. The correlation patch factors themselves are evaluated beside the sub-layers. A patch factor takes its inputs from what one sweep leaves, and its outputs are needed only at the next sweep, so we assume that it adds no clock cycle.

With $N_{\tx{sub}} = 24$ sub-layers and a clock period $T_{\tx{clk}} = 12$\,ns, one iteration takes
\begin{equation*}
t_{\tx{iter}} = \left(N_{\tx{sub}}\,C_{\tx{sub}} + N_{\tx{pos}} + 1\right)T_{\tx{clk}},
\label{eq:t-iter}
\end{equation*}
which is $(24\times 6 + 28)\times 12$\,ns $= 2064$\,ns, so the 480 iterations of the 1\,ms read point take 0.991\,ms. If a sub-layer takes more cycles, the time of every read point grows in proportion to the iteration time. Each extra cycle adds $N_{\tx{sub}}T_{\tx{clk}} = 288$\,ns to an iteration, 14\% of its time at six cycles. \Cref{fig:fpga-timing} illustrates the timing.

\section{The Linear Approximation DEM}
\label{app:linear-approx-dem}
This appendix supports the linear approximation DEM of \Cref{sec:loss-dem} and the test of its accuracy in \Cref{sec:prior-robust}. \Cref{app:stim-subtleties} describes how we compile the gauge mechanisms and the baseline shift of each loss location. \Cref{app:linear-approx} compares the linear approximation DEM with the exact model of a shot and measures the effect of their differences on decoding.

\subsection{Compiling the Loss Error Mechanisms}\label{app:stim-subtleties}

\begin{figure*}
  \includegraphics{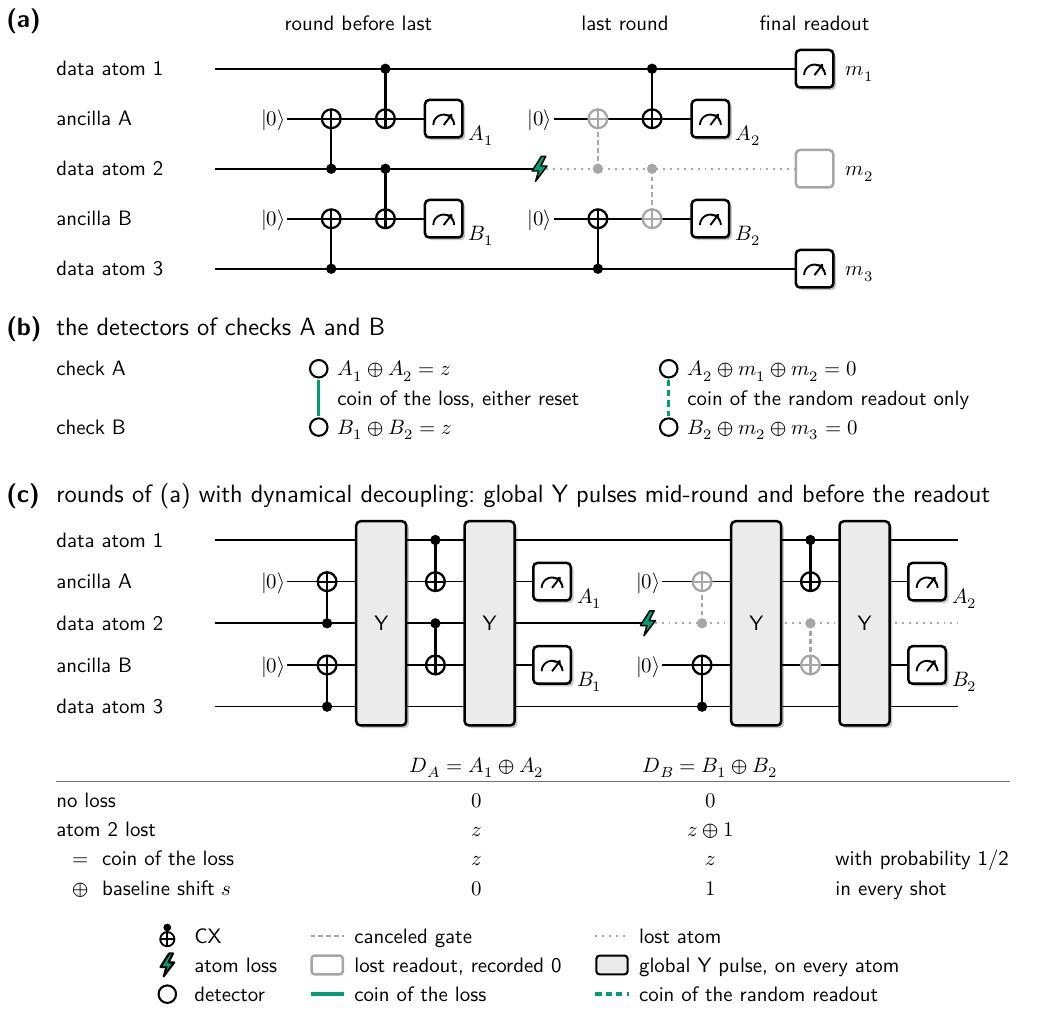}
  \caption{Effects of lost atoms on detectors. (a) The last two rounds of a $Z$ memory, drawn for three data atoms and two $Z$ checks, $A$ and $B$, that share the middle atom. The middle atom is lost at the start of the last round, which cancels its CX gates in that round, and the final readout records $0$ for it. The $X$ checks of the code are not drawn. (b) The detectors of the two checks. In the last round both checks are measured without the lost atom, so the detectors $A_1 \oplus A_2$ and $B_1 \oplus B_2$ both equal the lost atom's $Z$ value $z$, which is random in the code state. One gauge mechanism of the loss flips both, whichever basis the atom is reset in. The final detectors compare the truncated checks with the final readout, which gives the same parities with the lost atom recorded as $0$, so both final detectors read $0$. The random readout of earlier work adds a non-physical gauge mechanism that flips both final detectors. (c) The baseline shift under dynamical decoupling, for the loss of (a). The two rounds of (a) with the global $\pi$ pulses of the experiment of \citet{bluvstein2026fault}. Each pulse is a $Y$ gate on every atom, applied between the two CX layers of each round and before the ancillas are read. The two pulses of a round flip each ancilla twice, which cancels. A data atom whose CX gate lies between them enters its check while it is flipped, so that gate adds a flip to the readout. This is atom 1 for check $A$ and atom 2 for check $B$. Without the loss, each check has this flip in both rounds, so the detectors $D_A = A_1 \oplus A_2$ and $D_B = B_1 \oplus B_2$ are both $0$. With atom 2 lost, $A_2$ lacks the atom's value $z$, and $B_2$ lacks $z$ and the flip of its gate, so $D_A = z$ and $D_B = z \oplus 1$. The $z$ on both detectors is the gauge mechanism of (b). The $1$ is a flip of $D_B$ in every shot, the baseline shift $s$ of this loss location. Without it, the model allows only $(D_A, D_B) = (0,0)$ or $(1,1)$ in the absence of noise, while the circuit gives $(0,1)$ or $(1,0)$. For a lost ancilla, the shifted detector can be one that no gauge mechanism of the loss flips.}
  \label{fig:lost-atom-detectors}
\end{figure*}

In this subsection we detail how we compile the error mechanisms of each loss location on a wire. \Cref{app:erase-determined} describes the circuit from which Stim compiles the gauge mechanisms of a location, and where our treatment of a lost readout differs from earlier work. \Cref{app:baseline} describes how a loss can shift the noiseless values of the detectors, and how the DEM of a location includes this baseline shift.

\subsubsection{Gauge Mechanisms of a Loss Location}
\label{app:erase-determined}

We compile the gauge mechanisms of a loss location $(w,\,l)$ with Stim~\citep{gidney_stim_2021}, from our circuit with three changes. First, every noise channel is removed, including the measurement errors and the loss channels. Second, the two-qubit gates of the lost atom are removed from $(w,\,l)$ to the end of $w$, as done by~\citet{baranes_leveraging_2026}. Third, a reset of the atom is inserted just before the readout that ends the wire. No gate acts on the atom between its loss and this reset, so discarding its state at the reset has the same effect as discarding it at $(w,\,l)$. With gauge detectors allowed, Stim then models each detector that the loss makes random with error mechanisms of probability $1/2$. These are the gauge mechanisms of $(w,\,l)$. Stim allows random detectors but not random observables, so we declare each observable as an additional detector. A gauge mechanism can then flip an observable as well. A flip that is deterministic given the loss location is not a gauge mechanism but the baseline shift of \Cref{app:baseline}.

The gauge mechanisms capture two effects of the loss. First, the removed gates truncate the checks that would have acted on the atom. Truncated checks that anticommute randomize each other's outcomes, and only their superchecks, the products of truncated checks that commute with every check~\citep{stace_thresholds_2009}, remain deterministic. Second, the reset discards the state of the atom together with its correlations with the rest of the circuit. For instance, a $Z$-check ancilla lost partway through its gates leaves a product of Pauli $Z$, with probability $1/2$, on the data atoms it has already reached \eqref{eq:anc-loss-channel}. The basis of the reset changes neither effect. It decides only the value of the readout that follows: $0$ for a reset in the measured basis, and a fair coin for a reset in the conjugate basis. The coin flips the detectors and observables that contain the readout, a set we call the readout's flip $\boldsymbol{\phi}$. The conjugate basis thus adds $\boldsymbol{\phi}$ to the span of the gauge mechanisms, which changes the model only if $\boldsymbol{\phi}$ is not already in it.

Our convention is to record the outcome of a lost measurement as $0$ when computing detectors and observables, as the measured-basis reset does. If we compiled each loss location from the noisy circuit, the measured-basis reset would therefore be correct everywhere. Earlier work instead sets the readout of a lost atom to a uniformly random outcome~\citep{baranes_leveraging_2026}, as the conjugate-basis reset does. For most readouts, the two choices give the same model. For instance, the value of an $X$ check in the $Z$ memory is random, and recording $0$ in its place flips every detector that contains the readout by the same coin, a gauge mechanism on $\boldsymbol{\phi}$. The choices differ where the recorded $0$ does not stand in for a random value. Consider a data atom of the $Z$ memory that is read at the final readout and lost before its last $Z$-check gates. These last $Z$ checks are then truncated and measure the parities of the other atoms. The final readout follows them with no $X$ check in between that would re-randomize the bit, so it gives the same parities with the lost atom recorded as $0$. The final detectors of the atom's checks therefore remain deterministic. The conjugate-basis reset would make them random individually, which discards information that the data do carry. \Cref{fig:lost-atom-detectors}(a, b) shows this case.

In our model, however, the measured-basis reset is not correct everywhere, because the model takes its Pauli error mechanisms from the lossless DEM. In the lossless DEM, a Pauli error that reaches the lost readout still flips it, while in the data that readout is $0$ regardless of the faults. Whether the model absorbs this difference depends on whether the readout's value is random in the noiseless lossless circuit. Where it is random, the gauge mechanisms of the loss location absorb the difference, so we keep the measured-basis reset there. This is similar to the approach of \citet{baranes_leveraging_2026}, where all lost readouts are randomized. We checked this at every loss location of our memories (\Cref{app:reach-losses}). However, where the value is fixed, the readout is \emph{determined}: it equals a parity of detectors. In our memories these are the $Z$-check readouts of the $Z$ memory before its first teleportation round, and every $X$-check readout of the $X$ memory. In the data this parity is set based on what we insert in place of the lost readout, but in the DEM an error mechanism that flips the readout still flips the parity. No gauge mechanism of the loss location changes the parity, so the model cannot absorb the difference. We therefore reset the atom in the conjugate basis at every determined readout, as earlier work does. The added gauge mechanism on $\boldsymbol{\phi}$ gives up only the information that this parity carries. In the data the parity is constant, so no information is lost.

We call this rule \emph{erase-determined}, as it erases a readout only where the detectors determine it. We find the determined readouts of the lossless circuit before compiling any loss location. We test whether a readout is a parity of detectors by Gaussian elimination over $\mathbb{F}_2$. All loss locations of a wire end at the same readout and share its reset. Erase-determined thus agrees with the random readout of earlier work wherever $\boldsymbol{\phi}$ is already a gauge mechanism, and at every determined readout. The two differ only at readouts like the final data readouts of the example above.

We compared erase-determined with the random outcome of earlier work~\citep{baranes_leveraging_2026} in the paired design of \Cref{sec:prior-robust}. The two rules give different models only for a shot that contains a lost readout like the final data readouts above, and only in the $Z$ memory. We decoded each such shot with both models. The other shots decode alike under both. On the 2.15 million $Z$-memory shots of \Cref{fig:prior-mismatch}(b), the decoder fails 1.073 (1.032 to 1.115) times as often with the random outcome as with erase-determined. Under the random outcome, a single loss gives such a shot a reachable vector (\Cref{sec:prior-robust-gauge}), and 80\% to 96\% of $Z$-memory shots hold one at $p$ from 0.4\% to 0.8\%. Under erase-determined, a reachable vector needs several losses at once, and only 0.02\% to 0.3\% of the $Z$-memory shots hold one. The cost is not specific to the decoder or the code: on a distance-5 rotated surface-code $Z$ memory of 5 rounds without teleportation, at $p = 0.8\%$, a most-likely-error decoder told the true loss locations fails 1.095 (1.061 to 1.132) times as often with the random outcome as with erase-determined.

\subsubsection{Baseline Shift}
\label{app:baseline}

Stim describes the detectors of a circuit relative to their \emph{baseline}, the values they take in the absence of noise. Each error mechanism of a DEM flips detectors relative to this baseline. The detectors of an error-correction circuit are usually defined so that the baseline is $\mathbf{0}$. A loss can change it. The circuit from which we compile a loss location $(w,\,l)$ (\Cref{app:erase-determined}) lacks gates of the lossless circuit and resets the lost atom before its readout, so a detector can take on a different noiseless value. The Pauli error mechanisms flip detectors relative to the baseline of the lossless circuit, and the gauge mechanisms of $(w,\,l)$ flip them relative to the baseline of the circuit compiled for $(w,\,l)$. We take the detectors relative to the lossless baseline, so a loss at $(w,\,l)$ flips the detectors on which the two baselines differ. These flips are the baseline shift $\mathbf{s}^{(w,\,l)}$ of \eqref{eq:loss-dem}. The observables shift in an equivalent way. We obtain each baseline from Stim's measurement-to-detector converter, as the detector and observable values that it returns for the all-zero measurement record. Where the loss makes a detector random, this value is arbitrary, and the gauge mechanisms of $(w,\,l)$ absorb the choice.

With lost readouts recorded as $0$, no loss location of the memories in this paper shifts a baseline. Baseline shifts do arise in circuits that apply further single-qubit gates, such as the $\pi$ pulses of dynamical decoupling, which refocus the dephasing of the qubits. Pulses that cancel in pairs within the idle time between two gates leave the circuit unchanged and shift no baseline. Neutral-atom experiments with global control, however, interleave the pulses with the gates. The surface-code circuit of \citet{bluvstein2026fault} applies a global $\pi$ pulse to every atom between the second and third of the four layers of entangling gates in each round, and another before the ancillas are read. The gates between two pulses therefore act on flipped atoms. A canceled gate can then leave the flip of a pulse in place, which changes the noiseless value of a detector. Without the baseline shift, the gauge mechanisms of the loss location allow the wrong detector values in the absence of noise, as in the example of \Cref{fig:lost-atom-detectors}(c). The decoder then attributes the difference to faults that did not occur, and a shifted observable flips the decoded logical outcome.

\subsection{Accuracy of the Linear Approximation}
\label{app:linear-approx}

This subsection gives the details of \Cref{sec:prior-robust}. The \emph{exact model} of a shot is the DEM of the circuit with all of the shot's losses applied, and the \emph{approximate model} is the linear approximation DEM of \eqref{eq:loss-dem}. We call a quantity exact or approximate after its model. The \emph{gauge span} of a model is the set of its gauge vectors (\Cref{sec:prior-robust-gauge}). An \emph{extra vector} is a vector of the approximate gauge span that the exact gauge span lacks. It is \emph{reachable} if the exact model's Pauli and gauge mechanisms can flip its detectors, and \emph{unreachable} otherwise.

\subsubsection{Equivalence of the Two Models}
\label{app:unreachable}

Here we show that every set of Pauli errors, combined with gauge mechanisms, explains the same syndromes in the exact and the approximate model, with the same logical cosets and the same weight. The weights agree up to the shift in the Pauli priors, which \Cref{sec:prior-robust-pauli} addresses. As a result, unreachable vectors change neither the likelihood of any logical coset nor the prediction of an optimal decoder. We assume that no exact gauge vector and no Pauli mechanism is missing from the approximate model, and that no extra vector is reachable.

An \emph{explanation} of a syndrome is a set of Pauli errors and gauge mechanisms that together flip exactly its detectors. Its logical coset is the set of observables they flip. Gauge mechanisms have probability $1/2$ and add no weight, so the \emph{weight} of an explanation is the probability of its Pauli errors.

Consider any set of Pauli errors in the exact model. A loss changes what a Pauli error flips, and the approximate model keeps the lossless pattern. However, because we assume no Pauli mechanism is missing, the difference between the two is a vector of the approximate gauge span. Therefore, the same Pauli errors flip the same detectors and observables in the approximate model when combined with its gauge mechanisms, with the same weight.

Consider next any set of gauge mechanisms in the exact model. Because we assume no gauge vector is missing, some combination of gauge mechanisms of the approximate model reproduces their effect. Since all gauge mechanisms have probability $1/2$, this combination adds no weight.

\begin{figure*}
  \includegraphics{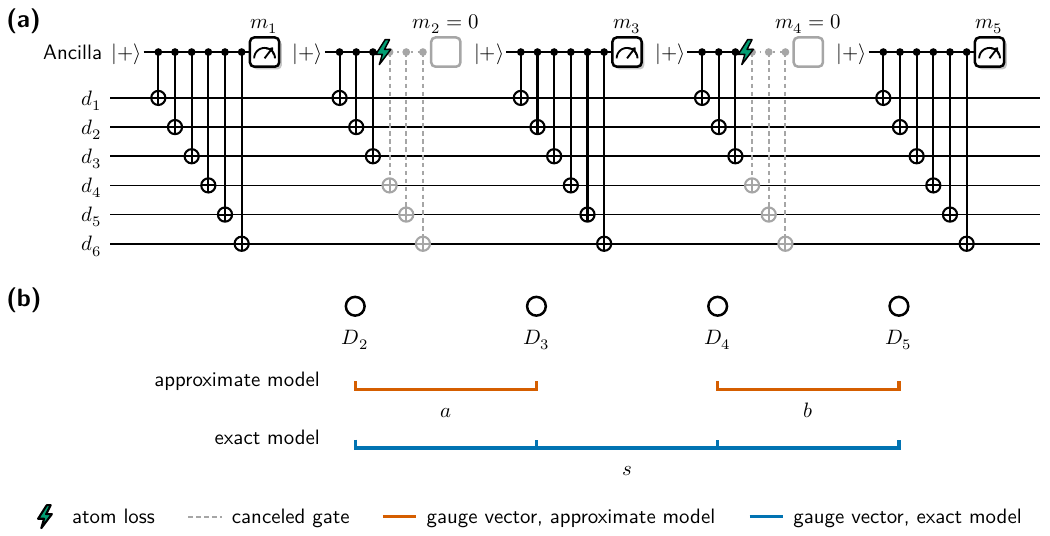}
  \caption{Two losses whose gauge spans do not add. (a) One $X$ check of the $Z$ memory over five rounds. Each round a fresh ancilla is prepared in $\ket{+}$, applies six $\tx{CX}$ gates to the data atoms $d_1$ to $d_6$ and is read out ($m_r$). The ancillas of rounds 2 and 4 are lost after their third gate, their remaining gates are canceled (dashed), and both readouts are recorded as $0$. (b) The check's detectors, $D_r = m_{r-1} \oplus m_r$. The check's value $s$ is random in the $Z$ memory and the same in every round, so with $m_2 = m_4 = 0$ it flips $D_2$ to $D_5$ together, and the exact gauge span holds the one vector $s = D_2 + D_3 + D_4 + D_5$. Compiled alone, the round-2 loss gives the vector $a = D_2 + D_3$ and the round-4 loss gives $b = D_4 + D_5$. Their sum is $s$, so the approximate model splits $s$ in two and has one extra vector. This vector is unreachable, because it flips $D_3 \oplus D_4 = m_2 \oplus m_4$, which is $0$ in every real shot. Each loss also leaves a random $X$ on $d_1$ to $d_3$, the same in both models (not shown).}
  \label{fig:twice-lost}
\end{figure*}

It follows that any explanation in the exact model has a match in the approximate model, with the same Pauli errors, the same logical coset and the same weight. The converse holds for every syndrome that a real shot produces. An explanation in the approximate model without a match in the exact model would need an extra vector whose detectors are the syndrome plus the detectors that its Pauli errors flip in the exact model. Exact mechanisms produce both, so this vector would be reachable, which our assumption excludes. \Cref{fig:twice-lost} shows an unreachable vector.

\subsubsection{Rank Tests and Exhaustive Checks}
\label{app:reach-losses}

Here we give the test for a reachable vector and then show how often one occurs, against the number of atoms that a shot lost.

On a shot, let $G$ and $L_G$ be the check and observable matrices of the approximate gauge mechanisms, and $\tilde G$ and $\tilde L_G$ those of the exact gauge mechanisms. The approximate gauge span is the column span of $\Gamma = \left[\begin{smallmatrix} G \\ L_G \end{smallmatrix}\right]$, and the exact gauge span that of $\tilde\Gamma = \left[\begin{smallmatrix} \tilde G \\ \tilde L_G \end{smallmatrix}\right]$. Let $M = [\tilde H\ \tilde G]$, with $\tilde H$ the check matrix of the exact Pauli mechanisms. An extra vector is reachable if its detectors lie in the column span of $M$.

No gauge vector is missing if $\operatorname{rank}[\Gamma\ \tilde\Gamma] = \operatorname{rank} \Gamma$. If no gauge vector is missing, there are $\operatorname{rank} \Gamma - \operatorname{rank}\tilde\Gamma$ independent extra vectors. An extra vector is unreachable if its detectors raise the rank of $M$, as no combination of exact mechanisms then flips them. The number of independent reachable vectors is therefore the number of extra vectors minus the rank that the detectors of the approximate gauge mechanisms add to $M$:
\begin{equation*}
    n_{\tx{reach}} = \operatorname{rank} \Gamma - \operatorname{rank}\tilde \Gamma - \big(\operatorname{rank}[M\ G] - \operatorname{rank} M\big).
    \label{eq:n-reach}
\end{equation*}

We check every loss location of both memory circuits on its own, 28,872 each. The circuits map onto themselves under the 72 translations of the lifting group (\Cref{sec:grouprope}), so 401 locations per memory suffice, one from each orbit of locations under the translations. At every location no gauge vector is missing and no vector is reachable. Pauli mechanisms are missing only at the 144 locations of the $X$ memory of \Cref{fig:x-memory-support}(a). Every pair of loss locations also misses no gauge vector and has no reachable vector. There are 416 million pairs per memory, checked as 5.8 million sets under the shifts. Pauli mechanisms are missing only at pairs that contain one of the 144 locations.

\begin{figure}
  \includegraphics{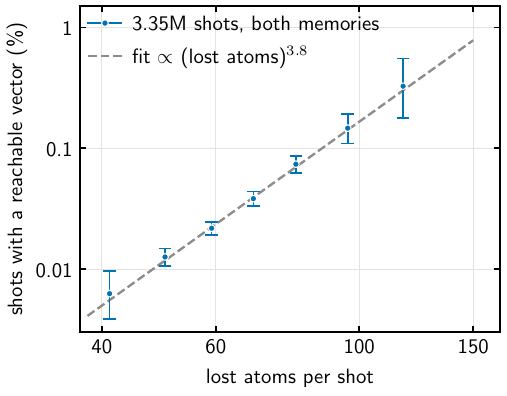}
  \caption{How often a reachable vector occurs: the share of the 3.35 million decoded shots of \Cref{fig:prior-mismatch} (both memories, $p$ from 0.4\% to 0.8\%) that hold a reachable vector, binned by the number of atoms the shot lost, with 95\% intervals. Dashed: the maximum-likelihood fit, proportional to the 3.8th power of the number of atoms lost.}
  \label{fig:reach-vs-lost}
\end{figure}

\begin{figure}
  \includegraphics{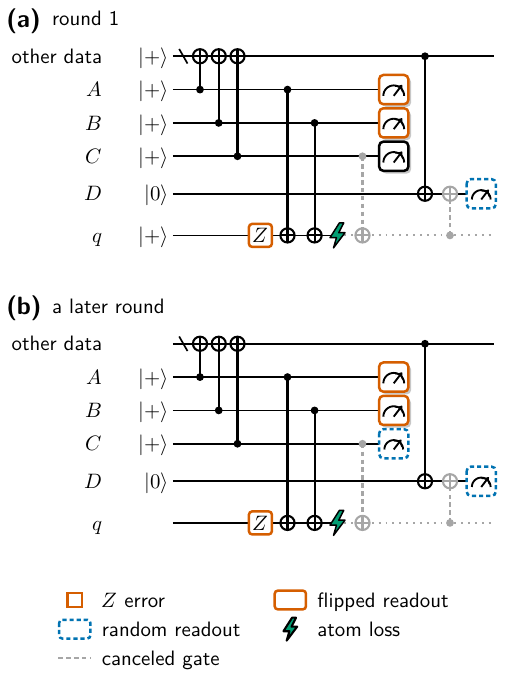}
  \caption{One loss of a data atom $q$ of the $X$ memory, after the gates of A and B. The figure shows $q$, its $X$-check ancillas A, B, and C, one of its $Z$-check ancillas (D), and the other data atoms of these checks, drawn together as one wire. The gates of each ancilla on this wire are drawn as one gate. A round runs its $X$ checks before its $Z$ checks.
  (a) Round 1: the $Z$ checks are not yet established, so C's check without $q$ anticommutes with no stabilizer of the state, and its readout stays fixed. A Pauli $Z$ error on $q$ before the gates flips the readouts of A and B. Nothing absorbs the flip that C misses, and no single Pauli error of the approximate model flips A and B alone, so the Pauli error is a new mechanism. D's readout is random, as every $Z$-check readout of round 1 is.
  (b) A later round: the $Z$ checks are stabilizers, and C's check without $q$ anticommutes with those that contain $q$. C's readout is therefore random, and its flip is a vector of the approximate gauge span. The same Pauli error flips A and B, and the gauge mechanism removes the effect on C with no cost to the weight. Therefore, via a combination of Pauli and gauge mechanisms, the approximate model has the same error with the same weight as the exact model.}
  \label{fig:x-memory-support}
\end{figure}

\Cref{fig:reach-vs-lost} shows how often a decoded shot holds a reachable vector, against the number of atoms it lost. The share grows as the 3.8th power of the number of atoms lost. The reachable vectors of these shots thus typically need about four losses at once to occur.

\subsubsection{Effect on Decoding}
\label{app:linear-decoded}

We check each of the shots that \Cref{fig:prior-mismatch}(b) decodes, both memories at $p$ from 0.4\% to 0.8\%. No gauge vector is missing on any of them. The approximate gauge span is larger than the exact one by about 0.28 dimensions per lost atom on the $X$ memory and 0.08 to 0.11 on the $Z$ memory, depending on $p$. Nearly all of these extra vectors come from two sources: the erase-determined rule, which makes a lost readout random where the detectors determine its value (\Cref{app:erase-determined}), and checks whose ancilla is lost in two rounds (\Cref{fig:twice-lost}). A reachable vector occurs in 0.02\% of the shots at $p = 0.4\%$ and in 0.3\% at $p = 0.8\%$.

We decode each shot that holds a reachable vector twice with the exact Pauli priors, once as it is and once with its reachable vectors removed. For either memory and at every $p$, removing them changes the logical error rate by less than 2.9\%, at 95\% confidence.

Only the $X$ memory has missing Pauli mechanisms, so we also decode each of its shots of \Cref{fig:prior-mismatch}(b) with and without the 144 mechanisms. Adding them changes the failures by a factor of 1.001 (95\% interval: 0.983 to 1.019).

The total variation distance of \Cref{fig:prior-mismatch}(a) compares the two models' distributions over which classes of mechanisms fire. It is therefore an upper bound on the total variation distance between their distributions of detector data. Most of it comes from mechanisms that the approximate model holds but a shot's losses make impossible, rather than from shifted probabilities.

In \Cref{fig:prior-mismatch}(b), pooled over $p$ and averaged over the two memories, the decoder given the loss locations fails 0.998 (0.969 to 1.029) times as often with the approximate Pauli priors as with the exact ones. The unchanged decoder, which infers the loss locations, fails 1.011 (0.976 to 1.048) times as often as the decoder that uses the exact priors and is given the loss locations. The intervals are paired 95\% intervals.

\section{Loss-induced Error Mechanisms in a Memory Experiment}
\label{app:loss-induced-mech}
\begin{figure}
    \centering
    \includegraphics{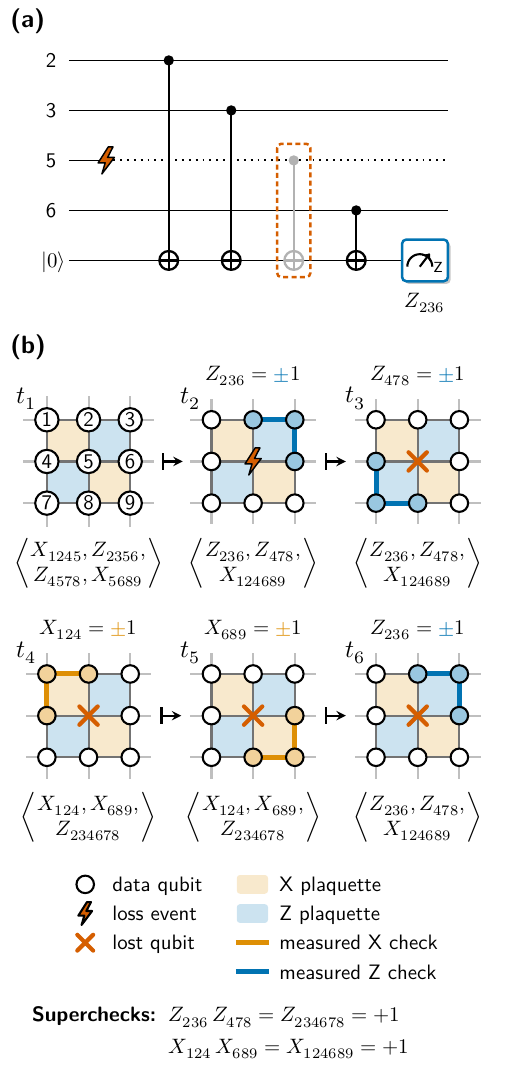}
    \caption{Effect of data qubit loss on a surface code. (a) When a gate is canceled, a partial stabilizer operator is measured instead of the full stabilizer. (b) Illustration of the flickering stabilizer pattern due to data qubit loss. For each stabilizer measurement $t_i$, the panel shows the measured operator and the new stabilizer group, written in terms of its generators $\langle \dots \rangle$. }
    \label{fig:stabilizer-evolution-circuit}
\end{figure}

In this section, we discuss the forms of error mechanisms that can appear due to loss in a memory experiment. First, consider data qubit loss. When a data qubit is lost, all gates involving that data qubit are canceled until the atom is refreshed. The syndrome extraction circuit then measures a partial stabilizer, the stabilizer with its Pauli component on the lost qubit removed. This new operator generally anticommutes with some of the stabilizers of the code, and will therefore yield a 50/50 random outcome. As per stabilizer measurement rules~\citep{aaronson2004improved,gottesman_stabilizer_1997}, the stabilizer group of the new quantum state after measurement will contain this new operator. Previous stabilizers that anticommuted with the new operator leave the group. Throughout the syndrome extraction, the measurement of partial stabilizer operators gives a flickering pattern in the syndrome. This flickering persists until the atom is refreshed. These flickers are not all completely random, however. Certain products of stabilizers, called \emph{superchecks}~\citep{stace_thresholds_2009,baranes_leveraging_2026}, will still have deterministic values, enforcing correlations between different measurements of partial stabilizer operators. These dynamics are illustrated in \Cref{fig:stabilizer-evolution-circuit}. The loss-induced error mechanisms therefore correspond to correlated flips of stabilizer values. Conditioned on the loss, each of these error mechanisms occurs with probability $1/2$, which gives them additional gauge freedom (\Cref{app:stim-subtleties}).

\begin{figure}
    \centering
    \includegraphics{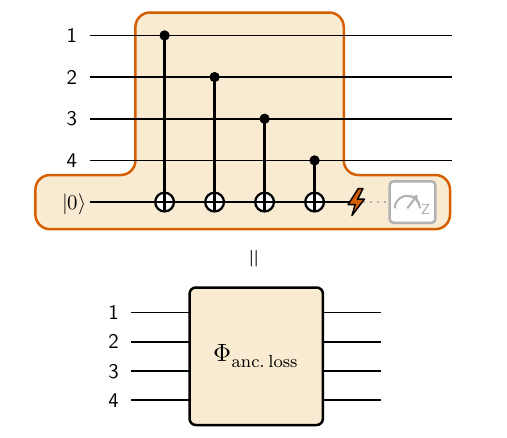}
    \caption{A lost ancilla qubit during standard syndrome extraction induces a correlated dephasing channel $\Phi_{\tx{anc.\ loss}}$ on the data qubits.}
    \label{fig:anc-loss-stinespring}
\end{figure}

We next consider the forms of the error mechanisms that can appear from losing the ancilla qubit during the standard syndrome extraction. In our noise model, we model atom loss by measuring the qubit and forgetting the outcome. On average, this is equivalent to the partial trace of the ancilla qubit. Before the trace, the entangling gates between the data qubits and the ancilla form a Stinespring dilation of a quantum channel~\citep{watrous_theory_2018}. This is illustrated in \Cref{fig:anc-loss-stinespring}. In particular, we obtain a completely dephasing channel in the same basis as the operator being measured. For a half-round of $Z$ syndrome extraction where an ancilla was lost, the channel is given by
\begin{equation}
    \label{eq:anc-loss-channel}
    \Phi_{\tx{anc.\ loss}}(\rho)=\frac{1}{2}\rho + \frac{1}{2}K\rho K^{\dagger},\quad K=\prod_{j=1}^{W_{\tx{check}}}Z_j^{l_j}.
\end{equation}
Here, $j$ indexes the data qubits participating in the check, of which there are $W_{\tx{check}}$ total. The operator $Z_j$ is the Pauli operator acting on qubit $j$, and $l_j=1$ if the gate occurred before the loss, $l_j=0$ otherwise.

The channel can be derived as follows. We can compute the Kraus operators of the channel given by \eqref{eq:anc-loss-channel}, illustrated in \Cref{fig:anc-loss-stinespring}, using the standard formula
\begin{equation*}
    K_{\pm}=\bra{\pm} \prod_{j} \tx{CX}_{j}^{l_j} \ket{0}.
\end{equation*}
Here, $\tx{CX}_{j}$ is the $\tx{CX}$ gate with control on data qubit $j$ and target on the ancilla. We take the trace in the $\ket{\pm}$ basis, as it will be most convenient. We use the following decomposition of the $\tx{CX}$ gate
\begin{align*}
    \tx{CX}=\mathbb{I}\otimes \ket{+}\bra{+}+ Z\otimes\ket{-}\bra{-}.
\end{align*}
With this identity, the Kraus operators become
\begin{align*}
    K_\pm&=\bra{\pm}\prod_{j}\lrp{ \mathbb{I}_j\otimes\ket{+}\bra{+}_{\tx{anc}}+Z_j\otimes \ket{-}\bra{-}_{\tx{anc}} }^{l_j}\ket{0} \\
    &=\frac{1}{\sqrt{2}}\lrp{\prod_j Z_j^{l_j}}^{\frac{1\mp 1}{2}}.
\end{align*}
Representing the channel in the Kraus basis with these operators yields \eqref{eq:anc-loss-channel}.

Note that this channel is equivalent to sampling a correlated Pauli $Z$ error with 50\% probability. Once again, the gauge mechanisms of the loss have probability $1/2$ conditioned on the loss location.

We now discuss how these error mechanisms lead to a non-degenerate factor graph in the case of memory experiments. The general construction of the ladder (\Cref{sec:fg-construction}) allows for degenerate error mechanisms if they appear in many unique sets, but do not fit within a containment or every-rung set. Further, when placing error mechanisms in containment sets, we combine multiple mechanisms from multiple rungs, averaging their probabilities weighted by the loss location priors. For memory experiments, the errors are non-degenerate and this averaging is exact. To see this, we consider the error mechanisms presented above. For ancilla loss, the errors at various rungs lead to correlated Pauli errors of varying weight, through \eqref{eq:anc-loss-channel}. These errors are all distinct and mutually exclusive, so they sit on a mutual exclusion node, such as wire 1 of \Cref{fig:loss-aware-factor-graph}(a). For data qubit loss, we obtain the flickering stabilizer pattern of \Cref{fig:stabilizer-evolution-circuit}. If an atom is lost before a given syndrome extraction round, then all of the partial stabilizer measurement outcomes are correlated, as they must be consistent with the supercheck. These correlated error mechanisms are connected to the containment set variables, as they may fire for loss at \emph{any} time preceding the round. If the atom is lost mid-round, then only the remaining partial checks of the round will flicker, and so the correlated error will be of lower weight. These errors are connected to the unique set variables. The errors cleanly partition into unique and containment sets, and the resulting factor graph contains no degeneracies within a wire. As previously seen, the lack of degeneracy is very important for BP decoder performance~\citep{poulin_iterative_2008,raveendran_trapping_2021}.
 All of these errors have conditional probability $1/2$, so their prior-weighted average is also $1/2$ and the prior-averaging is exact.

For atom loss in a general Clifford circuit, all canceled gates manifest as Clifford errors. A loss-induced error therefore either flips a measurement deterministically (a baseline shift) or makes it a fair coin flip (a gauge mechanism), because a noiseless stabilizer circuit allows no other outcome. Prior-averaging is only inexact when baseline shifts are averaged with gauge mechanisms. However, many error correction circuits satisfy the \emph{zero-reference condition}~\citep{staples_neural_2026}, that is, they have no baseline shifts for any configuration of skipped gates. We therefore broadly expect the prior-averaging approximation to be exact. This is confirmed by the results of \Cref{tab:logical-factor-tab} (\Cref{app:logical-factor-graphs}).

\section{Factor Graphs for Logical Circuits}\label{app:logical-factor-graphs}

This study is restricted to memory circuits, but the two properties shown in \Cref{app:loss-induced-mech}, no degeneracy within a wire and exact prior-averaging, also hold for many logical circuits. This is a first step toward using the loss-aware factor graph for quantum computation.
Some of the logical circuits we examine require anti-containment set nodes. This is accomplished in our algorithm by connecting the errors of the anti-containment sets to the containment set variables and by setting their conditional probability such that they only fire when the containment set variable is zero.
We run the construction of \Cref{sec:fg-construction} on magic state cultivation circuits from \citet{gidney_magic_2024}, surgery circuits from \citet{bhardwaj_high-rate_2026}, and various surgery and logical circuits generated from the \textbf{tqec} library~\citep{suau_tqec_2026}. We strip the provided circuits of their noise, and annotate them according to our noise model. We also measure out every qubit before resets and at the final round to herald loss. We count the degenerate error mechanisms among the wires of the factor graph, and the containment and fused nodes for which the probability-averaging is not exact. These results do not indicate decoding performance, but they show that the factor graph can accurately model the error mechanisms of the circuit, which is the first step. The results are presented in \Cref{tab:logical-factor-tab}. We see that for most of the circuits considered, there are few or no degeneracies and prior-averaging is exact.

\begin{table*}[p]
\centering
\caption{Number of degenerate error mechanisms and of inexact probability averages in the loss ladders of various logical circuits, annotated with our noise model.}\label{tab:logical-factor-tab}
\begin{tabular}{ccccc}
\toprule
circuit description & provenance & wire count & degenerate errors count & inexact averages count \\
\midrule
cultivation (Bell), $d=3$ & \citet{gidney_magic_2024} & 25 & 3 & 0 \\
cultivation (unitary), $d=3$ & \citet{gidney_magic_2024} & 27 & 7 & 0 \\
cultivation (teleport), $d=3$ & \citet{gidney_magic_2024} & 38 & 4 & 0 \\
cultivation (unitary), $d=5$ & \citet{gidney_magic_2024} & 118 & 34 & 0 \\
surface-code CNOT, X, $d=3$ & \citet{gidney_magic_2024} & 233 & 0 & 0 \\
surface-code CNOT, Z, $d=3$ & \citet{gidney_magic_2024} & 233 & 0 & 0 \\
color-code escape, $d=3\to9$ & \citet{gidney_magic_2024} & 682 & 0 & 0 \\
surface-code CNOT, X, $d=5$ & \citet{gidney_magic_2024} & 961 & 0 & 0 \\
surface-code CNOT, Z, $d=5$ & \citet{gidney_magic_2024} & 961 & 0 & 0 \\
surface-code CNOT, X, $d=7$ & \citet{gidney_magic_2024} & 2481 & 0 & 0 \\
surface-code CNOT, Z, $d=7$ & \citet{gidney_magic_2024} & 2481 & 0 & 0 \\
surface-code CNOT, X, $d=9$ & \citet{gidney_magic_2024} & 5081 & 0 & 0 \\
surface-code CNOT, Z, $d=9$ & \citet{gidney_magic_2024} & 5081 & 0 & 0 \\
\midrule
surgery $\llbracket300,60,14\rrbracket$, X, joint code only & \citet{bhardwaj_high-rate_2026} & 3467 & 0 & 0 \\
surgery $\llbracket300,60,14\rrbracket$, X, with connectors & \citet{bhardwaj_high-rate_2026} & 3947 & 0 & 0 \\
\midrule
stability, X, $d=3$ & tqec~\citep{suau_tqec_2026} & 31 & 0 & 0 \\
stability, Z, $d=3$ & tqec~\citep{suau_tqec_2026} & 31 & 0 & 0 \\
memory, X, $d=3$ & tqec~\citep{suau_tqec_2026} & 33 & 0 & 0 \\
memory, Z, $d=3$ & tqec~\citep{suau_tqec_2026} & 33 & 0 & 0 \\
stability, X, $d=5$ & tqec~\citep{suau_tqec_2026} & 143 & 0 & 0 \\
stability, Z, $d=5$ & tqec~\citep{suau_tqec_2026} & 143 & 0 & 0 \\
memory, X, $d=5$ & tqec~\citep{suau_tqec_2026} & 145 & 0 & 0 \\
memory, Z, $d=5$ & tqec~\citep{suau_tqec_2026} & 145 & 0 & 0 \\
move-rotation via surgery, X, $d=3$ & tqec~\citep{suau_tqec_2026} & 177 & 0 & 0 \\
move-rotation via surgery, Z, $d=3$ & tqec~\citep{suau_tqec_2026} & 177 & 0 & 0 \\
CZ via surgery (IZ $\to$ IZ), $d=3$ & tqec~\citep{suau_tqec_2026} & 224 & 0 & 0 \\
CZ via surgery (ZI $\to$ ZI), $d=3$ & tqec~\citep{suau_tqec_2026} & 224 & 0 & 0 \\
CNOT via surgery, X, $d=3$ & tqec~\citep{suau_tqec_2026} & 297 & 0 & 0 \\
CNOT via surgery, Z, $d=3$ & tqec~\citep{suau_tqec_2026} & 297 & 0 & 0 \\
three CNOTs via surgery, X, $d=3$ & tqec~\citep{suau_tqec_2026} & 443 & 0 & 0 \\
three CNOTs via surgery, Z, $d=3$ & tqec~\citep{suau_tqec_2026} & 446 & 1 & 0 \\
Steane encoding via surgery, X, $d=3$ & tqec~\citep{suau_tqec_2026} & 697 & 0 & 0 \\
Steane encoding via surgery, Z, $d=3$ & tqec~\citep{suau_tqec_2026} & 698 & 1 & 0 \\
move-rotation via surgery, X, $d=5$ & tqec~\citep{suau_tqec_2026} & 745 & 0 & 0 \\
move-rotation via surgery, Z, $d=5$ & tqec~\citep{suau_tqec_2026} & 745 & 0 & 0 \\
CZ via surgery (IZ $\to$ IZ), $d=5$ & tqec~\citep{suau_tqec_2026} & 924 & 0 & 0 \\
CZ via surgery (ZI $\to$ ZI), $d=5$ & tqec~\citep{suau_tqec_2026} & 924 & 0 & 0 \\
CNOT via surgery, X, $d=5$ & tqec~\citep{suau_tqec_2026} & 1345 & 0 & 0 \\
CNOT via surgery, Z, $d=5$ & tqec~\citep{suau_tqec_2026} & 1345 & 0 & 0 \\
three CNOTs via surgery, X, $d=5$ & tqec~\citep{suau_tqec_2026} & 1841 & 0 & 0 \\
three CNOTs via surgery, Z, $d=5$ & tqec~\citep{suau_tqec_2026} & 1844 & 0 & 0 \\
Steane encoding via surgery, X, $d=5$ & tqec~\citep{suau_tqec_2026} & 2893 & 0 & 0 \\
Steane encoding via surgery, Z, $d=5$ & tqec~\citep{suau_tqec_2026} & 2894 & 0 & 0 \\
\midrule
gross $\llbracket144,12,12\rrbracket$, X & this work & 2304 & 0 & 0 \\
gross $\llbracket144,12,12\rrbracket$, Z & this work & 2304 & 0 & 0 \\
\bottomrule
\end{tabular}
\end{table*}

\begin{widetext}
\allowdisplaybreaks[2]

\section{Ladder Factors}\label{app:ladder-factors}

This appendix gives the explicit equations for the factors of the loss-aware factor graph (\Cref{sec:fg-factors}). \Cref{app:message-derivation} then derives the sum-product messages of \Cref{sec:loss-message-passing-rules} from these equations.

\subsection{Check Factors}

Let $H^{(p)}_k$ (resp.\ $H^{(w)}_k$) denote the $k$-th row of the check matrix $H^{(p)}$ (resp.\ $H^{(w)}$). The matrix $H^{(w)}$ is the direct sum of the per-location check matrices $H^{(w, \,l)}$, which treat baseline shifts as additional deterministic error mechanisms. Let $\mathbf{e}^{(p)}$ and $\mathbf{e}^{(w)}$ be the vectors of the random variables of the Pauli and loss error mechanisms.
We have one check factor for each row, given by the following equation
\begin{equation}\label{eq:check-factor}
    F_k^{(\tx{check})}\lrp{\mathbf{e}^{(p)},\lrcb{\mathbf{e}^{(w)}}_{w\in\mathcal{F}}}
    =\mathbb{I}\lrb{H^{(p)}_k\mathbf{e}^{(p)}\oplus \bigoplus_{w\in\mathcal{F}}\lrp{H^{(w)}_k\mathbf{e}^{(w)}}=d_k}.
\end{equation}
Here, $\mathbb{I}\lrb{\text{statement}}$ is the \emph{indicator function}, equal to one when the statement inside brackets is true, and zero otherwise. Here, $d_k$ is the observed value of the $k$-th detector.

\subsection{Pauli Probability Factor}

We have one factor per Pauli mechanism, given by the following equation.
\begin{equation}\label{eq:pauli-factor-prior}
    F_j^{(\tx{Pauli})}\lrp{e_j^{(p)}}=\Prob{e_j^{(p)}},
\end{equation}
where $\Prob{\cdot}$ is the probability distribution for the random variable associated to the error mechanism.

\subsection{Every-rung Probability Factor}

These factors are independent, and so we have one per every-rung error node.
\begin{align}\label{eq:every-rung-prob-factor}
    F_{w,j}^{(\tx{all})}(e_j^{(w)})&=\Prob{e_j^{(w)}} \\
    \nonumber &=:\sum_{l=1}^{l_{\max}}\Prob{e_j^{(w)}\mid u_l^{(w)}=1}\Prob{u_l^{(w)}=1}.
\end{align}
The every-rung error probability is the prior-weighted average of the fused errors. Here, the priors $\Prob{u_l^{(w)}=1}$ are conditioned on the wire being lost. With slight abuse of notation, $e_j^{(w)}$ and other variables refer to both the node on the factor graph and the random variable. We therefore use the shorthand $\Prob{e_j^{(w)}\mid u_l^{(w)}}$ to denote the probability of obtaining the \emph{value of the node} $e_j^{(w)}$ from the random variable $e_j^{(w)}$, conditioned on $u_l^{(w)}$.

\subsection{Conditional Error Probability Factors}

This factor assigns the error mechanism its probability of occurring conditioned on its parent set node being active.
\begin{equation}\label{eq:cond-error-prob-factor}
    F_{w,j}^{(\tx{cond.})}\lrp{e_j^{(w)},u_l^{(w)}}=\Prob{e_j^{(w)}\mid u_l^{(w)}}.
\end{equation}
Often, we will have $\Prob{e_j^{(w)}=1\mid u_l^{(w)}=0}=0$, as the error cannot occur if the loss did not occur.

\subsection{Temporal Ordering Factors}\label{app:temp-ordering-factor}

The equation for the general temporal ordering factors is given by
\begin{equation}\label{eq:temp-order-factor}
    F_{w,l}^{(\tx{temp.})}\lrp{c_{l+1}^{(w)},c_l^{(w)},u_l^{(w)}}=\begin{cases}
        \Prob{u_l^{(w)}=1},& \text{if}\ \lrp{c_{l+1}^{(w)},c_l^{(w)},u_l^{(w)}}=(1,0,1), \\
        1,& \text{if}\ \lrp{c_{l+1}^{(w)},c_l^{(w)},u_l^{(w)}}=(1,1,0)\ \text{or}\ (0,0,0),\\
        0,& \text{otherwise.}
    \end{cases}
\end{equation}

We need to introduce two special cases for the boundaries. At the first rung, being lost before the second rung is equivalent to being lost at the first, so $c_2^{(w)}\equiv u_1^{(w)}$. We use $u_1^{(w)}$ to label the node, to which we must assign its probability. It therefore gets a prior factor, given by the following equation.
\begin{equation*}\label{eq:init-temp-order-factor}
    F_{w}^{(\tx{init.})}\lrp{u_1^{(w)}}=\begin{cases}\Prob{u_1^{(w)}},& \text{if}\ u_1^{(w)}=1 \\ 1,& \text{otherwise.}\end{cases}
\end{equation*}
This factor is defined slightly differently to the Pauli priors since we are enforcing correlated mutual exclusion statistics on location probabilities.

Second, we must consider the final boundary. At the final boundary, the factor only encodes two possibilities: a loss occurring at the last rung or a loss occurring before the last rung. The factor therefore only connects to two nodes. The factor is given by \eqref{eq:final-temp-order-factor}. It generally can also connect to a three-state variable, in which case the factor is instead given by \eqref{eq:final-temp-order-factor-three-state}. Note that at the boundary, the three-state variable will only take on the values $-1,0$, as the case of the atom being lost later is impossible.
At the final rung boundary, which we give the index $l_{\max}$, the temporal ordering factor node is given by
\begin{equation}\label{eq:final-temp-order-factor}
    F_{w,l_{\max}}^{(\tx{temp.})}\lrp{c_{l_{\max}}^{(w)},u_{l_{\max}}^{(w)}}=\begin{cases}
        \Prob{u_{l_{\max}}^{(w)}=1},& \text{if}\ \lrp{c_{l_{\max}}^{(w)},u_{l_{\max}}^{(w)}}=(0,1) \\
        1,& \text{if}\ \lrp{c_{l_{\max}}^{(w)},u_{l_{\max}}^{(w)}}=(1,0),\\
        0,& \text{otherwise.}
    \end{cases}
\end{equation}

A temporal ordering factor can also connect to a three-state variable, $F_{w,l}^{(\tx{temp.})}(c_{l+1}^{(w)},c_l^{(w)},u_l^{(w)},\pi_l^{(w)})$, whose value the set nodes fix completely. The factor is then
\begin{equation*}\label{eq:temp-order-factor-three-state}
    F_{w,l}^{(\tx{temp.})}\lrp{c_{l+1}^{(w)},c_l^{(w)},u_l^{(w)},\pi_l^{(w)}}=\begin{cases}
        \Prob{u_l^{(w)}=1},& \text{if}\ \lrp{c_{l+1}^{(w)},c_l^{(w)},u_l^{(w)},\pi_l^{(w)}}=(1,0,1,0), \\
        1,& \text{if}\ \lrp{c_{l+1}^{(w)},c_l^{(w)},u_l^{(w)},\pi_l^{(w)}}=(1,1,0,-1)\ \text{or}\ (0,0,0,1),\\
        0,& \text{otherwise.}
    \end{cases}
\end{equation*}
If each location is an independent loss channel with probability $p_L$, then $\Prob{u_l^{(w)}=1}= (1-p_L)^{l-1}p_L$.
With the addition of the three-state variable connection, the final boundary factor of \eqref{eq:final-temp-order-factor} is instead given by
\begin{equation}\label{eq:final-temp-order-factor-three-state}
    F_{w,l_{\max}}^{(\tx{temp.})}\lrp{c_{l_{\max}}^{(w)},u_{l_{\max}}^{(w)},\pi_{l_{\max}}^{(w)}}=\begin{cases}
        \Prob{u_{l_{\max}}^{(w)}=1},& \text{if}\ \lrp{c_{l_{\max}}^{(w)},u_{l_{\max}}^{(w)},\pi_{l_{\max}}^{(w)}}=(0,1,0) \\
        1,& \text{if}\ \lrp{c_{l_{\max}}^{(w)},u_{l_{\max}}^{(w)},\pi_{l_{\max}}^{(w)}}=(1,0,-1),\\
        0,& \text{otherwise.}
    \end{cases}
\end{equation}

\subsection{Exclusion Factors}

Consider a conditional mutual exclusion factor connected to a unique set variable and to loss error mechanisms. Let $\Gamma$ be the set of loss error mechanisms connected to the node.
The equation for the conditional factor is given by
\begin{align}\label{eq:cond-mutual-excl-factor}
    &F_{w,l}^{(\tx{c.excl.})}\lrp{u_l^{(w)},\lrcb{e_\lambda^{{(w)}}}_{\lambda\in\Gamma}}\nonumber\\
    &\quad=\begin{cases}
        \Prob{e_{i}^{(w)}=1\mid u_l^{(w)}=1},& \text{if}\ e_{i}^{(w)}=u_l^{(w)}=1,\ e_k^{(w)}=0\ \forall \ k\neq i,\ k\in\Gamma,\\
        \Prob{e_{i}^{(w)}=0\, \forall\, i\in\Gamma\mid u_l^{(w)}=1},& \text{if}\ u_l^{(w)}=1,e_i^{(w)}=0\ \forall \ i\in\Gamma, \\
        1,& \text{if}\ u_l^{(w)}=e_{\lambda}^{(w)}=0\ \forall\ \lambda,\\
        0,& \text{otherwise.}
    \end{cases}
\end{align}
To simplify notation, we also use the shorthand $\Prob{\emptyset_{w,l}}:=\Prob{e_{i}^{(w)}=0\, \forall\, i\in\Gamma\mid u_l^{(w)}=1}$. The equation for the unconditional factor is given by
\begin{equation}\label{eq:uncond-mutual-excl-factor}
    F_{w}^{(\tx{u.excl.})}\lrp{\lrcb{e_\lambda^{{(w)}}}_{\lambda\in\Gamma}}=\begin{cases}
        \Prob{e_{i}^{(w)}=1},& \text{if}\ e_{i}^{(w)}=1,\ e_k^{(w)}=0\ \forall \ k\neq i,\ k\in\Gamma,\\
        \Prob{e_{i}^{(w)}=0\, \forall\, i\in\Gamma},& \text{if}\ e_i^{(w)}=0\ \forall \ i\in\Gamma, \\
        0,& \text{otherwise.}
    \end{cases}
\end{equation}
When the unconditional factor is additionally connected to a many-state node, it is given by the equation
\begin{align}\label{eq:uncond-mutual-excl-factor-many-state}
    &F_{w}^{(\tx{u.excl.})}\lrp{\lrcb{e_\lambda^{{(w)}}}_{\lambda\in\Gamma},\zeta^{(w)}}\nonumber\\
    &\quad=\begin{cases}
        \Prob{e_i^{(w)}=1\mid u_i^{(w)}=1},& \text{if}\ e_{i}^{(w)}=1,\ \zeta^{(w)}=i,\ e_k^{(w)}=0\ \forall \ k\neq i,\ k\in\Gamma,\\
        \Prob{e_i^{(w)}=0\mid u_j^{(w)}=1},& \text{if}\ e_i^{(w)}=0\ \forall \ i\in\Gamma,\ \zeta^{(w)}=j, \\
        0,& \text{otherwise.}
    \end{cases}
\end{align}

\subsection{Correlation Patches}\label{app:corr-patch-explanation}

In this subsection, we explain the equations for the correlation patch factors. To understand the patches, consider the following scenario.
Suppose atom 1 has a single-qubit loss channel with probability $p_1$ at location $l_1$ after a two-qubit gate, and atom 2 has a channel with probability $p_2$ at location $l_2$ after the same gate. These independent channels are followed by a correlated loss channel on both atoms with probability $p_3$. Let $B_1$ (resp.\ $B_2$) be the probability that atom 1 (resp.\ 2) was lost before the location and let $S_1$ (resp.\ $S_2$) be the probability that atom 1 (resp.\ 2) was lost after the location.  Let $\pi_{l_1}^{(1)},\pi_{l_2}^{(2)}$ be the three-state variables associated with the loss of these two atoms at these locations.
\Cref{tab:correlation-patch-probs} gives the probability of each event that the three-state variables describe, in the uncorrelated model that the ladders compute and in the correlated model that we want the factor graph to compute. To map between the two, we must apply the corrections of \Cref{tab:correlation-patch-correction}. These corrections give the correct probabilities when multiplied with the factors of the independent ladders. Occasionally, we will merge degenerate errors between different unique sets or containment sets. When this is done with correlated loss error mechanisms, we do not completely merge. We instead leave the rung partially un-fused with effective locations to separate out the correlated location, so that it may be connected to a three-state variable.

Note that \Cref{tab:correlation-patch-probs} demonstrates how the patch works for the special case of a single correlation patch per wire, in which case $S_i,B_j$ are the same for both models, and so \Cref{tab:patch-table-a} is \Cref{tab:patch-table-b} multiplied by \Cref{tab:correlation-patch-correction}. The patch of \Cref{tab:correlation-patch-correction} holds more generally. It is the ratio of this gate's local factors in the correlated and independent models, and depends only on the local channel parameters $p_1,p_2,p_3$. Since the joint loss distribution factorizes over gates, multiplying the independent model by such a factor at each correlated channel is exact, even if $S_i,B_j$ differ between the models.

\begin{table*}[]
    \centering
    \caption{Probabilities of the different events represented by three-state variables $\pi_{l_1}^{(1)}$ and $\pi_{l_2}^{(2)}$ for atom loss after a two-qubit gate. We consider a model with correlations, a model without them, and the mapping between the two. Here, $p_1,p_2$ are the independent loss probabilities for atoms 1 and 2 respectively, and $p_3$ the probability of correlated loss when the correlated channel is also present. $B_1,B_2$ are the probabilities of loss occurring anywhere before the gate for each atom, and $S_1,S_2$ are the probabilities of loss occurring at a later gate. }
    \label{tab:correlation-patch-probs}
    \begin{subtable}{1\linewidth}
    \begin{tabular}{cccc}
        \toprule
         & $\pi_{l_1}^{(1)}=-1$ (lost before $l_1$) & $\pi_{l_1}^{(1)}=0$ (lost at $l_1$) & $\pi_{l_1}^{(1)}=1$ (lost after $l_1$) \\
         \midrule
         $\pi_{l_2}^{(2)}=-1$ (lost before $l_2$) & $B_1B_2$ & $B_2(1-B_1)\lrb{p_1+p_3(1-p_1)} $ & $B_2S_1(1-p_3)$ \\
         $\pi_{l_2}^{(2)}=0$ (lost at $l_2$) & $B_1(1-B_2)\lrb{p_2+p_3(1-p_2)}$ & $(1-B_1)(1-B_2)\lrb{p_1p_2+(1-p_1p_2)p_3}$ & $S_1(1-B_2)(1-p_3)p_2$ \\
         $\pi_{l_2}^{(2)}=1$ (lost after $l_2$) & $B_1S_2(1-p_3)$ & $S_2(1-B_1)(1-p_3)p_1$ & $S_1S_2(1-p_3)$ \\
         \bottomrule
    \end{tabular}
    \caption{Probabilities in the correlated model, with a correlated channel of parameter $p_3$. \label{tab:patch-table-a}}
    \end{subtable}
    \begin{subtable}{1\linewidth}
    \begin{tabular}{cccc}
        \toprule
         & $\pi_{l_1}^{(1)}=-1$ (lost before $l_1$) & $\pi_{l_1}^{(1)}=0$ (lost at $l_1$) & $\pi_{l_1}^{(1)}=1$ (lost after $l_1$) \\
         \midrule
         $\pi_{l_2}^{(2)}=-1$ (lost before $l_2$) & $B_1B_2$ & $B_2(1-B_1)p_1 $ & $B_2S_1$ \\
         $\pi_{l_2}^{(2)}=0$ (lost at $l_2$) & $B_1(1-B_2)p_2$ & $(1-B_1)(1-B_2)p_1p_2$ & $S_1(1-B_2)p_2$ \\
         $\pi_{l_2}^{(2)}=1$ (lost after $l_2$) & $B_1S_2$ & $S_2(1-B_1)p_1$ & $S_1S_2$ \\
         \bottomrule
    \end{tabular}
    \caption{Probabilities in the absence of the correlated loss channel. \label{tab:patch-table-b}}
    \end{subtable}
    \begin{subtable}{1\linewidth}
    \begin{tabular}{cccc}
        \toprule
         & $\pi_{l_1}^{(1)}=-1$ (lost before $l_1$) & $\pi_{l_1}^{(1)}=0$ (lost at $l_1$) & $\pi_{l_1}^{(1)}=1$ (lost after $l_1$) \\
         \midrule
         $\pi_{l_2}^{(2)}=-1$ (lost before $l_2$) & $1$ & $ p_1^{-1}\lrp{p_1+(1-p_1)p_3} $ & $1-p_3$ \\
         $\pi_{l_2}^{(2)}=0$ (lost at $l_2$) & $p_2^{-1}\lrp{p_2+p_3(1-p_2)}$ & $p_1^{-1}p_2^{-1}\lrp{p_1p_2+(1-p_1p_2)p_3}$ & $1-p_3$ \\
         $\pi_{l_2}^{(2)}=1$ (lost after $l_2$) & $1-p_3$ & $1-p_3$ & $1-p_3$ \\
         \bottomrule
    \end{tabular}
    \caption{Values of $F^{(\tx{patch})}_{1,2,l_1,l_2}(\pi_{l_1}^{(1)},\pi_{l_2}^{(2)})$.  Correction applied by the correlation patch factor to map between the independent and correlated models. \label{tab:correlation-patch-correction}}
    \end{subtable}
\end{table*}

\subsection{Many-state Prior Factors}\label{sec:zeta-prior-factor}

The equation for many-state prior factors is given by
\begin{equation}\label{eq:zeta-prior-factor}
    F_{w}^{(\tx{loss})}(\zeta^{(w)})=\Prob{u_{\zeta^{(w)}}^{(w)}=1}.
\end{equation}

\subsection{Many-to-three Factors}
The many-to-three factor is given by
\begin{equation}\label{eq:many-to-three-factor}
    F_{w,l}^{(\tx{many}\rightarrow 3)}(\zeta^{(w)},\pi_l^{(w)})=\begin{cases}
        1,& \pi_l^{(w)}=-1, \ \zeta^{(w)}\leq l-1,\\
        1,& (\zeta^{(w)},\pi_l^{(w)})=(l,0), \\
        1,& \pi_l^{(w)}=1, \ \zeta^{(w)}\geq l+1, \\
        0,& \text{otherwise.}
    \end{cases}
\end{equation}

\subsection{Derivation of the Messages}\label{app:message-derivation}

This subsection contains the derivations of the equations for the messages found in the main text.
First, we consider the messages to variables.
Let $\Gamma$ be the set of factors $F_j$, $j\in\Gamma$, connected to a variable $v$. The following equations govern the outgoing messages for ratios and logits, $\rho_{v\rightarrow F_i}$ and $\ell_{v\rightarrow F_i}$, in terms of the incoming messages from the factors to the variable.
\begin{equation*}
    \rho_{v\rightarrow F_i}=\prod_{j\in\Gamma\setminus i}\rho_{F_j\rightarrow v},\quad \ell_{v\rightarrow F_i}=\sum_{j\in\Gamma\setminus i}\ell_{F_j\rightarrow v}.
\end{equation*}
To derive the messages from the factors, we follow the prescriptions of \citet{kschischang_factor_2001,richardson_modern_2008} for general factor graphs.
Let $\Gamma$ be the set of variables $v_j$, $j\in\Gamma$, connected to a factor $F$. The messages from the factor to the variables are then given by
\begin{equation*}
    \rho_{F\rightarrow v_i}=\frac{\sum_{\lrcb{v_j}_{j\in\Gamma\setminus i}}F\lrp{\lrcb{v_j}_{j\neq i},v_i=0}\prod_{j\in\Gamma\setminus i}\mu_{v_j}(v_j)}{\sum_{\lrcb{v_j}_{j\in\Gamma\setminus i}}F\lrp{\lrcb{v_j}_{j\neq i},v_i=1}\prod_{j\in\Gamma\setminus i}\mu_{v_j}(v_j)},
\end{equation*}
where $\lrcb{v_j}_{j\in\Gamma\setminus i}$ denotes a configuration of specific values of the variables, which are summed over in the above equation.

\subsubsection{Temporal Ordering Factors}
\label{app:msg-temporal}

We start with the general temporal ordering factor $F_{w,l}^{(\tx{temp.})}(c_{l+1}^{(w)},c_l^{(w)},u_l^{(w)})$ of \eqref{eq:temp-order-factor} and its message to the containment node $c_l^{(w)}$.
\begin{align*}
    \rho_{F_{w,l}^{(\tx{temp.})}\rightarrow c_{l}^{(w)}}
    &=\frac{\sum_{c_{l+1}^{(w)},u_{l}^{(w)}}F_{w,l}^{(\tx{temp.})}(c_{l+1}^{(w)},0,u_{l}^{(w)})\mu_{c_{l+1}^{(w)}}(c_{l+1}^{(w)})\mu_{u_{l}^{(w)}}(u_{l}^{(w)})}{\sum_{c_{l+1}^{(w)},u_{l}^{(w)}}F_{w,l}^{(\tx{temp.})}(c_{l+1}^{(w)},1,u_{l}^{(w)})\mu_{c_{l+1}^{(w)}}(c_{l+1}^{(w)})\mu_{u_{l}^{(w)}}(u_{l}^{(w)})} \\
    & = \frac{\mu_{c_{l+1}^{(w)}}(0)\mu_{u_{l}^{(w)}}(0)+\Prob{u_l^{(w)}=1}\mu_{c_{l+1}^{(w)}}(1)\mu_{u_{l}^{(w)}}(1)}{\mu_{c_{l+1}^{(w)}}(1)\mu_{u_l^{(w)}}(0)} \\*
    & = \frac{\rho_{c_{l+1}^{(w)}}\rho_{u_l^{(w)}}+\Prob{u_l^{(w)}=1}}{\rho_{u_l^{(w)}}}.
\end{align*}
Here, we use $\mu_{x}(y)$ to denote the message from variable $x$ to the factor, for the value $y$. These messages depend on the factor to which they are being sent, but we omit this dependence for ease of reading. Note that we also use degenerate notation for the variables, and the values the variables take on. Taking the logarithm of both sides, one arrives at
\begin{equation*}
    \ell_{{F_{w,l}^{(\tx{temp.})}\rightarrow c_{l}^{(w)}}}=\log\lrb{\exp\lrp{\ell_{c_{l+1}^{(w)}}+\ell_{u_l^{(w)}}}+ \Prob{u_l^{(w)}=1}}  - \ell_{u_l^{(w)}}.
\end{equation*}

When the factor is also connected to a three-state variable $\pi_l^{(w)}$, we have that
\begin{align*}
   \rho_{F_{w,l}^{(\tx{temp.})}\rightarrow c_{l}^{(w)}}
    &=\frac{\sum_{c_{l+1}^{(w)},u_{l}^{(w)}}F_{w,l}^{(\tx{temp.})}(c_{l+1}^{(w)},0,u_{l}^{(w)})\mu_{c_{l+1}^{(w)}}(c_{l+1}^{(w)})\mu_{u_{l}^{(w)}}(u_{l}^{(w)})\mu_{\pi_l^{(w)}}(\pi_l^{(w)})}{\sum_{c_{l+1}^{(w)},u_{l}^{(w)}}F_{w,l}^{(\tx{temp.})}(c_{l+1}^{(w)},1,u_{l}^{(w)})\mu_{c_{l+1}^{(w)}}(c_{l+1}^{(w)})\mu_{u_{l}^{(w)}}(u_{l}^{(w)})\mu_{\pi_l^{(w)}}(\pi_l^{(w)})} \\*
    &= \frac{\rho_{c_{l+1}^{(w)}}\rho_{u_l^{(w)}}\mu_{\pi_l^{(w)}}(1)+\Prob{u_l^{(w)}=1}\mu_{\pi_l^{(w)}}(0)}{\rho_{u_l^{(w)}}\mu_{\pi_l^{(w)}}(-1)}.
\end{align*}
Note that in principle we should also sum over the values of $\pi_l^{(w)}$, and that the factor $F^{(\tx{temp.})}_{w,l}$ should also depend on the variable. We omit it from the notation as the value of $\pi_l^{(w)}$ is completely fixed by the set variables. Taking the logarithm yields
\begin{align}
    \ell_{{F_{w,l}^{(\tx{temp.})}\rightarrow c_{l}^{(w)}}}&= \log\left[\exp\lrp{\ell_{c_{l+1}^{(w)}}+\ell_{u_l^{(w)}}+\log\mu_{\pi_l^{(w)}}(1)}+ \Prob{u_l^{(w)}=1} \times \mu_{\pi_l^{(w)}}(0)\right] \nonumber \\*
    &\quad{} - \log\mu_{\pi_l^{(w)}}(-1) - \ell_{u_l^{(w)}}. \label{eq:msg-temp-to-ci-three-state}
\end{align}
Connecting a three-state variable to the factor multiplies the message by extra terms, which become additive terms in its logarithm.

Next, we derive the message to the containment node $c_{l+1}^{(w)}$.
\begin{align*}
    \rho_{F_{w,l}^{(\tx{temp.})}\rightarrow c_{l+1}^{(w)}}
    &=\frac{\sum_{c_{l}^{(w)},u_{l}^{(w)}}F_{w,l}^{(\tx{temp.})}(0,c_{l}^{(w)},u_{l}^{(w)})\mu_{c_{l}^{(w)}}(c_{l}^{(w)})\mu_{u_{l}^{(w)}}(u_{l}^{(w)})}{\sum_{c_{l}^{(w)},u_{l}^{(w)}}F_{w,l}^{(\tx{temp.})}(1,c_{l}^{(w)},u_{l}^{(w)})\mu_{c_{l}^{(w)}}(c_{l}^{(w)})\mu_{u_{l}^{(w)}}(u_{l}^{(w)})} \\
   & = \frac{\mu_{c_l^{(w)}}(0)\mu_{u_{l}^{(w)}}(0)}{\Prob{u_l^{(w)}=1}\mu_{c_l^{(w)}}(0)\mu_{u_{l}^{(w)}}(1)+\mu_{c_l^{(w)}}(1)\mu_{u_{l}^{(w)}}(0)} \\*
   & = \frac{\rho_{c_l^{(w)}}\rho_{u_{l}^{(w)}}}{\Prob{u_l^{(w)}=1}\rho_{c_l^{(w)}}+\rho_{u_{l}^{(w)}}}.
\end{align*}
Taking the logarithm of both sides,
\begin{equation*}
    \ell_{F_{w,l}^{(\tx{temp.})}\rightarrow c_{l+1}^{(w)}}=\log\exp\lrp{\ell_{c_l^{(w)}}+\ell_{u_l^{(w)}}}- \log\lrb{\exp\lrp{\ell_{c_l^{(w)}}+\log \Prob{u_l^{(w)}=1}}+\exp\ell_{u_l^{(w)}}} .
\end{equation*}
Once again, temporal factors connected to three-state variables require extra terms in the message, yielding the equation
\begin{align}
    \ell_{F_{w,l}^{(\tx{temp.})}\rightarrow c_{l+1}^{(w)}}&=\log\exp\lrp{\ell_{c_l^{(w)}}+\ell_{u_l^{(w)}}}+\log \mu_{\pi_l^{(w)}}(1) \nonumber \\*
    &\quad{}-\log\left[\exp\lrp{\ell_{c_l^{(w)}}+\log \Prob{u_l^{(w)}=1} + \log\mu_{\pi_l^{(w)}}(0)} +  \mu_{\pi_l^{(w)}}(-1)\exp\ell_{u_l^{(w)}}\right] . \label{eq:msg-temp-to-cip1-three-state}
\end{align}

Finally, we derive the message to the unique node $u_l^{(w)}$.
\begin{align*}
  \rho_{F_{w,l}^{(\tx{temp.})}\rightarrow u_{l}^{(w)}}
  &=\frac{\sum_{c_{l+1}^{(w)},c_{l}^{(w)}}F_{w,l}^{(\tx{temp.})}(c_{l+1}^{(w)},c_{l}^{(w)},0)\mu_{c_{l+1}^{(w)}}(c_{l+1}^{(w)})\mu_{c_{l}^{(w)}}(c_{l}^{(w)})}{\sum_{c_{l+1}^{(w)},c_{l}^{(w)}}F_{w,l}^{(\tx{temp.})}(c_{l+1}^{(w)},c_{l}^{(w)},1)\mu_{c_{l+1}^{(w)}}(c_{l+1}^{(w)})\mu_{c_{l}^{(w)}}(c_{l}^{(w)})} \\
  &=\frac{\mu_{c_l^{(w)}}(0)\mu_{c_{l+1}^{(w)}}(0)+\mu_{c_l^{(w)}}(1)\mu_{c_{l+1}^{(w)}}(1)}{\Prob{u_l^{(w)}=1}\mu_{c_{l}^{(w)}}(0)\mu_{c_{l+1}^{(w)}}(1)} \\*
  & = \frac{\rho_{c_l^{(w)}}\rho_{c_{l+1}^{(w)}}+1}{\Prob{u_l^{(w)}=1}\rho_{c_l^{(w)}}}.
\end{align*}
Taking the logarithm,
\begin{equation*}
    \ell_{F_{w,l}^{(\tx{temp.})}\rightarrow u_{l}^{(w)}}=\log\lrb{\exp\lrp{\ell_{c_l^{(w)}}+\ell_{c_{l+1}^{(w)}}}+1}-\log \Prob{u_l^{(w)}=1}-\ell_{c_l^{(w)}}.
\end{equation*}
Adding in the terms for temporal factors connected to three-state variables, we obtain the log messages
\begin{align}
    \ell_{F_{w,l}^{(\tx{temp.})}\rightarrow u_{l}^{(w)}}&=\log\lrb{\exp\lrp{\ell_{c_l^{(w)}}+\ell_{c_{l+1}^{(w)}}+\log\mu_{\pi_l^{(w)}}(1)}+\mu_{\pi_l^{(w)}}(-1)}\nonumber \\*
    &\quad{}-\log \Prob{u_l^{(w)}=1}-\ell_{c_l^{(w)}} - \log\mu_{\pi_l^{(w)}}(0). \label{eq:msg-temp-to-ui-three-state}
\end{align}

Next, we compute the messages for the final rung boundary temporal factor, given by \eqref{eq:final-temp-order-factor}. We first consider the message to the final unique set variable.
\begin{align*}
    \rho_{F_{w,l_{\max}}^{(\tx{temp.})}(u_{l_{\max}}^{(w)},c_{l_{\max}}^{(w)})\rightarrow u_{l_{\max}}^{(w)}}
    &=\frac{\sum_{c_{l_{\max}}^{(w)}}F_{w,l_{\max}}^{(\tx{temp.})}(0,c_{l_{\max}}^{(w)})\mu_{c_{l_{\max}}^{(w)}}(c_{l_{\max}}^{(w)})}{\sum_{c_{l_{\max}}^{(w)}}F_{w,l_{\max}}^{(\tx{temp.})}(1,c_{l_{\max}}^{(w)})\mu_{c_{l_{\max}}^{(w)}}(c_{l_{\max}}^{(w)})} \\
    &=\frac{\mu_{c_{l_{\max}}^{(w)}}(1)}{\Prob{u_{l_{\max}}^{(w)}=1}\mu_{c_{l_{\max}}^{(w)}}(0)} \\*
    &=\frac{1}{\Prob{u_{l_{\max}}^{(w)}=1}\rho_{c_{l_{\max}}^{(w)}}}.
\end{align*}
Taking the logarithm of both sides, we arrive at
\begin{equation}
    \ell_{F_{w,l_{\max}}^{(\tx{temp.})}(u_{l_{\max}}^{(w)},c_{l_{\max}}^{(w)})\rightarrow u_{l_{\max}}^{(w)}}= -\log\exp\lrp{\ell_{c_{l_{\max}}^{(w)}}+\log\Prob{u_{l_{\max}}^{(w)}=1}}. \label{eq:app-msg-final-temp-to-u}
\end{equation}
When the boundary temporal factor is also connected to a three-state variable $\pi_{l_{\max}}^{(w)}$, the equations become
\begin{equation}
    \ell_{F_{w,l_{\max}}^{(\tx{temp.})}(u_{l_{\max}}^{(w)},c_{l_{\max}}^{(w)})\rightarrow u_{l_{\max}}^{(w)}}=\log\mu_{\pi_{l_{\max}}^{(w)}}(-1) -\log\exp\lrp{\ell_{c_{l_{\max}}^{(w)}}+\log\Prob{u_{l_{\max}}^{(w)}=1} + \log\mu_{\pi_{l_{\max}}^{(w)}}(0) }. \label{eq:app-msg-final-temp-to-u-three-state}
\end{equation}
Next, we consider the message to the set-containment variable.
\begin{align*}
    \rho_{F_{w,l_{\max}}^{(\tx{temp.})}(u_{l_{\max}}^{(w)},c_{l_{\max}}^{(w)})\rightarrow c_{l_{\max}}^{(w)}}
    &=\frac{\sum_{u_{l_{\max}}^{(w)}}F_{w,l_{\max}}^{(\tx{temp.})}(u_{l_{\max}}^{(w)},0)\mu_{u_{l_{\max}}^{(w)}}(u_{l_{\max}}^{(w)})}{\sum_{u_{l_{\max}}^{(w)}}F_{w,l_{\max}}^{(\tx{temp.})}(u_{l_{\max}}^{(w)},1)\mu_{u_{l_{\max}}^{(w)}}(u_{l_{\max}}^{(w)})} \\
    &=\frac{\Prob{u_{l_{\max}}^{(w)}=1}\mu_{u_{l_{\max}}^{(w)}}(1)}{\mu_{u_{l_{\max}}^{(w)}}(0)}\\*
    &=\frac{\Prob{u_{l_{\max}}^{(w)}=1}}{\rho_{u_{l_{\max}}^{(w)}}}.
\end{align*}
Taking the logarithm of both sides, we arrive at
\begin{equation}
    \ell_{F_{w,l_{\max}}^{(\tx{temp.})}(u_{l_{\max}}^{(w)},c_{l_{\max}}^{(w)})\rightarrow c_{l_{\max}}^{(w)}}=\log\Prob{u_{l_{\max}}^{(w)}=1}-\ell_{u_{l_{\max}}^{(w)}}. \label{eq:app-msg-final-temp-to-c}
\end{equation}
When the factor also connects to a three-state variable, the message becomes
\begin{equation}
    \ell_{F_{w,l_{\max}}^{(\tx{temp.})}(u_{l_{\max}}^{(w)},c_{l_{\max}}^{(w)})\rightarrow c_{l_{\max}}^{(w)}}=\log\Prob{u_{l_{\max}}^{(w)}=1} + \log\mu_{\pi_{l_{\max}}^{(w)}}(0) -\ell_{u_{l_{\max}}^{(w)}} - \log\mu_{\pi_{l_{\max}}^{(w)}}(-1). \label{eq:app-msg-final-temp-to-c-three-state}
\end{equation}
Finally, the temporal ordering factor also sends messages to the three-state variable when the two are connected. The three-state variables are not binary, and so we consider the vector of beliefs $(\mu_\pi(-1),\mu_\pi(0),\mu_\pi(1))$ and their updates, rather than the ratio. The messages are computed using the general formula of \citet{kschischang_factor_2001}.
\begin{equation*}
    \mu_{F_{w,l}^{(\tx{temp.})}\rightarrow \pi_l^{(w)}}(x)= \sum_{c_{l+1}^{(w)},c_l^{(w)},u_l^{(w)}}F_{w,l}^{(\tx{temp.})}(c_{l+1}^{(w)},c_l^{(w)},u_l^{(w)},\pi_l^{(w)}=x) \times\mu_{c_{l+1}^{(w)}}(c_{l+1}^{(w)}) \mu_{c_{l}^{(w)}}(c_{l}^{(w)}) \mu_{u_{l}^{(w)}}(u_{l}^{(w)}).
\end{equation*}
Since the value of the three-state variable is completely fixed by the set variables, the messages are simply the products of beliefs. The three messages for the three components of the vector are given by
\begin{equation}
    \mu_{F_{w,l}^{(\tx{temp.})}\rightarrow \pi_l^{(w)}}(x)= \begin{cases}
        \mu_{c_{l+1}^{(w)}}(1) \mu_{c_{l}^{(w)}}(1) \mu_{u_{l}^{(w)}}(0),& x=-1, \\
        \Prob{u_l^{(w)}=1}\mu_{c_{l+1}^{(w)}}(1) \mu_{c_{l}^{(w)}}(0) \mu_{u_{l}^{(w)}}(1),& x=0, \\
        \mu_{c_{l+1}^{(w)}}(0) \mu_{c_{l}^{(w)}}(0) \mu_{u_{l}^{(w)}}(0),& x=1.
    \end{cases}\label{eq:msg-temp-factor-to-three-state}
\end{equation}

\subsubsection{Conditional Error Factors}
\label{app:msg-cond-error}

We now consider the message-passing equations for conditional error probability factors. Without loss of generality, we consider a factor connecting an $e_j^{(w)}$ node to a $u_l^{(w)}$ node, as in \eqref{eq:cond-error-prob-factor}. We start with the message from factor to error mechanism.
\begin{align*}
        \rho_{F_{w,j}^{(\tx{cond.})}\lrp{e_j^{(w)},u_l^{(w)}}\rightarrow e_j^{(w)}}
        &=\frac{\sum_{u_l^{(w)}}F_{w,j}^{(\tx{cond.})}\lrp{0,u_l^{(w)}}\mu_{u_l^{(w)}}(u_l^{(w)})}{\sum_{u_l^{(w)}}F_{w,j}^{(\tx{cond.})}\lrp{1,u_l^{(w)}}\mu_{u_l^{(w)}}(u_l^{(w)})} \\
        &=\frac{\Prob{e_j^{(w)}=0\mid u_l^{(w)}=1}\mu_{u_l^{(w)}}(1)+\Prob{e_j^{(w)}=0\mid u_l^{(w)}=0}\mu_{u_l^{(w)}}(0)}{\Prob{e_j^{(w)}=1\mid u_l^{(w)}=1}\mu_{u_l^{(w)}}(1)+\Prob{e_j^{(w)}=1\mid u_l^{(w)}=0}\mu_{u_l^{(w)}}(0)} \\*
        &=\frac{\Prob{e_j^{(w)}=0\mid u_l^{(w)}=1}+\Prob{e_j^{(w)}=0\mid u_l^{(w)}=0}\rho_{u_l^{(w)}}}{\Prob{e_j^{(w)}=1\mid u_l^{(w)}=1}+\Prob{e_j^{(w)}=1\mid u_l^{(w)}=0}\rho_{u_l^{(w)}}} .
\end{align*}
Next, we derive the message from the factor to the unique set variable.
\begin{align*}
    \rho_{F_{w,j}^{(\tx{cond.})}\lrp{e_j^{(w)},u_l^{(w)}}\rightarrow u_l^{(w)}}
    &=\frac{\sum_{e_j^{(w)}}F_{w,j}^{(\tx{cond.})}\lrp{e_j^{(w)},0}\mu_{e_j^{(w)}}(e_j^{(w)})}{\sum_{e_j^{(w)}}F_{w,j}^{(\tx{cond.})}\lrp{e_j^{(w)},1}\mu_{e_j^{(w)}}(e_j^{(w)})} \\
    &=\frac{\Prob{e_j^{(w)}=0\mid u_l^{(w)}=0}\mu_{e_j^{(w)}}(0)+\Prob{e_j^{(w)}=1\mid u_l^{(w)}=0}\mu_{e_j^{(w)}}(1)}{\Prob{e_j^{(w)}=0\mid u_l^{(w)}=1}\mu_{e_j^{(w)}}(0)+\Prob{e_j^{(w)}=1\mid u_l^{(w)}=1}\mu_{e_j^{(w)}}(1)} \\*
    &=\frac{\Prob{e_j^{(w)}=0\mid u_l^{(w)}=0}\rho_{e_j^{(w)}}+\Prob{e_j^{(w)}=1\mid u_l^{(w)}=0}}{\Prob{e_j^{(w)}=0\mid u_l^{(w)}=1}\rho_{e_j^{(w)}}+\Prob{e_j^{(w)}=1\mid u_l^{(w)}=1}}.
\end{align*}
Taking the logarithm of both sides of these equations yields
\begin{align*}
    \ell_{F_{w,j}^{(\tx{cond.})}\lrp{e_j^{(w)},u_l^{(w)}}\rightarrow e_j^{(w)}}&=\log\lrb{ \Prob{e_j^{(w)}=0\mid u_l^{(w)}=1} + \exp\lrp{\log\Prob{e_j^{(w)}=0\mid u_l^{(w)}=0} + \ell_{u_l^{(w)}} } } \\*
    &\quad{}-\log\lrb{ \Prob{e_j^{(w)}=1\mid u_l^{(w)}=1} + \exp\lrp{\log\Prob{e_j^{(w)}=1\mid u_l^{(w)}=0}+\ell_{u_l^{(w)}}} },
\end{align*}
and
\begin{align*}
    \ell_{F_{w,j}^{(\tx{cond.})}\lrp{e_j^{(w)},u_l^{(w)}}\rightarrow u_l^{(w)}}&=\log\left[ \Prob{e_j^{(w)}=1\mid u_l^{(w)}=0} + \exp\lrp{\log\Prob{e_j^{(w)}=0\mid u_l^{(w)}=0} + \ell_{e_j^{(w)}} } \right] \\*
    &\quad{}-\log\left[ \Prob{e_j^{(w)}=1\mid u_l^{(w)}=1}  +\exp\lrp{\log\Prob{e_j^{(w)}=0\mid u_l^{(w)}=1}+\ell_{e_j^{(w)}}} \right].
\end{align*}

\subsubsection{Conditional Mutual Exclusion Factors}
\label{app:msg-cond-excl}

We now derive the message passing for the conditional mutual exclusion factors, given by \eqref{eq:cond-mutual-excl-factor}. The messages for the unconditional factor \eqref{eq:uncond-mutual-excl-factor} follow as limit-cases. Without loss of generality, we consider a unique set variable $u_l^{(w)}$ connected to a set $\Gamma$ of error mechanisms $e_{\lambda}^{(w)}$, with $\lambda\in\Gamma$.
We first begin with the messages to the error mechanisms
\begin{align*}
&\rho_{F_{w,l}^{(\tx{c.excl.})}\lrp{u_l^{(w)},\lrcb{e_{\lambda}^{(w)}}_{\lambda\in\Gamma}}\rightarrow e_m^{(w)}}\\*
&\quad=\frac{\sum_{u_l^{(w)},\lrcb{e_{\lambda}^{(w)}}_{\lambda\in\Gamma\setminus m}}F_{w,l}^{(\tx{c.excl.})}\lrp{u_l^{(w)},\lrcb{e_{\lambda}^{(w)}}_{\lambda\in\Gamma\setminus m},e_m^{(w)}=0}\mu_{u_l^{(w)}}(u_l^{(w)})\prod_{\lambda\in\Gamma\setminus m}\mu_{e_{\lambda}^{(w)}}(e_{\lambda}^{(w)})}{\sum_{u_l^{(w)},\lrcb{e_{\lambda}^{(w)}}_{\lambda\in\Gamma\setminus m}}F_{w,l}^{(\tx{c.excl.})}\lrp{u_l^{(w)},\lrcb{e_{\lambda}^{(w)}}_{\lambda\in\Gamma\setminus m},e_m^{(w)}=1}\mu_{u_l^{(w)}}(u_l^{(w)})\prod_{\lambda\in\Gamma\setminus m}\mu_{e_{\lambda}^{(w)}}(e_{\lambda}^{(w)})} \\
&\quad=\frac{\lrb{\genfrac{}{}{0pt}{1}{\textstyle\lrp{\mu_{u_l^{(w)}}(0)+\Prob{\emptyset_{w,l}}\mu_{u_l^{(w)}}(1)}\prod_{\lambda\in\Gamma\setminus m}\mu_{e_{\lambda}^{(w)}}(0)\quad\hfill}{\textstyle\hfill\quad{}+\mu_{u_l^{(w)}}(1)\sum_{\lambda\in\Gamma\setminus m}\Prob{e_{\lambda}^{(w)}=1\mid u_l^{(w)}=1}\mu_{e_{\lambda}^{(w)}}(1)\prod_{k\in\Gamma\setminus\lrcb{\lambda,m}}\mu_{e_k^{(w)}}(0)}}}{\Prob{e_m^{(w)}=1\mid u_l^{(w)}=1}\mu_{u_l^{(w)}}(1)\prod_{\lambda\in\Gamma\setminus m}\mu_{e_{\lambda}^{(w)}}(0)} \\
&\quad=\frac{\lrp{\rho_{u_l^{(w)}}+\Prob{\emptyset_{w,l}}}\prod_{\lambda\in\Gamma\setminus m}\rho_{e_{\lambda}^{(w)}}+\sum_{\lambda\in\Gamma\setminus m}\Prob{e_{\lambda}^{(w)}=1\mid u_l^{(w)}=1}\prod_{k\in\Gamma\setminus\lrcb{\lambda,m}}\rho_{e_k^{(w)}}}{\Prob{e_m^{(w)}=1\mid u_l^{(w)}=1}\prod_{\lambda\in\Gamma\setminus m}\rho_{e_{\lambda}^{(w)}}} \\*
&\quad=\frac{\displaystyle\rho_{u_l^{(w)}}+\Prob{\emptyset_{w,l}}+\sum_{\lambda\in \Gamma\setminus m}\frac{\Prob{e_{\lambda}^{(w)}=1\mid u_l^{(w)}=1}}{\rho_{e_{\lambda}^{(w)}}}}{\Prob{e_m^{(w)}=1\mid u_l^{(w)}=1}}.
\end{align*}
Taking the logarithm of both sides
\begin{align*}
    \ell_{F_{w,l}^{(\tx{c.excl.})}\lrp{u_l^{(w)},\lrcb{e_{\lambda}^{(w)}}_{\lambda\in\Gamma}}\rightarrow e_m^{(w)}} &=  \log\left[ \exp\ell_{u_l^{(w)}} + \Prob{\emptyset_{w,l}} + \sum_{\lambda\in\Gamma\setminus m} \exp\lrp{\log\Prob{e_\lambda^{(w)}=1\mid u_l^{(w)}=1}-\ell_{e_\lambda^{(w)}}}   \right] \\*
    &\quad{}- \log \Prob{e_m^{(w)}=1\mid u_l^{(w)}=1}.
\end{align*}
Next, we consider the messages to the unique set variable node
\begin{align*}
    &\rho_{F_{w,l}^{(\tx{c.excl.})}\lrp{u_l^{(w)},\lrcb{e_{\lambda}^{(w)}}_{\lambda\in\Gamma}}\rightarrow u_l^{(w)}}\\*
    &\quad=\frac{\sum_{\lrcb{e_{\lambda}^{(w)}}_{\lambda\in\Gamma}}F_{w,l}^{(\tx{c.excl.})}(u_l^{(w)}=0,\lrcb{e_{\lambda}^{(w)}}_{\lambda\in\Gamma})\prod_{\lambda\in\Gamma}\mu_{e_\lambda^{(w)}}(e_{\lambda}^{(w)})}{\sum_{\lrcb{e_{\lambda}^{(w)}}_{\lambda\in\Gamma}}F_{w,l}^{(\tx{c.excl.})}(u_l^{(w)}=1,\lrcb{e_{\lambda}^{(w)}}_{\lambda\in\Gamma})\prod_{\lambda\in\Gamma}\mu_{e_\lambda^{(w)}}(e_{\lambda}^{(w)})} \\
    &\quad=\frac{\prod_{\lambda\in\Gamma}\mu_{e_{\lambda}^{(w)}}(0)}{\Prob{\emptyset_{w,l}}\prod_{\lambda\in\Gamma}\mu_{e_{\lambda}^{(w)}}(0)+\sum_{k\in\Gamma}\Prob{e_k^{(w)}=1\mid u_l^{(w)}=1}\mu_{e_k^{(w)}}(1)\prod_{\lambda\in\Gamma\setminus k}\mu_{e_{\lambda}^{(w)}}(0)} \\
    &\quad=\frac{\prod_{\lambda\in\Gamma}\rho_{e_{\lambda}^{(w)}}}{\Prob{\emptyset_{w,l}}\prod_{\lambda\in\Gamma}\rho_{e_{\lambda}^{(w)}}+\sum_{k\in\Gamma}\Prob{e_k^{(w)}=1\mid u_l^{(w)}=1}\prod_{\lambda\in\Gamma\setminus k}\rho_{e_{\lambda}^{(w)}}} \\*
    &\quad=\frac{1}{\displaystyle\Prob{\emptyset_{w,l}}+\sum_{\lambda\in\Gamma}\frac{\Prob{e_{\lambda}^{(w)}=1\mid u_l^{(w)}=1}}{\rho_{e_{\lambda}^{(w)}}}}.
\end{align*}
Taking the logarithm of both sides gives
\begin{align*}
    \ell_{F_{w,l}^{(\tx{c.excl.})}\lrp{u_l^{(w)},\lrcb{e_{\lambda}^{(w)}}_{\lambda\in\Gamma}}\rightarrow u_l^{(w)}}=-\log\lrb{\Prob{\emptyset_{w,l}}+\sum_{\lambda\in\Gamma}\exp\lrp{\log\Prob{e_\lambda^{(w)}=1\mid u_l^{(w)}=1}-\ell_{e_\lambda^{(w)}}}}.
\end{align*}

\subsubsection{Unconditional Mutual Exclusion Factors}
\label{app:msg-uncond-excl}

We now consider the message-passing equations for an unconditional mutual exclusion factor connected to a set $\Gamma$ of error mechanisms as well as a many-state variable $\zeta^{(w)}$. The many state variable will have a state associated to each $\lambda\in\Gamma$. Generally, multiple error mechanisms, say $\lambda_1,\lambda_2\in\Gamma$, can be associated to the same state in a many state variable, in which case we simply set $\mu_{\zeta^{(w)}}(\lambda_1)=\mu_{\zeta^{(w)}}(\lambda_2)$ to generalize the message-passing equations considered below.
We first consider messages to an error mechanism.
\begin{align*}
    &\rho_{F_{w}^{(\tx{u.excl.})}\rightarrow e_m^{(w)}} \\*
    &\quad=\frac{\sum_{\zeta^{(w)},\lrcb{e_{\lambda}^{(w)}}_{\lambda\in\Gamma\setminus m}}F_{w}^{(\tx{u.excl.})}\lrp{\lrcb{e_{\lambda}^{(w)}}_{\lambda\in\Gamma\setminus m},e_m^{(w)}=0,\zeta^{(w)}}\mu_{\zeta^{(w)}}(\zeta^{(w)})\prod_{\lambda\in\Gamma\setminus m}\mu_{e_{\lambda}^{(w)}}(e_{\lambda}^{(w)})}{\sum_{\zeta^{(w)},\lrcb{e_{\lambda}^{(w)}}_{\lambda\in\Gamma\setminus m}}F_{w}^{(\tx{u.excl.})}\lrp{\lrcb{e_{\lambda}^{(w)}}_{\lambda\in\Gamma\setminus m},e_m^{(w)}=1,\zeta^{(w)}}\mu_{\zeta^{(w)}}(\zeta^{(w)})\prod_{\lambda\in\Gamma\setminus m}\mu_{e_{\lambda}^{(w)}}(e_{\lambda}^{(w)})} \\
    &\quad=\frac{\lrp{\prod_{\lambda\in\Gamma\setminus m}\mu_{e_\lambda^{(w)}}(0)}\lrb{\genfrac{}{}{0pt}{1}{\textstyle\sum_{\lambda\in\Gamma\setminus m} \mu_{\zeta^{(w)}}(\lambda) \lrp{ \Prob{e_{\lambda}^{(w)}=1\mid u_{\lambda}^{(w)}=1}\frac{\mu_{e_\lambda^{(w)}}(1)}{\mu_{e_\lambda^{(w)}}(0)} + \Prob{\emptyset\mid u_\lambda^{(w)}=1} }\quad\hfill}{\textstyle\hfill\quad{} + \mu_{\zeta^{(w)}}(m)\Prob{\emptyset\mid u_m^{(w)}=1} }}}{\lrp{\prod_{\lambda\in\Gamma\setminus m}\mu_{e_\lambda^{(w)}}(0)}\Prob{e_m^{(w)}=1\mid u_m^{(w)}=1} \mu_{\zeta^{(w)}}(m)} \\*
    &\quad=\frac{\sum_{\lambda\in\Gamma\setminus m} \mu_{\zeta^{(w)}}(\lambda) \lrp{ \Prob{e_{\lambda}^{(w)}=1\mid u_{\lambda}^{(w)}=1}\frac{1}{\rho_{e_\lambda^{(w)}}} + \Prob{\emptyset\mid u_\lambda^{(w)}=1} } + \mu_{\zeta^{(w)}}(m)\Prob{\emptyset\mid u_m^{(w)}=1} }{\Prob{e_m^{(w)}=1\mid u_m^{(w)}=1} \mu_{\zeta^{(w)}}(m)}.
\end{align*}
We can take the logarithm of both sides of the equation to obtain
\begin{align}
    \ell_{F_{w}^{(\tx{u.excl.})}\rightarrow e_m^{(w)}}&=
    \log\Biggl(\sum_{\lambda\in\Gamma\setminus m}\biggl[\exp\lrp{\log\mu_{\zeta^{(w)}}(\lambda)+\log\Prob{e_\lambda^{(w)}=1\mid u_\lambda^{(w)}=1}-\ell_{e_\lambda^{(w)}}} \nonumber \\*
    &\qquad\qquad\qquad\qquad{} + \exp\lrp{\log\mu_{\zeta^{(w)}}(\lambda) +\log\Prob{\emptyset\mid u_\lambda^{(w)}=1}}\biggr] \nonumber \\*
    &\qquad\qquad{} + \exp\lrp{ \log\mu_{\zeta^{(w)}}(m) + \log\Prob{\emptyset\mid u_m^{(w)}=1} } \Biggr) \nonumber\\*
    &\quad{}-\log\Prob{e_m^{(w)}=1\mid u_m^{(w)}=1} - \log\mu_{\zeta^{(w)}}(m). \label{eq:msg-uexcl-to-error-manystate}
\end{align}
Next, we consider the messages from the factor to the many-state variable.
\begin{align}
    \mu_{F_{w}^{(\tx{u.excl.})}\rightarrow \zeta^{(w)}}(x)&=\sum_{\lrcb{e_\lambda^{(w)}}_{\lambda\in\Gamma}}F_{w}^{(\tx{u.excl.})}\lrp{\lrcb{e_{\lambda}^{(w)}}_{\lambda\in\Gamma},\zeta^{(w)}=x} \prod_{\lambda\in\Gamma}\mu_{e_\lambda^{(w)}}(e_\lambda^{(w)}) \nonumber \\*
    &=\lrp{\prod_{\lambda\in\Gamma\setminus x}\mu_{e_\lambda^{(w)}}(0)}\lrb{ \Prob{e_x^{(w)}=1\mid u_x^{(w)}=1}\mu_{e_x^{(w)}}(1) + \Prob{\emptyset\mid u_x^{(w)}=1} \mu_{e_x^{(w)}}(0) }. \label{eq:msg-uexcl-to-many-state}
\end{align}

\subsubsection{Correlation Patch Factors}
\label{app:msg-patch}

We now derive the message-passing equations from the correlation patch factors to the three-state variables. Without loss of generality, we consider a factor $F_{w_1,w_2,l_1,l_2}^{(\tx{patch})}(\pi_{l_1}^{(w_1)},\pi_{l_2}^{(w_2)})$. The three-state variables are not binary, so we work with the belief vector $\lrp{\mu_{\pi}(-1),\mu_{\pi}(0),\mu_\pi(1)}$ instead of the ratio. The messages can be computed using the equations of \citet{kschischang_factor_2001}
\begin{align*}
    &\mu_{F_{w_1,w_2,l_1,l_2}^{(\tx{patch})}\rightarrow \pi_{l_1}^{(w_1)}}(x)= \sum_{\pi_{l_2}^{(w_2)}}F_{w_1,w_2,l_1,l_2}^{(\tx{patch})}(\pi_{l_1}^{(w_1)}=x,\pi_{l_2}^{(w_2)})\mu_{\pi_{l_2}^{(w_2)}}(\pi_{l_2}^{(w_2)}).
\end{align*}
The messages are therefore given by the simple matrix multiplication, where the matrix is built from \Cref{tab:correlation-patch-correction}
\begin{align}\label{eq:msg-corr-patch-factor}
    \begin{pmatrix}
        \mu_{F_{w_1,w_2,l_1,l_2}^{(\tx{patch})}(\pi_{l_1}^{(w_1)},\pi_{l_2}^{(w_2)})\rightarrow \pi_{l_1}^{(w_1)}}(-1) \\
        \mu_{F_{w_1,w_2,l_1,l_2}^{(\tx{patch})}(\pi_{l_1}^{(w_1)},\pi_{l_2}^{(w_2)})\rightarrow \pi_{l_1}^{(w_1)}}(0) \\
        \mu_{F_{w_1,w_2,l_1,l_2}^{(\tx{patch})}(\pi_{l_1}^{(w_1)},\pi_{l_2}^{(w_2)})\rightarrow \pi_{l_1}^{(w_1)}}(1)
    \end{pmatrix} = \begin{pmatrix}
          1 &  p_2^{-1}\lrp{p_2+(1-p_2)p_3}  & 1-p_3 \\
          p_1^{-1}\lrp{p_1+p_3(1-p_1)} & p_2^{-1}p_1^{-1}\lrp{p_2p_1+(1-p_2p_1)p_3} & 1-p_3 \\
         1-p_3 & 1-p_3 & 1-p_3
    \end{pmatrix}\begin{pmatrix}
        \mu_{\pi_{l_2}^{(w_2)}}(-1)  \\ \mu_{\pi_{l_2}^{(w_2)}}(0) \\ \mu_{\pi_{l_2}^{(w_2)}}(1)
    \end{pmatrix}.
\end{align}
Here, $p_1$, $p_2$ and $p_3$ are as defined in \Cref{tab:correlation-patch-probs}.
In practice, these probabilities depend on both the location and the atoms lost, and so have dependence on $w_1,w_2,l_1,l_2$. Each component of the message is a linear combination of the beliefs of the other three-state variable, weighted by the entries of the correlation patch factor.

\subsubsection{Many-to-three Factors}
\label{app:msg-many-to-three}

For the many-to-three factors, the messages to one variable are simply sums of the beliefs of the other.
\begin{equation}
    \mu_{F_{w,l}^{(\tx{many}\rightarrow 3)}\rightarrow \pi_l^{(w)}}(x)
    =\sum_{\zeta^{(w)}} F_{w,l}^{(\tx{many}\rightarrow 3)}(\zeta^{(w)},\pi_l^{(w)}=x)\mu_{\zeta^{(w)}}(\zeta^{(w)})
    =\begin{cases}
        \sum_{j\leq l-1}\mu_{\zeta^{(w)}}(j),& x=-1,\\
        \mu_{\zeta^{(w)}}(l),& x=0,\\
        \sum_{j\geq l+1}\mu_{\zeta^{(w)}}(j),& x=1.
    \end{cases}\label{eq:msg-many-three-to-pi}
\end{equation}
Likewise,
\begin{equation}
    \mu_{F_{w,l}^{(\tx{many}\rightarrow 3)}\rightarrow \zeta^{(w)}}(x)
    =\sum_{\pi_l^{(w)}} F_{w,l}^{(\tx{many}\rightarrow 3)}(\zeta^{(w)}=x,\pi_l^{(w)})\mu_{\pi_l^{(w)}}(\pi_l^{(w)})
    =\begin{cases}
        \mu_{\pi_l^{(w)}}(-1),& \zeta^{(w)}\leq l-1, \\
        \mu_{\pi_l^{(w)}}(0),& \zeta^{(w)}=l, \\
        \mu_{\pi_l^{(w)}}(1),& \zeta^{(w)}\geq l+1, \\
        0,& \text{otherwise.}
    \end{cases}\label{eq:msg-many-three-to-zeta}
\end{equation}
\end{widetext}

\section{Compatibility of the Loss-aware Factor Graph with Related BP Methods}\label{app:bp-variants}

\Cref{sec:mechanisms-scheduling} groups the methods that increase BP performance into two classes and describes the mechanisms of the first class that our BP ensemble uses. Here we go through related methods that it does not use.

Besides DMem-BP, common mechanisms that perturb the messages include normalized and offset min-sum~\citep{huang_single-scan_2006,chen_reduced-complexity_2005,panteleev_degenerate_2021}, in which the min-sum messages are scaled by a constant factor and shifted by a constant offset. During the tuning of the BP ensemble of BLT, we did not see substantial enough gains from normalized messages to justify their inclusion. There exist a wide variety of other prior perturbation methods, such as random perturbations~\citep{poulin_iterative_2008} and PriorTilt~\citep{ye_priortilt_2026}, among others. All such mechanisms are compatible with the loss-aware factor graph, because they can act on the messages between the check factors and the error mechanisms while the ladders keep exact sum-product inference.

Other ensembles of BP runs include parallel BP~\citep{wang_fully_2026}, which runs instances with perturbed syndromes in parallel, and the Beam search decoder~\citep{ye_beam_2025}, in which BP legs branch out with different masks. In principle, masked BP of the Beam search decoder and the syndrome flips of parallel BP are also compatible with the loss-aware factor graph, although these avenues were not explored in this work.

The second class of methods consists of techniques that modify the factor graph. These are generally not out of the box compatible with the loss-aware factor graph, as the modifications may destroy the ladder structure. One example of this is the BP plus ordered Tanner forest decoder~\citep{iolius_almost-linear_2026}. This decoder simplifies the decoding graph by constructing spanning trees over the Tanner graph, and decoding the trees. Since the loss-aware factor graph is no longer a Tanner graph, this method is not directly applicable. Other graph transformations are automorphism ensemble decoding~\citep{koutsioumpas_automorphism_2025} and the GARI transform~\citep{maan_decoding_2026}. Automorphism ensemble decoding transforms the check matrix with its automorphisms, and the GARI transform exploits the repeating patterns that correlated $Y$ errors create. Neither applies directly to the loss-aware factor graph, for the same reason. However, one could apply these two methods to the subgraph spanned by the check factors and error mechanisms, while leaving the ladder as is. We do not include such transformations in BLT, and leave their exploration for future work.

\section{Comparison of Factor Graphs on a Gross-code Memory}\label{app:bp-comparison-bb}

In this section, we present the numerical results for the various configurations of the BP comparison experiment described in \Cref{sec:bp-comparison-main}.

\begin{figure*}
    \centering
    \includegraphics{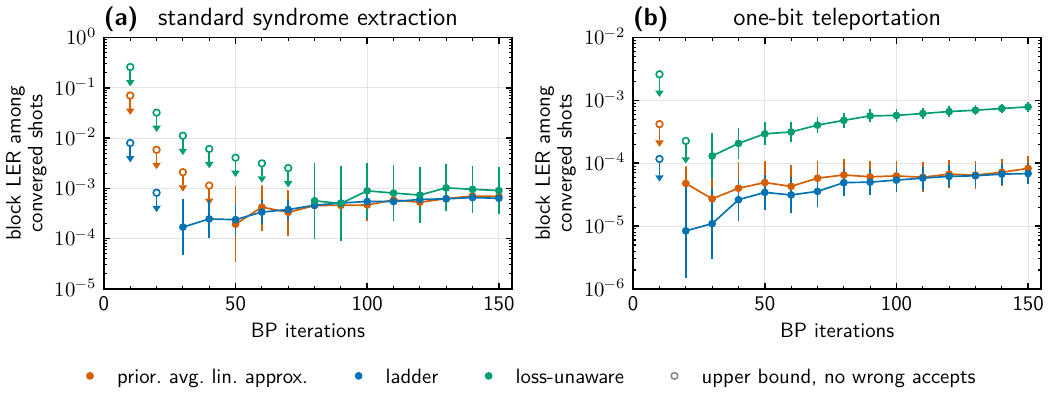}
    \caption{Numerical study of plain BP decoding with the loss-unaware DEM, the prior-averaged DEM, and the loss-aware factor graph. Data are from a 12-round memory circuit of the gross code. We consider a total noise rate of 0.4\%, with the channels assigned per our noise model. (a) Logical error rate among converged shots, (wrong BP accepts)/(total converged), as a function of BP iterations. (b) Logical error rate among converged shots for the teleportation circuit.}
    \label{fig:bp-comparison-ler-dep0.002}
\end{figure*}

For the configuration of \Cref{fig:bp-comparison-converged-dep0.002} ($p=0.4\%$, 24 colored sub-layers), \Cref{fig:bp-comparison-ler-dep0.002} shows the logical error rate among converged shots against the number of iterations. We see that in the teleportation circuit, the error rates of the prior-averaged DEM and the loss-aware factor graph are within error bars of each other, and so cannot be statistically separated. The loss-unaware decoder, however, has notably poorer performance. For the standard syndrome extraction circuit, all three LERs are within error bars, although the convergence difference is much starker.
This behavior of the logical error rate is also to be expected. For memory experiments such as these circuits, the error mechanisms of the prior-averaged DEM and the loss-aware factor graph are the same. The ladder only replaces the independent priors with a more accurate correlation structure. That means that the models are equally expressive, and converge to solutions in the same space of error mechanisms. The loss-unaware decoder, however, does not share the same error mechanisms. It contains only the error mechanisms of the Pauli portion of the detector error model, and therefore cannot model the loss error mechanisms. It is forced to approximate them with combinations of Pauli errors.

\begin{figure*}
    \centering
    \includegraphics{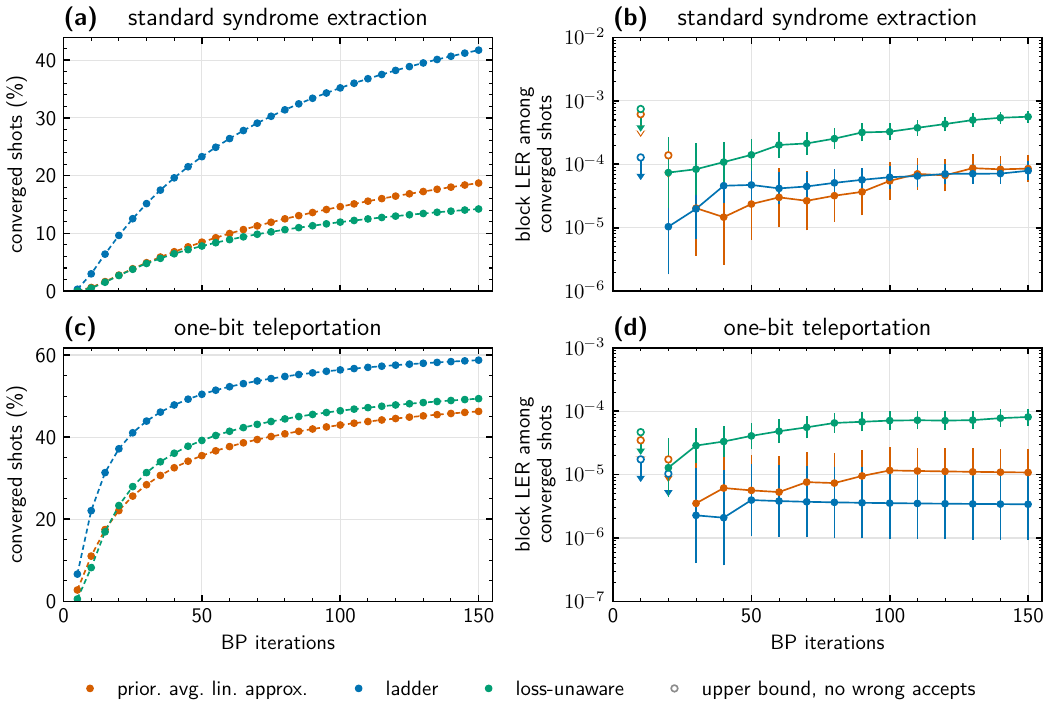}
    \caption{Numerical study of plain BP decoding with the loss-unaware DEM, the prior-averaged DEM, and the loss-aware factor graph. We consider a total noise rate of 0.25\%, with the channels assigned per our noise model. (a) Convergence rate with standard syndrome extraction as a function of BP iterations. (b) Logical error rate among converged shots, (wrong BP accepts)/(total converged), as a function of iterations. (c) Convergence rate for syndrome extraction with a teleportation round every 4 rounds. (d) Logical error rate among converged shots for the teleportation circuit.}
    \label{fig:bp-comparison-grid-dep0.00125}
\end{figure*}

\begin{figure*}
    \centering
    \includegraphics{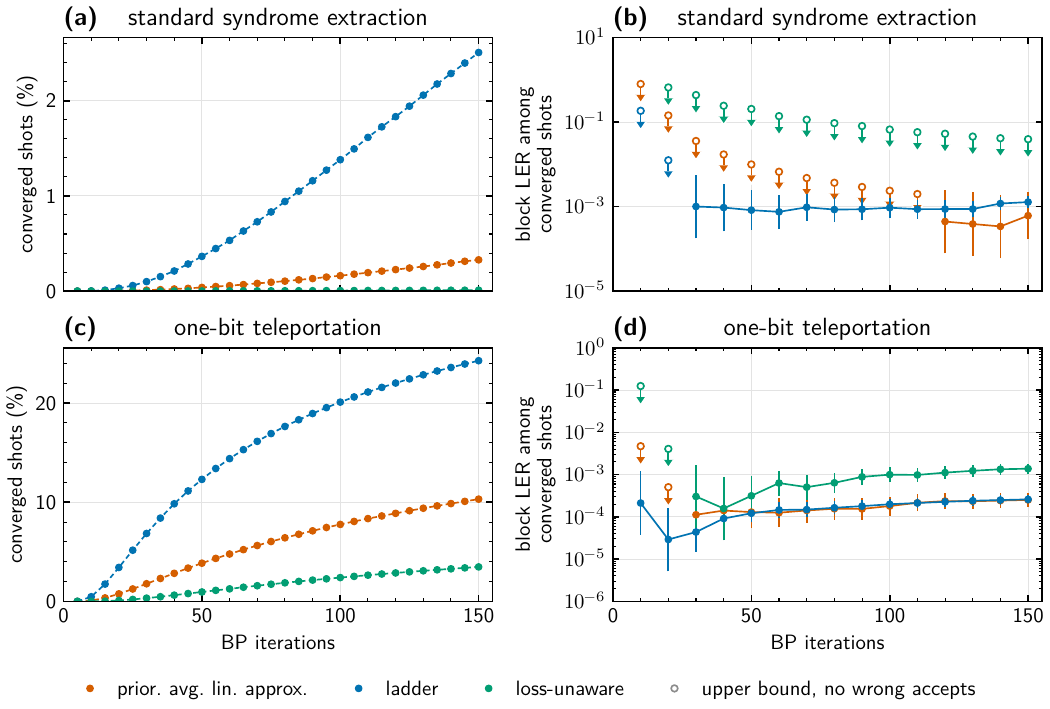}
    \caption{Plain BP comparison for a total noise rate of 0.5\%. (a) Convergence rate with standard syndrome extraction. (b) Logical error rate among converged shots. (c) Convergence rate for syndrome extraction with a teleportation round every 4 rounds. (d) Logical error rate among converged shots for the teleportation circuit.}
    \label{fig:bp-comparison-grid-dep0.0025}
\end{figure*}

Raising the physical error rate widens the differences in convergence and logical error rate, and lowering it narrows them, because atom loss then matters more or less. On the remaining configurations, the overall trends still hold. The logical error rates of the prior-averaged DEM and the loss-aware factor graph remain statistically indistinguishable, and the convergence always increases by using the ladder. The plots for the 0.25\% and 0.5\% error rates are presented in \Cref{fig:bp-comparison-grid-dep0.00125,fig:bp-comparison-grid-dep0.0025} respectively.

\begin{figure*}
    \centering
    \includegraphics{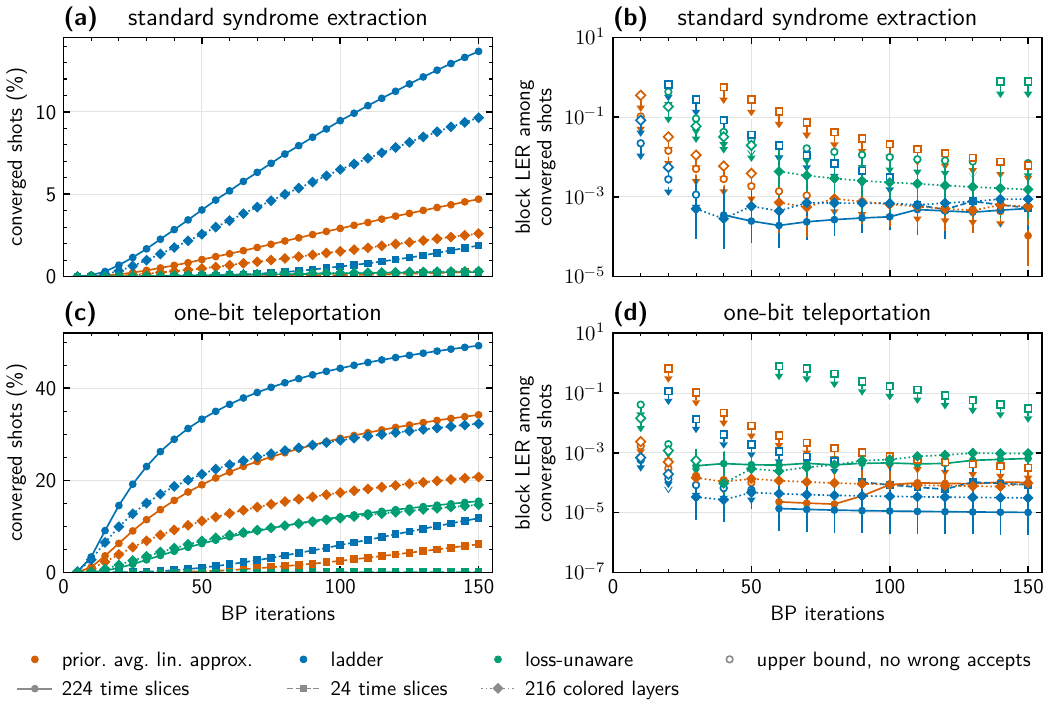}
    \caption{Comparison of plain BP decoding with different layering techniques. We consider a total noise rate of 0.4\% with the channels assigned per our noise model. We consider three layerings, 224 sub-layers ordered by time, 24 sub-layers ordered by time, and 216 sub-layers from a greedy coloring. (a) Convergence rate with standard syndrome extraction. (b) Logical error rate among converged shots. (c) Convergence rate for syndrome extraction with a teleportation round every 4 rounds. (d) Logical error rate among converged shots for the teleportation circuit.}
    \label{fig:bp-comparison-grid-layers-dep0.002}
\end{figure*}

\begin{figure*}
    \centering
    \includegraphics{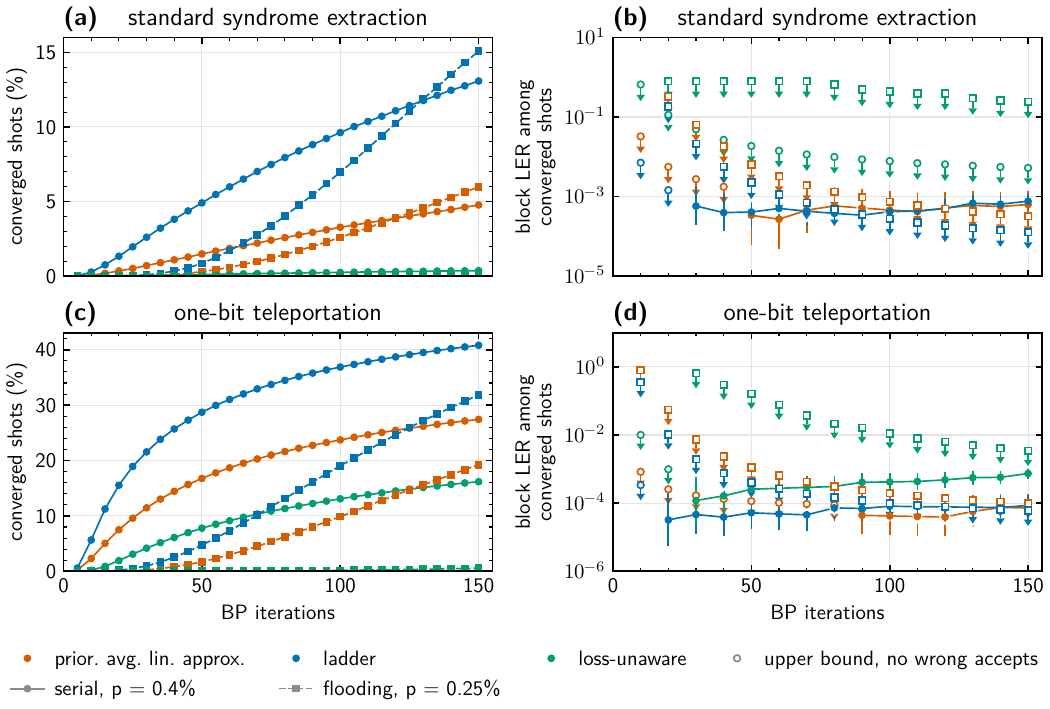}
    \caption{Comparison of plain BP decoding with serial and flooding schedules. We consider noise rates of 0.4\% and 0.25\% for serial and flooded respectively. (a) Convergence rate with standard syndrome extraction. (b) Logical error rate among converged shots. (c) Convergence rate for syndrome extraction with a teleportation round every 4 rounds. (d) Logical error rate among converged shots for the teleportation circuit.}
    \label{fig:bp-comparison-grid-serial-flooding}
\end{figure*}

Different layerings are also considered. For the layering comparison plots, only $200{,}000$ shots were decoded, $100{,}000$ in each basis. In \Cref{fig:bp-comparison-grid-layers-dep0.002}, three layer configurations are considered at the 0.4\% noise point: 216 sub-layers from a greedy coloring, 24 sub-layers assigned in increasing time slices, and 224 sub-layers assigned in increasing time slices. For all these configurations, the general trend holds. We see that the ladder has a clear convergence advantage. For the logical error rate, the loss-aware factor graph and the prior-averaged DEM remain statistically indistinguishable, while the loss-unaware decoder is occasionally worse.
\Cref{fig:bp-comparison-grid-serial-flooding} presents a comparison of the factor graphs for serial and flooded BP. The serial BP is studied at the 0.4\% noise point. For the flooding schedule, we decode at the 0.25\% noise point due to poor decoder performance at higher physical error rates. Once again, the trend still holds for both schedules.

\begin{figure}
    \centering
    \includegraphics{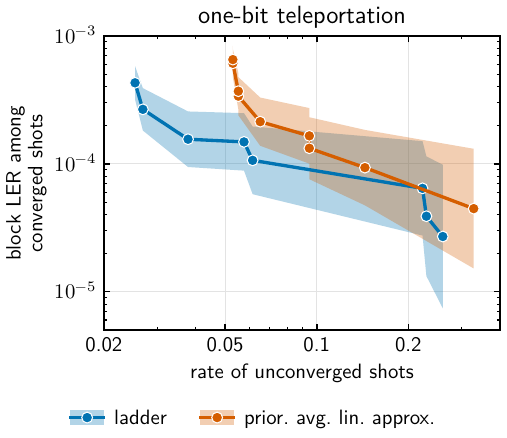}
    \caption{LER as a function of convergence rate for tuned relay variants on 12 rounds of one-bit teleportation syndrome extraction of the gross code. Teleportation is performed every four rounds. The noise rate in the circuit is 0.4\%. Each point was the highest converging relay configuration with LER error bars within a given LER threshold.}
    \label{fig:bp-comparison-relay-teleportation}
\end{figure}

Finally, \Cref{fig:bp-comparison-relay-teleportation} shows the teleportation circuit results, \Cref{tab:relay-comparison-parameters} the swept parameters, and \Cref{tab:relay-comparison-standard,tab:relay-comparison-onebit} the exact values of the relay comparison study.

\begin{table}
\centering
\caption{Convergence rates in percent (and logical error rates among converged shots in parentheses) for the prior-averaged DEM and the loss-aware factor graph at various LER thresholds for 12 rounds of standard syndrome extraction of the gross code. Each cell displays the convergence rate (and LER) for the best configuration found from sweeping decoder parameters. }\label{tab:relay-comparison-standard}
\begin{tabular}{lcc}
\toprule
LER Threshold & Prior-averaged & Loss-aware \\
\midrule
$\le 8\times10^{-4}$ & \begin{tabular}{@{}c@{}}\rule{0pt}{3ex}$19.56^{+0.25}_{-0.24}$ \\ $(3.1^{+3.6}_{-1.7}\times10^{-4})$\rule[-1.5ex]{0pt}{0pt}\end{tabular} & -- \\
$\le 1\times10^{-3}$ & \begin{tabular}{@{}c@{}}\rule{0pt}{3ex}$25.52^{+0.27}_{-0.27}$ \\ $(5.9^{+3.8}_{-2.3}\times10^{-4})$\rule[-1.5ex]{0pt}{0pt}\end{tabular} & \begin{tabular}{@{}c@{}}\rule{0pt}{3ex}$42.38^{+0.31}_{-0.31}$ \\ $(6.6^{+2.9}_{-2.0}\times10^{-4})$\rule[-1.5ex]{0pt}{0pt}\end{tabular} \\
$\le 1.25\times10^{-3}$ & \begin{tabular}{@{}c@{}}\rule{0pt}{3ex}$36.25^{+0.30}_{-0.30}$ \\ $(8.0^{+3.5}_{-2.4}\times10^{-4})$\rule[-1.5ex]{0pt}{0pt}\end{tabular} & \begin{tabular}{@{}c@{}}\rule{0pt}{3ex}$52.92^{+0.31}_{-0.31}$ \\ $(8.9^{+2.9}_{-2.2}\times10^{-4})$\rule[-1.5ex]{0pt}{0pt}\end{tabular} \\
$\le 1.6\times10^{-3}$ & \begin{tabular}{@{}c@{}}\rule{0pt}{3ex}$37.92^{+0.30}_{-0.30}$ \\ $(1.1^{+0.4}_{-0.3}\times10^{-3})$\rule[-1.5ex]{0pt}{0pt}\end{tabular} & \begin{tabular}{@{}c@{}}\rule{0pt}{3ex}$53.83^{+0.31}_{-0.31}$ \\ $(9.8^{+3.0}_{-2.3}\times10^{-4})$\rule[-1.5ex]{0pt}{0pt}\end{tabular} \\
$\le 2\times10^{-3}$ & \begin{tabular}{@{}c@{}}\rule{0pt}{3ex}$37.92^{+0.30}_{-0.30}$ \\ $(1.1^{+0.4}_{-0.3}\times10^{-3})$\rule[-1.5ex]{0pt}{0pt}\end{tabular} & \begin{tabular}{@{}c@{}}\rule{0pt}{3ex}$59.07^{+0.30}_{-0.31}$ \\ $(1.5^{+0.4}_{-0.3}\times10^{-3})$\rule[-1.5ex]{0pt}{0pt}\end{tabular} \\
$\le 2.5\times10^{-3}$ & \begin{tabular}{@{}c@{}}\rule{0pt}{3ex}$50.29^{+0.31}_{-0.31}$ \\ $(2.0^{+0.4}_{-0.4}\times10^{-3})$\rule[-1.5ex]{0pt}{0pt}\end{tabular} & \begin{tabular}{@{}c@{}}\rule{0pt}{3ex}$69.29^{+0.29}_{-0.29}$ \\ $(2.0^{+0.4}_{-0.3}\times10^{-3})$\rule[-1.5ex]{0pt}{0pt}\end{tabular} \\
$\le 3.15\times10^{-3}$ & \begin{tabular}{@{}c@{}}\rule{0pt}{3ex}$50.50^{+0.31}_{-0.31}$ \\ $(2.4^{+0.5}_{-0.4}\times10^{-3})$\rule[-1.5ex]{0pt}{0pt}\end{tabular} & \begin{tabular}{@{}c@{}}\rule{0pt}{3ex}$69.48^{+0.28}_{-0.29}$ \\ $(2.2^{+0.4}_{-0.3}\times10^{-3})$\rule[-1.5ex]{0pt}{0pt}\end{tabular} \\
$\le 4\times10^{-3}$ & \begin{tabular}{@{}c@{}}\rule{0pt}{3ex}$55.43^{+0.31}_{-0.31}$ \\ $(3.0^{+0.5}_{-0.4}\times10^{-3})$\rule[-1.5ex]{0pt}{0pt}\end{tabular} & \begin{tabular}{@{}c@{}}\rule{0pt}{3ex}$73.13^{+0.27}_{-0.28}$ \\ $(3.0^{+0.4}_{-0.4}\times10^{-3})$\rule[-1.5ex]{0pt}{0pt}\end{tabular} \\
$\le 5\times10^{-3}$ & \begin{tabular}{@{}c@{}}\rule{0pt}{3ex}$55.48^{+0.31}_{-0.31}$ \\ $(4.2^{+0.6}_{-0.5}\times10^{-3})$\rule[-1.5ex]{0pt}{0pt}\end{tabular} & \begin{tabular}{@{}c@{}}\rule{0pt}{3ex}$73.13^{+0.27}_{-0.28}$ \\ $(3.0^{+0.4}_{-0.4}\times10^{-3})$\rule[-1.5ex]{0pt}{0pt}\end{tabular} \\
$\le 6.3\times10^{-3}$ & \begin{tabular}{@{}c@{}}\rule{0pt}{3ex}$60.71^{+0.30}_{-0.30}$ \\ $(5.2^{+0.6}_{-0.5}\times10^{-3})$\rule[-1.5ex]{0pt}{0pt}\end{tabular} & \begin{tabular}{@{}c@{}}\rule{0pt}{3ex}$77.72^{+0.26}_{-0.26}$ \\ $(5.7^{+0.6}_{-0.5}\times10^{-3})$\rule[-1.5ex]{0pt}{0pt}\end{tabular} \\ \bottomrule
\end{tabular}
\end{table}

\begin{table}
\centering
\caption{Convergence rates in percent (and logical error rates among converged shots in parentheses) of the prior-averaged DEM and the loss-aware factor graph at various LER thresholds for 12 rounds of teleportation syndrome extraction of the gross code, with one-bit teleportation every four rounds. Each cell displays the convergence rate (and LER) for the best configuration found from sweeping decoder parameters. }\label{tab:relay-comparison-onebit}
\begin{tabular}{lcc}
\toprule
LER Threshold & Prior-averaged & Loss-aware \\
\midrule
$\le 1\times10^{-4}$ & -- & \begin{tabular}{@{}c@{}}\rule{0pt}{3ex}$74.05^{+0.27}_{-0.27}$ \\ $(2.7^{+7.1}_{-2.0}\times10^{-5})$\rule[-1.5ex]{0pt}{0pt}\end{tabular} \\
$\le 1.25\times10^{-4}$ & -- & \begin{tabular}{@{}c@{}}\rule{0pt}{3ex}$77.08^{+0.26}_{-0.26}$ \\ $(3.9^{+7.6}_{-2.6}\times10^{-5})$\rule[-1.5ex]{0pt}{0pt}\end{tabular} \\
$\le 1.6\times10^{-4}$ & \begin{tabular}{@{}c@{}}\rule{0pt}{3ex}$67.21^{+0.29}_{-0.29}$ \\ $(4.5^{+8.7}_{-2.9}\times10^{-5})$\rule[-1.5ex]{0pt}{0pt}\end{tabular} & \begin{tabular}{@{}c@{}}\rule{0pt}{3ex}$77.74^{+0.26}_{-0.26}$ \\ $(6.4^{+8.6}_{-3.7}\times10^{-5})$\rule[-1.5ex]{0pt}{0pt}\end{tabular} \\
$\le 2\times10^{-4}$ & \begin{tabular}{@{}c@{}}\rule{0pt}{3ex}$85.60^{+0.22}_{-0.22}$ \\ $(9.3^{+9.1}_{-4.6}\times10^{-5})$\rule[-1.5ex]{0pt}{0pt}\end{tabular} & \begin{tabular}{@{}c@{}}\rule{0pt}{3ex}$93.84^{+0.15}_{-0.15}$ \\ $(1.1^{+0.9}_{-0.5}\times10^{-4})$\rule[-1.5ex]{0pt}{0pt}\end{tabular} \\
$\le 2.5\times10^{-4}$ & \begin{tabular}{@{}c@{}}\rule{0pt}{3ex}$90.54^{+0.18}_{-0.18}$ \\ $(1.3^{+1.0}_{-0.6}\times10^{-4})$\rule[-1.5ex]{0pt}{0pt}\end{tabular} & \begin{tabular}{@{}c@{}}\rule{0pt}{3ex}$94.23^{+0.14}_{-0.15}$ \\ $(1.5^{+1.0}_{-0.6}\times10^{-4})$\rule[-1.5ex]{0pt}{0pt}\end{tabular} \\
$\le 3.15\times10^{-4}$ & \begin{tabular}{@{}c@{}}\rule{0pt}{3ex}$90.54^{+0.18}_{-0.18}$ \\ $(1.7^{+1.1}_{-0.7}\times10^{-4})$\rule[-1.5ex]{0pt}{0pt}\end{tabular} & \begin{tabular}{@{}c@{}}\rule{0pt}{3ex}$96.22^{+0.12}_{-0.12}$ \\ $(1.6^{+1.0}_{-0.6}\times10^{-4})$\rule[-1.5ex]{0pt}{0pt}\end{tabular} \\
$\le 4\times10^{-4}$ & \begin{tabular}{@{}c@{}}\rule{0pt}{3ex}$93.48^{+0.15}_{-0.15}$ \\ $(2.1^{+1.2}_{-0.8}\times10^{-4})$\rule[-1.5ex]{0pt}{0pt}\end{tabular} & \begin{tabular}{@{}c@{}}\rule{0pt}{3ex}$97.31^{+0.10}_{-0.10}$ \\ $(2.7^{+1.2}_{-0.8}\times10^{-4})$\rule[-1.5ex]{0pt}{0pt}\end{tabular} \\
$\le 5\times10^{-4}$ & \begin{tabular}{@{}c@{}}\rule{0pt}{3ex}$94.47^{+0.14}_{-0.14}$ \\ $(3.4^{+1.4}_{-1.0}\times10^{-4})$\rule[-1.5ex]{0pt}{0pt}\end{tabular} & \begin{tabular}{@{}c@{}}\rule{0pt}{3ex}$97.31^{+0.10}_{-0.10}$ \\ $(2.7^{+1.2}_{-0.8}\times10^{-4})$\rule[-1.5ex]{0pt}{0pt}\end{tabular} \\
$\le 6.3\times10^{-4}$ & \begin{tabular}{@{}c@{}}\rule{0pt}{3ex}$94.47^{+0.14}_{-0.14}$ \\ $(3.7^{+1.4}_{-1.0}\times10^{-4})$\rule[-1.5ex]{0pt}{0pt}\end{tabular} & \begin{tabular}{@{}c@{}}\rule{0pt}{3ex}$97.47^{+0.10}_{-0.10}$ \\ $(4.3^{+1.5}_{-1.1}\times10^{-4})$\rule[-1.5ex]{0pt}{0pt}\end{tabular} \\
$\le 8\times10^{-4}$ & \begin{tabular}{@{}c@{}}\rule{0pt}{3ex}$94.70^{+0.14}_{-0.14}$ \\ $(6.1^{+1.8}_{-1.4}\times10^{-4})$\rule[-1.5ex]{0pt}{0pt}\end{tabular} & \begin{tabular}{@{}c@{}}\rule{0pt}{3ex}$97.47^{+0.10}_{-0.10}$ \\ $(4.3^{+1.5}_{-1.1}\times10^{-4})$\rule[-1.5ex]{0pt}{0pt}\end{tabular} \\
$\le 1\times10^{-3}$ & \begin{tabular}{@{}c@{}}\rule{0pt}{3ex}$94.70^{+0.14}_{-0.14}$ \\ $(6.5^{+1.8}_{-1.4}\times10^{-4})$\rule[-1.5ex]{0pt}{0pt}\end{tabular} & \begin{tabular}{@{}c@{}}\rule{0pt}{3ex}$97.47^{+0.10}_{-0.10}$ \\ $(4.3^{+1.5}_{-1.1}\times10^{-4})$\rule[-1.5ex]{0pt}{0pt}\end{tabular} \\ \bottomrule
\end{tabular}
\end{table}

\begin{table}
\centering
\caption{Parameters considered in the relay configuration sweep for comparing the prior-averaged DEM and the loss-aware factor graph. We computed the LER for every combination of the listed values. }\label{tab:relay-comparison-parameters}
\begin{tabular}{cc}
\toprule
Parameter & Values \\
\midrule
First-leg memory strength & 0 \\
Later-leg memory strengths & $\lrb{-0.24,0.66},\ \lrb{-0.15,0.65}$ \\
First leg iters. & 20, 40, 80 \\
Other leg iters. & 10, 20 \\
Solutions before stopping & 1, 3 \\
Total iter. budget & 100, 200, 300 \\
\bottomrule
\end{tabular}
\end{table}

\clearpage 
\section{Training and Implementation Details of the Machine Learning Decoder}
\label{app:ml-training}
This appendix gives the details of the ML decoder of \Cref{sec:mld}. We train four decoders, a full-shot and a window body decoder for each of the $Z$ and the $X$ memories, as well as the two boundary decoders of \Cref{sec:ml-generalization}. Each decoder is trained independently from a random initialization, and all of them share the hyperparameters of \Cref{tab:ml-training-hparams}. We describe, in order, the distribution of physical error rates in the training data (\Cref{app:training-distributions}), the training data and its samplers (\Cref{app:ml-data}), the greedy kernel search of the window targets (\Cref{app:kernel-search}), the model configurations (\Cref{app:ml-models}), and the optimization (\Cref{app:ml-optimization}).

\subsection{Training Distributions}
\label{app:training-distributions}
Changing the physical error rate leaves the DEM's check matrix $H$ fixed but shifts the prior over the error mechanisms $\mathbf{e}$. Under a lossless uniform noise model, every mechanism has $p_i\propto p$, so for $p_i\ll 1$ the probability of an error $\mathbf{e}$ scales as $p^{\vert\mathbf{e}\vert}$. The ratio of the posterior probabilities of two logical cosets consistent with $\mathbf{d}$ scales as $p^{w_1-w_2}$, where $w_1$ and $w_2$ are the lowest error weights in the two cosets. As $p\to 0$, the most likely coset is the one that contains an error of the lowest weight, $w(\mathbf{d})=\min\{\vert\mathbf{e}\vert:H\mathbf{e}=\mathbf{d}\}$, and a tie between cosets is broken by prefactors that do not depend on $p$. The optimal decoder, which returns the most likely coset, is thus independent of the overall scale of the physical error rate in the low-error regime. A single model trained to optimality at a higher physical error rate within this regime should therefore generalize \emph{zero-shot} to lower rates. Following \citet{peters2025importance}, we call training at a higher physical error rate \emph{turning the knob}. They analyze it as importance sampling with a trade-off between class imbalance and label noise. Neural decoders trained at a single high physical error rate have been observed to generalize to lower rates in this way~\citep{gu_scalable_2026,blue_machine_2026}.

This argument holds for the DEM without atom loss (\Cref{sec:dem}), whose mechanisms are independent with probabilities proportional to $p$. The linear approximation DEM \eqref{eq:loss-dem} departs from this in two ways. First, a gauge mechanism fires with probability $\frac12$ once its loss location is drawn, whatever the value of $p$. Second, the loss locations of an atom are mutually exclusive, since only the first loss between two resets takes effect. The probability of a location is therefore its own loss probability times the probability that the atom survived every earlier location, which is not linear in $p$ and grows more slowly for later locations than for earlier ones. Whether turning the knob holds for the linear approximation DEM is an open question. Empirically, we find that it does. The decoders of this work are trained on the linear approximation DEM, and they generalize to physical error rates below every rate that they see after the warm-up (\Cref{app:ml-data,fig:ler-results}).

\begin{figure}
    \centering
    \includegraphics{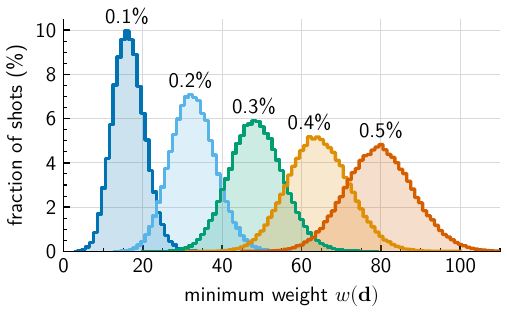}
    \caption{Distribution of the minimum weight $w(\mathbf{d})$ over $10^5$ full shots of the $Z$ memory without atom loss, at each of five depolarizing strengths. The weight of a shot is an upper bound found by a greedy search.}
    \label{fig:weight-statistic}
\end{figure}

Two modifications are required to implement turning the knob. First, at high physical error rates, the output heads of the model tend to collapse to the per-bit marginal and ignore the input. We therefore use a warm-up that raises the physical error rate linearly from a low initial value to the target value. In our experiments, the warm-up takes about $8\%$ of the training budget. Second, since the decoder should condition on $w(\mathbf{d})$, the model can learn $\Prob{\mathbf{o}\mid\mathbf{d}}$ in a given regime only if it has seen samples with the corresponding values of $w(\mathbf{d})$. As circuits grow and contain more error mechanisms, the distribution of $w(\mathbf{d})$ concentrates sharply around a value set by the physical error rate (\Cref{fig:weight-statistic}). The model sees low-weight samples during the warm-up, but long training at a high physical error rate rarely produces samples with low $w(\mathbf{d})$, so the model risks \emph{catastrophic forgetting} on them. We therefore train on an ensemble of physical error rates. Each sampling worker draws samples at its own rate, and the ensemble places most workers at higher rates, where decoding is harder.

\subsection{Training Data}
\label{app:ml-data}
All training data are sampled on the fly, so no shot or window is used twice. The validation and evaluation data come from the exact sampler of \Cref{sec:full-shot} and never enter training.

\paragraph{Noise ensemble.}
One schedule implements both the warm-up and the ensemble of \Cref{app:training-distributions}. Let $p_{\max}$ be the physical error rate of the \emph{full-scale} circuit, $N$ the number of sampling workers, and $n$ the number of training samples that all workers have drawn so far. Worker $j\in\{0,\dots,N-1\}$ samples from the full-scale circuit with every error probability multiplied by $\alpha_j\,r(n)$, for Pauli errors and atom loss alike, where
\begin{equation*}
    \label{eq:noise-ensemble}
    \begin{aligned}
    \alpha_j&=\lrp{\frac{j+\frac12}{N}}^{1/5},\\
    r(n)&=r_0+(1-r_0)\min\lrp{1,\frac{\lfloor Kn/n_{\tx{ramp}}\rfloor}{K}}.
    \end{aligned}
\end{equation*}
The factor $\alpha_j$ is the quantile $(j+\frac12)/N$ of the $\tx{Beta}(5,1)$ distribution, whose density $5\alpha^4$ places most workers close to the full scale. The factor $r(n)$ is the warm-up, which rises from $r_0$ to $1$ in $K$ equal steps over the first $n_{\tx{ramp}}$ samples. The factor of a worker is a fixed function of its index instead of a random draw, and every batch holds the same number of samples from each worker of its GPU. The quantiles of the workers interleave across the GPUs, so the batch of every GPU covers the whole distribution. After the warm-up, the lowest rate of a worker is about $0.38\,p_{\max}$. The lowest physical error rates of \Cref{fig:ler-results} lie below this value, so the decoder sees them only during the warm-up and otherwise reaches them through the generalization argued in \Cref{app:training-distributions}. \Cref{tab:ml-training-hparams} lists the values of the schedule.

\paragraph{Full-shot samplers.}
Each worker samples from the linear approximation DEM \eqref{eq:loss-dem} in two parts. The Pauli part is a sample of the circuit without its loss channels, drawn with the Pauli-frame sampler of Stim~\citep{gidney_stim_2021}. For the loss part, we compile the gauge check matrices $H_{\tx{gauge}}^{(w,\,l)}$ and the baseline shifts $\mathbf{s}^{(w,\,l)}$ of the loss locations before training. Two consecutive loss locations of an atom cancel the same gates if no two-qubit gate, reset, or measurement of that atom separates them, so they share one compiled entry. The entries depend on the structure of the circuit but not on its error probabilities, so we compile them once per circuit and reuse them for every worker and every step of the warm-up. For each shot, the sampler draws the loss locations from their probabilities and keeps only the first loss on each wire. For every location that it keeps, it adds the baseline shift to the detectors and the observables, adds each gauge mechanism with probability $\frac12$, sets the loss flags, and marks the dirty detectors. This step is implemented in C++ and processes a batch of shots at once.

\paragraph{Window samplers.}
The training windows follow the construction of \Cref{sec:teacher-forcing-training}. A unit consists of the $T=4$ rounds that end in a teleportation round. A window has $n_c=3$ commit units and $n_b=3$ buffer units, so it commits $12$ rounds and reads $12$ buffer rounds. The imprint spans $s=1$ unit. The sampler draws the mechanisms of $s+n_c+n_b$ consecutive body units and returns the detectors of the last $n_c+n_b$ units. The $s$ leading units produce the incoming imprint that teacher forcing requires, and the sampler applies it to the detectors as described in \Cref{sec:sliding-window}. The Pauli mechanisms are drawn from the DEM of these units with the DEM sampler of Stim, which also returns the sampled mechanisms that the greedy kernel search of \Cref{app:kernel-search} starts from. The loss part is sampled as for a full shot, from entries compiled for the body unit. The kernel search is implemented in C++ and runs in the sampling workers.

\paragraph{Gauge fixing for sliding-window decoding.}
For sliding-window decoding, we take the basis of \Cref{sec:gauge-fixing} from the vectors that also flip no detector before the unit in which the wire $w$ is measured. The pivot of each vector lies in that unit, and its other detectors can lie in the next unit. A basis vector can therefore have its pivot in the last commit unit and its other detectors in the first buffer unit. Adding such a vector to the detectors also changes the imprint that the commit units leave on the buffer, and we train the imprint model on this gauge-fixed imprint. At inference, we undo the change on the predicted imprint by adding back the detectors that these vectors flip beyond the commit boundary. The next window therefore receives the imprint of its recorded detectors, so the gauge fixing of one window has no net effect on the next.

\begin{table}
\centering
\caption{Training hyperparameters. A window has $n_c$ commit and $n_b$ buffer units of the stated number of rounds. The loss weights $\lambda_{\tx{aux}}$ and $\lambda_{\tx{imp}}$ are defined in \eqref{eq:ml-losses}.}
\label{tab:ml-training-hparams}
\setlength{\tabcolsep}{4pt}
\begin{tabular}{@{}l c@{}}
\toprule
\multicolumn{2}{@{}l}{\emph{Training data}} \\
Full-scale rate $p_{\max}$ & $6\times10^{-3}$ \\
Initial warm-up factor $r_0$ & $0.1$ \\
Warm-up length $n_{\tx{ramp}}$ & $3.2\times10^{7}$ samples \\
Warm-up steps $K$ & $50$ \\
Sampling workers $N$ & $64$ ($8$ per GPU) \\
Rounds per unit & $4$ \\
Window units $n_c+n_b$ & $3+3$ \\
Kernel search & order $2$, $\leq 8$ sweeps \\
\midrule
\multicolumn{2}{@{}l}{\emph{Optimization}} \\
Batch size & $4096$ ($512$ per GPU) \\
Training steps & $10^{5}$ \\
Training samples & $4.1\times10^{8}$ \\
Muon peak learning rate & $7\times10^{-3}$ \\
Muon momentum & $0.95$ (Nesterov) \\
AdamW peak learning rate & $8.5\times10^{-4}$ \\
AdamW $(\beta_1,\beta_2)$ & $(0.95,\,0.99)$ \\
Weight decay & none \\
Learning-rate warm-up & $5000$ steps \\
Initial learning rate & $0.1\times$ peak \\
Final learning rate & $0.1\times$ peak \\
Exponential moving average decay & $0.999$ per step \\
$\lambda_{\tx{aux}}$ (full shot) & $0.1$ \\
$\lambda_{\tx{imp}}$ (window) & $1$ \\
\bottomrule
\end{tabular}
\end{table}

\subsection{Greedy Kernel Search}
\label{app:kernel-search}
The greedy kernel search \emph{canonicalizes} the training targets of the window decoder (\Cref{sec:teacher-forcing-training}) to reduce their target noise. Adding an element of $\ker H$ (over $\mathbb{F}_2$) to the sampled error pattern leaves the detectors unchanged but changes the likelihood of the pattern. If every sample were replaced by the most likely pattern with the same detectors, with ties broken deterministically, the targets would be a function of the input and carry no target noise. Finding that pattern is MLE decoding, which is NP-hard in general~\citep{berlekamp1978inherent}. In training, however, the sampled error pattern is known, so a greedy local search started from it gives an efficient approximation. The search is built from \emph{kernel moves}, the minimal nonzero elements of $\ker H$ of weight at most three, the smallest weight at which they span $\ker H$. In a search of order $t$, each step adds to the pattern at most $t$ overlapping kernel moves that together change the boundary imprint or observables, and the search accepts a step if it makes the pattern more likely. This restriction is an approximation that reduces the cost of the search. Relaxing it gives the \emph{unrestricted} kernel search, which is more exhaustive but returns the same observable--imprint pair in most windows. The search repeats until it finds no step to accept or reaches the maximum number of sweeps (\Cref{tab:ml-training-hparams}). \Cref{tab:kernel-search} reports the effect of the search at each order. For $t\geq2$, the canonical targets rarely differ from those of an order-3 search whose steps need not change the imprint or the observables, and we train with $t=2$.

\begin{table}
\centering
\caption{Greedy kernel search at each order $t$, on $2\times10^5$ sampled windows of the lossy gross-code $Z$ memory at $p=0.2\%$, with $12$ commit and $12$ buffer rounds: the mean cost reduction $\langle\Delta C\rangle$ in nats (negative log-likelihood), the fraction of windows whose error pattern changes (Moved), the fraction whose target changes (Relabeled), and the fraction whose target differs from that of an unrestricted order-3 search (Disagreement).}
\label{tab:kernel-search}
\begin{tabular}{c cccc}
\toprule
Order $t$ & $\langle\Delta C\rangle$ & Moved & Relabeled & Disagreement \\
\midrule
1 & 0.261 & 5.81\% & 1.956\% & 0.917\% \\
2 & 0.511 & 12.15\% & 2.694\% & 0.134\% \\
3 & 0.716 & 16.54\% & 2.801\% & 0.009\% \\
\bottomrule
\end{tabular}
\end{table}

\subsection{Model Configurations}
\label{app:ml-models}
\Cref{tab:ml-models} lists the configurations of the networks, which are built from the blocks of \Cref{sec:architecture}. The full-shot decoder is a single network, and the window decoder consists of the imprint model and the observable model of \Cref{sec:conditioned-obs-pred}. The imprint model predicts a quantity of the checks alone, so it runs on the check tokens without the observable tokens.

\begin{table}
\centering
\caption{Configurations of the networks. The number of features per token includes the static one-hot features and, for the observable model, the imprint. The parameter counts are rounded.}
\label{tab:ml-models}
\setlength{\tabcolsep}{4pt}
\begin{tabular}{@{}l c c c@{}}
\toprule
 & & \multicolumn{2}{c}{Window} \\
\cmidrule(l){3-4}
 & Full-shot & Imprint & Observable \\
\midrule
Residual width $d_{\tx{model}}$ & $1024$ & $512$ & $1024$ \\
Attention heads & $32$ & $16$ & $32$ \\
Head width $d_h$ & $32$ & $32$ & $32$ \\
Transformer blocks & $8$ & $8$ & $8$ \\
FFN hidden width & $2560$ & $1280$ & $2560$ \\
Tokens & $156$ & $144$ & $156$ \\
Features per token & $169$ & $146$ & $98$ \\
Parameters & $1.05\times10^{8}$ & $2.6\times10^{7}$ & $1.05\times10^{8}$ \\
\bottomrule
\end{tabular}
\end{table}

\paragraph{Rotation slots.}
The rotations of GroupRoPE (\Cref{sec:grouprope}) are fixed and carry no learned parameters. A character and its complex conjugate give rotations by opposite angles, and the learned query and key maps can exchange the two. We therefore keep one character of each conjugate pair. This leaves $38$ of the $72$ characters of $G=\mathbb{Z}_{12}\times\mathbb{Z}_6$. A head of width $d_h=32$ has $16$ slots. We measure the frequency of a character by the largest value of $(1-\tx{Re}\,\chi_\lambda(g))/2$ over a generating set of $G$. The $16$ characters of lowest frequency fill the slots, in the same way in every head and every block. The first of them is the trivial character, whose slot is not rotated and compares the contents of two tokens regardless of their positions.

\paragraph{Output heads.}
The observable head is described in \Cref{sec:architecture}. The other two heads apply an RMSNorm and a linear map to each check token, which gives one logit per check. The full-shot decoder has an auxiliary \emph{check head} with separate linear maps for the $X$ and the $Z$ checks. It is trained to predict, for each check, the parity of its detectors since the check was last initialized. This parity telescopes to the last syndrome bit of the check. The head of the imprint model predicts the imprint bit of each check. With an imprint span of one unit, the imprint is confined to the first round after the commit boundary, so it has $144$ bits.

\paragraph{Initialization.}
The embedding matrix is drawn from a standard normal distribution, and the RMSNorm that follows it removes the dependence of the residual stream on this scale. All other weight matrices are initialized with the Xavier uniform scheme, and all biases start at zero. The query, key, value, output, and gate maps of the attention have no bias.

\subsection{Optimization}
\label{app:ml-optimization}
\paragraph{Loss.}
Let $\tx{BCE}$ denote the binary cross-entropy between logits and target bits, averaged over the bits and over the samples of a batch. The full-shot decoder and the window decoder minimize
\begin{equation}
    \label{eq:ml-losses}
    \begin{aligned}
    \mathcal{L}_{\tx{full}}&=\tx{BCE}_{\tx{obs}}+\lambda_{\tx{aux}}\,\tx{BCE}_{\tx{check}},\\
    \mathcal{L}_{\tx{window}}&=\tx{BCE}_{\tx{obs}}+\lambda_{\tx{imp}}\,\tx{BCE}_{\tx{imprint}},
    \end{aligned}
\end{equation}
where the three terms score the observable head, the check head, and the imprint model. Under teacher forcing, the observable model of a window reads the sampled imprint as a binary input, so no gradient flows between the two models. They are two independent networks that we train in one run with the same optimizer settings.

\paragraph{Optimizer and schedule.}
We optimize the weight matrices of the transformer blocks with Muon~\citep{jordan2024muon}. AdamW~\citep{loshchilov2019decoupled} optimizes all other parameters, that is, the embedding matrix, the output heads, the RMSNorm gains, and the biases. We apply no weight decay and no gradient clipping. Both learning rates follow one schedule, a linear warm-up followed by a cosine decay that ends at $10\%$ of the peak learning rate. We use mixed-precision training~\citep{micikevicius2018mixed}, in which the forward pass runs in 16-bit floating point (bfloat16) and the weights and the optimizer state are kept in 32-bit precision. Each decoder is trained on eight NVIDIA H100 GPUs with synchronous data-parallel training. We keep an exponential moving average (EMA) of the weights, updated after every step, and all results use the EMA weights at the end of training. We do not select checkpoints on validation data and always use the final checkpoint, since every training sample is freshly generated and the risk of overfitting is low. \Cref{tab:ml-training-hparams} lists the values.

\paragraph{Learning rates.}
We chose the peak learning rates with a sweep of short training runs of a full-shot decoder. The sweep multiplied both peak learning rates by a common factor, with five values spaced by $\sqrt2$, and trained each setting for $3\times10^{4}$ steps with an unchanged warm-up. We compared the settings by their validation LER/round at the higher of the two validation noise strengths, $p=0.4\%$, and the best factor lay in the interior of the grid. The four decoders use these learning rates without a sweep of their own.

\end{document}